\documentclass[10pt]{iopart}
\expandafter\let\csname equation*\endcsname\relax
\expandafter\let\csname endequation*\endcsname\relax
\usepackage{graphicx}
\usepackage{dcolumn}
\usepackage[utf8]{inputenc}
\usepackage{orcidlink}
\usepackage{cite}

\usepackage{hyperref}

\usepackage{verbatim}
\usepackage{tabularx}
\usepackage{booktabs}
\usepackage{array}
\usepackage{braket}
\newcolumntype{C}[1]{>{\centering\let\newline\\\arraybackslash\hspace{0pt}}m{#1}}
\usepackage{multirow}
\usepackage{mathtools}

\usepackage{slashed}
\usepackage{tikz-feynman}
\usepackage{xcolor}
\usepackage{siunitx}
\usepackage{graphicx}
\usepackage{amsmath}
\usepackage{amssymb}
\usepackage{bbold}
\usepackage{pifont}
\usepackage{subcaption}
\usepackage{enumitem}
\usepackage{xspace}
\usepackage{accsupp}
\DeclareMathOperator{\arctanh}{arctanh}

\newcommand{\beq}{\begin{equation}}
	\newcommand{\eeq}{\end{equation}}
\newcommand{\beqa}{\begin{eqnarray}}
	\newcommand{\eeqa}{\end{eqnarray}}

\newcommand{\RN}[1]{%
	\textup{\uppercase\expandafter{\romannumeral#1}}%
}

\DeclareFontEncoding{LS1}{}{}
\DeclareFontSubstitution{LS1}{stix}{m}{n}
\DeclareSymbolFont{stixletters}{LS1}{stix}{m}{it}
\DeclareMathAccent{\cev}{\mathord}{stixletters}{"91}
\DeclareMathAccent{\vec}{\mathord}{stixletters}{"92}
\DeclareMathAccent{\vecev}{\mathord}{stixletters}{"95}

\newlength{\halffill}
\newsavebox{\MYfootball}
\newsavebox{\MYtrileft}
\newsavebox{\MYtriright}
\newsavebox{\MYtrileftdec}
\newsavebox{\MYtrirightdec}
\newsavebox{\MYboxdiagram}
\newsavebox{\MYboxdiagramleftdec}
\newsavebox{\MYboxdiagramrightdec}
\newsavebox{\MYboxdiagrambothdec}
\newsavebox{\MYcrossedboxdiagram}
\newsavebox{\MYcrossedboxleftdec}
\newsavebox{\MYcrossedboxrightdec}
\newsavebox{\MYcrossedboxbothdec}
\def\myscalesymbols{0.25}
\def\myscalefootball{0.4}
\savebox{\MYtrileft}{\begin{tikzpicture}[scale=\myscalesymbols]
		\begin{feynman}
			\def\a{1cm}
			\def\b{0.86603cm}
			\vertex at (0,\a/2) (lu);
			\vertex at (0,-\a/2) (ld);
			\vertex at (\b,0) (r);
			\diagram*{
				(lu) -- (ld),
				(ld) -- (r),
				(r) -- (lu),
			};
		\end{feynman}
\end{tikzpicture}}
\savebox{\MYtrileftdec}{\begin{tikzpicture}[scale=\myscalesymbols]
		\begin{feynman}
			\def\a{1cm}
			\def\b{0.86603cm}
			\vertex at (0,\a/2) (lu);
			\vertex at (0,-\a/2) (ld);
			\vertex at (\b,0) (r);
			\diagram*{
				(lu) --[double] (ld),
				(ld) -- (r),
				(r) -- (lu),
			};
		\end{feynman}
\end{tikzpicture}}
\savebox{\MYtriright}{\begin{tikzpicture}[scale=\myscalesymbols]
		\begin{feynman}
			\def\a{1cm}
			\def\b{0.86603cm}
			\vertex at (0,\a/2) (lu);
			\vertex at (0,-\a/2) (ld);
			\vertex at (-\b,0) (r);
			\diagram*{
				(lu) -- (ld),
				(ld) -- (r),
				(r) -- (lu),
			};
		\end{feynman}
\end{tikzpicture}}
\savebox{\MYtrirightdec}{\begin{tikzpicture}[scale=\myscalesymbols]
		\begin{feynman}
			\def\a{1cm}
			\def\b{0.86603cm}
			\vertex at (0,\a/2) (lu);
			\vertex at (0,-\a/2) (ld);
			\vertex at (-\b,0) (r);
			\diagram*{
				(lu) -- [double] (ld),
				(ld) -- (r),
				(r) -- (lu),
			};
		\end{feynman}
\end{tikzpicture}}
\savebox{\MYfootball}{\begin{tikzpicture}[scale=\myscalefootball]
		\begin{feynman}
			\def\a{1cm}
			\def\b{0.86603cm}
			\vertex at (-\b/2,\a/3) (l);
			\vertex at (\b/2,\a/3) (r);
			\diagram*{
				(l)--[in=130,out=50](r),
				(r)--[in=-50,out=-130](l),
			};
		\end{feynman}
\end{tikzpicture}}
\savebox{\MYboxdiagram}{\begin{tikzpicture}[scale=\myscalesymbols]
		\begin{feynman}
			\def\a{1cm}
			\def\b{0.86603cm}
			\vertex at (-\a/2,\a/2) (lu);
			\vertex at (\a/2,\a/2) (ru);
			\vertex at (-\a/2,-\a/2) (ld);
			\vertex at (\a/2,-\a/2) (rd);
			\diagram*{
				(lu) -- (ru),
				(lu) -- (ld),
				(ru) -- (rd),
				(rd) -- (ld),
			};
		\end{feynman}
\end{tikzpicture}}
\savebox{\MYboxdiagramleftdec}{\begin{tikzpicture}[scale=\myscalesymbols]
		\begin{feynman}
			\def\a{1cm}
			\def\b{0.86603cm}
			\vertex at (-\a/2,\a/2) (lu);
			\vertex at (\a/2,\a/2) (ru);
			\vertex at (-\a/2,-\a/2) (ld);
			\vertex at (\a/2,-\a/2) (rd);
			\diagram*{
				(lu) -- (ru),
				(lu) -- [double](ld),
				(ru) -- (rd),
				(rd) -- (ld),
			};
		\end{feynman}
\end{tikzpicture}}
\savebox{\MYboxdiagramrightdec}{\begin{tikzpicture}[scale=\myscalesymbols]
		\begin{feynman}
			\def\a{1cm}
			\def\b{0.86603cm}
			\vertex at (-\a/2,\a/2) (lu);
			\vertex at (\a/2,\a/2) (ru);
			\vertex at (-\a/2,-\a/2) (ld);
			\vertex at (\a/2,-\a/2) (rd);
			\diagram*{
				(lu) -- (ru),
				(ru) -- [double](rd),
				(lu) -- (ld),
				(rd) -- (ld),
			};
		\end{feynman}
\end{tikzpicture}}
\savebox{\MYboxdiagrambothdec}{\begin{tikzpicture}[scale=\myscalesymbols]
		\begin{feynman}
			\def\a{1cm}
			\def\b{0.86603cm}
			\vertex at (-\a/2,\a/2) (lu);
			\vertex at (\a/2,\a/2) (ru);
			\vertex at (-\a/2,-\a/2) (ld);
			\vertex at (\a/2,-\a/2) (rd);
			\diagram*{
				(lu) -- (ru),
				(lu) -- [double](ld),
				(ru) --[double] (rd),
				(rd) -- (ld),
			};
		\end{feynman}
\end{tikzpicture}}
\savebox{\MYcrossedboxdiagram}{\begin{tikzpicture}[scale=\myscalesymbols]
		\begin{feynman}
			\def\a{1cm}
			\def\b{0.86603cm}
			\vertex at (-\a/2,\a/2) (lu);
			\vertex at (\a/2,\a/2) (ru);
			\vertex at (-\a/2,-\a/2) (ld);
			\vertex at (\a/2,-\a/2) (rd);
			\diagram*{
				(lu) -- (rd),
				(lu) -- (ld),
				(ru) -- (rd),
				(ru) -- (ld),
			};
		\end{feynman}
\end{tikzpicture}}
\savebox{\MYcrossedboxleftdec}{\begin{tikzpicture}[scale=\myscalesymbols]
		\begin{feynman}
			\def\a{1cm}
			\def\b{0.86603cm}
			\vertex at (-\a/2,\a/2) (lu);
			\vertex at (\a/2,\a/2) (ru);
			\vertex at (-\a/2,-\a/2) (ld);
			\vertex at (\a/2,-\a/2) (rd);
			\diagram*{
				(lu) -- (rd),
				(lu) --[double] (ld),
				(ru) -- (rd),
				(ru) -- (ld),
			};
		\end{feynman}
\end{tikzpicture}}
\savebox{\MYcrossedboxrightdec}{\begin{tikzpicture}[scale=\myscalesymbols]
		\begin{feynman}
			\def\a{1cm}
			\def\b{0.86603cm}
			\vertex at (-\a/2,\a/2) (lu);
			\vertex at (\a/2,\a/2) (ru);
			\vertex at (-\a/2,-\a/2) (ld);
			\vertex at (\a/2,-\a/2) (rd);
			\diagram*{
				(lu) -- (rd),
				(lu) -- (ld),
				(ru) --[double] (rd),
				(ru) -- (ld),
			};
		\end{feynman}
\end{tikzpicture}}
\savebox{\MYcrossedboxbothdec}{\begin{tikzpicture}[scale=\myscalesymbols]
		\begin{feynman}
			\def\a{1cm}
			\def\b{0.86603cm}
			\vertex at (-\a/2,\a/2) (lu);
			\vertex at (\a/2,\a/2) (ru);
			\vertex at (-\a/2,-\a/2) (ld);
			\vertex at (\a/2,-\a/2) (rd);
			\diagram*{
				(lu) -- (rd),
				(lu) --[double] (ld),
				(ru) --[double] (rd),
				(ru) -- (ld),
			};
		\end{feynman}
\end{tikzpicture}}
\DeclareRobustCommand\diagsym[2]{\BeginAccSupp{method=escape,ActualText={#2}}\usebox{#1}\EndAccSupp{}\,\xspace}
\newcommand\football{\diagsym{\MYfootball}{[symbol:football]}}
\newcommand\trileft{\diagsym{\MYtrileft}{[symbol:triangle-left]}}
\newcommand\triright{\diagsym{\MYtriright}{[symbol:triangle-right]}}
\newcommand\trileftdec{\diagsym{\MYtrileftdec}{[symbol:triangle-left-decuplet]}}
\newcommand\trirightdec{\diagsym{\MYtrirightdec}{[symbol:triangle-right-decuplet]}}
\newcommand\boxdiagram{\diagsym{\MYboxdiagram}{[symbol:planar-box]}}
\newcommand\boxdiagramleftdec{\diagsym{\MYboxdiagramleftdec}{[symbol:planar-box-left-decuplet]}}
\newcommand\boxdiagramrightdec{\diagsym{\MYboxdiagramrightdec}{[symbol:planar-box-right-decuplet]}}
\newcommand\boxdiagrambothdec{\diagsym{\MYboxdiagrambothdec}{[symbol:planar-box-both-decuplet]}}
\newcommand\crossedboxdiagram{\diagsym{\MYcrossedboxdiagram}{[symbol:crossed-box]}}
\newcommand\crossedboxleftdec{\diagsym{\MYcrossedboxleftdec}{[symbol:crossed-box-left-decuplet]}}
\newcommand\crossedboxrightdec{\diagsym{\MYcrossedboxrightdec}{[symbol:crossed-box-right-decuplet]}}
\newcommand\crossedboxbothdec{\diagsym{\MYcrossedboxbothdec}{[symbol:crossed-box-both-decuplet]}}
\definecolor{mplblue}{rgb}{0.0,0.0,1.0}
\definecolor{tabblue}{rgb}{0.122, 0.467, 0.706}
\definecolor{mplcyan}{rgb}{0.0,1.0,1.0}
\definecolor{mplgreen}{rgb}{0.0,0.501960784314,0.0}
\definecolor{mpldarkgreen}{rgb}{0.0, 0.392, 0.0}
\definecolor{mplred}{rgb}{1.0,0.0,0.0}
\definecolor{tabred}{rgb}{0.839, 0.153, 0.157}
\definecolor{taborange}{rgb}{1.000, 0.498, 0.055}

\usepackage{times}

\makeatletter

\def\@makefnmark{\hbox{$^{\@thefnmark}\m@th$}}
\long\def\@makefntext#1{\parindent 1em\noindent
	\makebox[1em][l]{\footnotesize\rm$^{\@thefnmark}\m@th$}%
	\footnotesize\rm #1}
\makeatother

\begin{document}
	
\title[Two-meson exchange $YN$ potential with explicit SU(3) symmetry breaking I]{Two-meson exchange hyperon-nucleon potential with explicit SU(3) symmetry breaking I: Football and triangle diagrams}
\author{Raphael Krueger \orcidlink{0009-0008-2463-977X}, Hermann Krebs \orcidlink{0000-0002-2263-0308}, Evgeny Epelbaum \orcidlink{0000-0002-7613-0210}}
 
\address{Ruhr-Universit\"at Bochum, Fakult\"at f\"ur Physik und Astronomie, Institut f\"ur Theoretische Physik II, D-44780 Bochum, Germany}

\eads{\mailto{raphael.krueger@rub.de},
\mailto{hermann.krebs@rub.de},
\mailto{evgeny.epelbaum@rub.de}}

\begin{abstract}
We derive the hyperon-nucleon two-meson exchange potential with intermediate decuplet baryon excitations in the framework of chiral effective field theory. Unlike existing calculations, we account for flavor SU(3) symmetry breaking effects, stemming not only from different meson masses, but also from different SU(3) octet and decuplet baryon masses. The resulting SU(3)-breaking potentials exhibit anomalous contributions, which are related to the leading Landau singularity of the triangle diagram and have not been considered in chiral hyperon-nucleon potentials before. We describe the formalism and present results for the football and triangle diagrams.
\end{abstract}

\vspace{2pc}
\noindent{\it Keywords}: chiral effective field theory, hyperon-nucleon interaction, two-meson exchange, flavor SU(3) symmetry breaking, anomalous thresholds

\maketitle
\setcounter{footnote}{0}
\section{Introduction}\label{sec:introduction}

Hyperon-nucleon ($YN$) interactions are a key ingredient for studying hypernuclei~\cite{Wirth:2017bpw,Wirth:2019cpp,STAR:2019wjm,Le:2020zdu,Le:2021wwz,Le:2021gxa,Le:2022ikc,ALICE:2022sco,Miwa:2025adw,Chen:2025eeb,Haidenbauer:2025zrr} and properties of strongly interacting matter in the strangeness sector. A more consistent $YN$ interaction may help to solve the hyperon puzzle and lead to a better understanding of neutron stars~\cite{Chatterjee:2015pua,Schaffner-Bielich:2020psc,Tolos:2020aln,Weise:2022wuf,Blacker:2023opp}. In contrast to the nucleon-nucleon ($NN$) interaction, which is well constrained by scattering data, experimental information on $YN$ interactions is scarce due to the short lifetimes of hyperons. Despite this difficulty, experimental research in the field of $YN$ interactions is growing~\cite{STAR:2005rpl,HADES:2016dyd,ALICE:2019buq,CLAS:2021gur,ALICE:2021njx,J-PARCE40:2021qxa,J-PARCE40:2021bgw,STAR:2022zrf,J-PARCE40:2022nvq,Miwa:2025adw}.

In order to study hypernuclear systems, it is essential to have a reliable $YN$ potential. Naturally, the development of $YN$ potentials has always closely followed the progress made in the $NN$ case. $YN$ boson exchange potentials have been developed by, e.g., the Jülich~\cite{Holzenkamp:1988hja,Reuber:1993ip,Haidenbauer:2005zh} and Nijmegen groups~\cite{Rijken:1998yy,Rijken:2010zzb,Nagels:2015lfa}. Following Weinberg's seminal papers~\cite{Weinberg:1990rz,Weinberg:1991um}, chiral effective field theory (EFT) emerged as a powerful tool in the low-energy regime of hadronic interactions. It makes use of the chiral symmetry of QCD and allows for a systematic inclusion of higher-order terms. This is achieved by expanding in $Q/\Lambda_b$, where $Q\in \{\vert\mathbf p\vert,\,M \}$ is the soft scale, $\mathbf p$ refers to the external three-momenta of the baryons in the center-of-mass frame, $M$ is the mass of the lightest pseudoscalar mesons identified with the Nambu--Goldstone bosons of the spontaneously broken chiral symmetry, and $\Lambda_b$ is the breakdown scale of chiral EFT. For $YN$ interactions, the relatively large kaon and eta masses lead to a significantly slower convergence of the EFT than in the SU(2) sector. In chiral EFT, the potential consists of a Goldstone-boson exchange part, constrained by the chiral symmetry, and short-range contact interactions to be fixed to data. After successful applications of chiral EFT in the $NN$ case~\cite{Epelbaum:2008ga,Machleidt:2011zz}, $YN$ chiral EFT potentials have been extensively studied in Refs.~\cite{Polinder:2006zh,Haidenbauer:2013oca,Haidenbauer:2019boi,Haidenbauer:2023qhf}. The current state of the art in the field is the next-to-next-to-leading order $YN$ potential of Ref.~\cite{Haidenbauer:2023qhf}, which employs semi-local momentum-space regularization.

In the earlier next-to-leading order (NLO) chiral EFT potentials~\cite{Haidenbauer:2013oca,Haidenbauer:2019boi}, the complete meson octet was taken into account in the two-meson exchange. This two-meson exchange is a straightforward generalization of the $NN$ two-pion exchange to unequal meson masses, assuming equal baryon masses. Given the larger masses of the kaon and the eta meson, only two-pion exchange contributions are taken into account in the most recent chiral EFT $YN$ potential~\cite{Haidenbauer:2023qhf}. The so far most elaborate two-meson exchange potential was developed by Petschauer~\cite{Petschauer2011,Petschauer:2013axa}. In addition to unequal meson masses, this potential also takes into account intermediate decuplet baryon excitations by generalizing the previous work of Kaiser \textit{et al.}~\cite{Kaiser:1998wa}, using the formulation of Ref.~\cite{Hemmert:1997ye}. In the calculation of the two-meson exchange potential, Refs.~\cite{Petschauer2011,Petschauer:2013axa} make use of the chiral expansion of the baryon masses, $m_B=m_8+\mathcal O(Q^2/\Lambda_b)$ for octet baryons and analogously with $m_{10}$ for decuplet baryons. Consequently, at one-loop level, all octet and decuplet baryons have masses $m_8$ and $m_{10}$, respectively, and their mass difference is then also assigned to the soft scale via $m_{10}-m_8\sim Q$. While such an approach simplifies the calculations, it is advantageous to relax this approximation by using physical baryon masses. Here, we will fill this gap and recalculate the two-meson exchange potential with explicit SU(3) symmetry breaking in the baryon masses. Almost all baryon mass differences are counted as being of the order of the soft scale, $m_{B_i}-m_{B_j}\sim Q$; only the $\Lambda\Sigma$ mass difference is ultra-soft, $m_\Sigma-m_\Lambda\sim Q^3/\Lambda_b^2$, so that the $\Lambda$ and $\Sigma$ baryons are assigned a common averaged hyperon mass $m_Y$ in the NLO loop diagrams. Up to the order considered, any average can be used, e.g., the Gell-Mann--Okubo average $m_Y=(3m_\Lambda+m_\Sigma)/4$. By setting the $\Lambda\Sigma$ mass difference to the same scale as the kinetic energy in the Lippmann--Schwinger equation ($p^2/m\sim Q^3/\Lambda_b^2$)\footnote{Here, we use $m\sim \Lambda^2_b/Q$, in line with the common approach in the few-baryon sector~\cite{Epelbaum:2019kcf}.}, we formally enable $\Lambda N\leftrightarrow\Sigma N$ transitions in the coupled-channel formalism for the $YN$ interactions, as used in Refs.~\cite{Polinder:2006zh,Haidenbauer:2013oca,Haidenbauer:2019boi,Haidenbauer:2023qhf}. 

The development of our new two-meson exchange potential is divided into two papers. In this first paper, we set the stage for the calculations and present all needed techniques in detail. We also show results for the football and triangle diagrams. The calculation of the planar and crossed box diagrams will be described in a subsequent publication~\cite{ourSecondPaper}. There, we will also discuss and analyze the complete two-meson exchange hyperon-nucleon potential in coordinate space.

Like the $YN$ two-meson exchange potential of Refs.~\cite{Petschauer2011,Petschauer:2013axa}, our potential contributes at NLO in the chiral expansion. In contrast, the most recent $YN$ potential~\cite{Haidenbauer:2023qhf} includes a next-to-next-to-leading order (N${}^2$LO) two-pion exchange, which involves subleading pion-baryon vertices. Parts of these N${}^2$LO contributions are already contained in our treatment with explicit intermediate decuplet excitations in the limit of a heavy decuplet baryon (decuplet saturation)~\cite{Petschauer:2016pbn}. Note that up to the order considered, both $S$-matrix matching~\cite{Kaiser:1997mw} and the method of unitary transformation~\cite{Epelbaum:1998ka} yield the same results.

It is convenient to split up the two-meson exchange potential into a numerical isospin-dependent prefactor and a kinematic potential. The isospin-dependent prefactor is calculated straightforwardly and can be checked using constraints from SU(3) symmetry. For the kinematic potential, we employ the heavy baryon formalism to calculate the $YN$ two-meson exchange spectral functions. There, we first use Cutkosky cutting rules~\cite{Cutkosky:1960sp} to reexpress the process as $B\bar B\rightarrow$ two mesons $\rightarrow B\bar B$, which significantly simplifies our calculations. These results are independently verified by a straightforward calculation of the spectral function using Feynman rules. We provide our results in the form of spectral functions, to be inserted into the dispersion relation. Apart from the expected normal thresholds at the total mass of the exchanged mesons, we additionally observe slightly lower anomalous thresholds for the $\pi K$, $\eta K$, and $KK$ exchanges. They were discovered by Karplus, Sommerfield, and Wichmann~\cite{Karplus:1958zz} and by Nambu~\cite{Nambu:1958zze}. Physically, they are related to the leading Landau singularity~\cite{Landau:1959fi} of the triangle diagram, and they occur because we consider flavor SU(3) symmetry breaking in the baryon masses. Subsequent studies of the anomalous thresholds were conducted by Mandelstam~\cite{Mandelstam:1959bc,Mandelstam:1960zz} and Cutkosky~\cite{Cutkosky:1961xwi}. Notably, their connection to chiral symmetry has also been examined in Ref.~\cite{Brehm:1974qv}. A first discussion of anomalous thresholds for $YN$ interactions can be found in Refs.~\cite{Letessier1968,Liu:1973xy,Liu:1973tt}, albeit in the direct $s$-channel of $YN\rightarrow YN$ scattering and not in the crossed $B\bar B\rightarrow$ two mesons $\rightarrow B\bar B$ channel, whose spectral function enters the $YN$ potential. To the best of our knowledge, this series of papers provides the first complete treatment of anomalous thresholds in chiral $YN$ potentials; in the present paper, we treat them for the triangle diagrams. Further applications of anomalous thresholds can be found in a series of recent publications~\cite{Lucha:2006vc,Hoferichter:2013ama,Lutz:2015lca,Junker:2019vvy,Melikhov:2019sob,Molnar:2019uos,Baru:2020ywb,Ropertz:2020nmy,Correia:2022dcu,Korpa:2022voo,Lin:2022dyu,Bernard:2025xyn,Moscoso:2026wmz,Ivanov:2026mdg}. For reviews on dispersion relations, analyticity, and the connection to the anomalous thresholds, see, e.g., Refs.~\cite{Zwicky:2016lka,Hannesdottir:2022bmo,Zhiboedov}.

Our paper is organized as follows. We begin by describing the relevant SU(3) flavor structure of the $YN$ two-meson exchange potential in Sec.~\ref{sec:flavor-symmetry}. Then, we present the techniques used for the calculation of the spectral functions in Sec.~\ref{sec:calculation-strategy}. In Secs.~\ref{sec:football} and~\ref{sec:triangles}, this methodology is applied to the football \football and triangle diagrams \trileft and \mbox{\triright,} respectively. We finish with a short summary in Sec.~\ref{sec:summary-1}. Various technical details and calculations are relegated to Appendices~\ref{sec:football-alternative} and~\ref{sec:triangles-alternative}.
\section{SU(3) flavor symmetry}\label{sec:flavor-symmetry}

\subsection{Interaction Lagrangian}

We start by specifying the Lagrangian needed for our calculations. For this, we use a standard generalization of the flavor SU(2) Lagrangian to the SU(3) case. The leading-order Lagrangian with octet mesons and octet baryons reads~\cite{Petschauer2011,Haidenbauer:2013oca,Holmberg:2018dtv}
\begin{align}
	\mathcal L_{PB}^{\text{LO}}&= \text{tr}\left(\bar B(i\slashed D-M_B)B\right)+\frac D2\text{tr}\left(\bar B\gamma^\mu\gamma_5\left\{u_\mu,B \right\}\right)+\frac F2\text{tr}\left(\bar B\gamma^\mu\gamma_5\left[u_\mu,B \right]\right)\, ,\label{eq:leading-MB-Lagrangian}
\end{align}
with
\begin{gather}
	D_\mu B=\partial_\mu B+\left[\Gamma_\mu,B\right]\,,\qquad u=\exp\left(i\frac P{\sqrt 2 f_0}\right)\,,\qquad M_B=m_{8} \mathbb{1}\,,\\
	\Gamma_\mu=\frac 12\left(u^\dagger\partial_\mu u+u\partial_\mu u^\dagger\right)\,,\qquad u_\mu=i\left(u^\dagger\partial_\mu u-u\partial_\mu u^\dagger\right)\,,
\end{gather}
where $f_0$ is the octet meson decay constant and $m_{8}$ the baryon mass, both in the chiral limit. All traces are over the $3\times 3$ matrices in flavor space. Therein, the octet baryon and meson fields are collected in the matrices\footnote{We use the convention of Ref.~\cite{Haidenbauer:2013oca} for the minus sign in front of $\Xi^-$ in $B$. Refs.~\cite{Petschauer2011,Holmberg:2018dtv} use a different convention without a minus sign. Since the cascade baryon only appears as an intermediate baryon in this work, this choice does not affect any of our results.}
\begin{align}
	B&=\begin{pmatrix}
		\frac{\Lambda}{\sqrt{6}} + \frac{\Sigma^0}{\sqrt{2}} & \Sigma^+ & p \\
		\Sigma^- &\frac{\Lambda}{\sqrt{6}} - \frac{\Sigma^0}{\sqrt{2}} & n \\
		-\Xi^- & \Xi^0 & -\frac{2\Lambda}{\sqrt{6}} 
	\end{pmatrix}=\frac 1{\sqrt 2}\sum_{i=1}^8\lambda_i\psi_i\,,\\
	P&=\begin{pmatrix}
		\frac{\pi^0}{\sqrt{2}} + \frac{\eta}{\sqrt{6}} & \pi^+ & K^+ \\
		\pi^- & -\frac{\pi^0}{\sqrt{2}} + \frac{\eta}{\sqrt{6}} & K^0 \\
		K^- & \overline{K}^0 & -\frac{2\eta}{\sqrt{6}}
	\end{pmatrix}=\frac 1{\sqrt 2}\sum_{i=1}^8\lambda_i\phi_i\,.
\end{align}
Therefore, in terms of the physical octet baryon and meson fields, the Cartesian fields $\psi_i$ and $\phi_i$ are
\begin{alignat}{4}
	\psi_1&=\frac {\Sigma^++\Sigma^-}{\sqrt 2} \,,\quad&\psi_2 &=i\frac {\Sigma^+-\Sigma^-}{\sqrt 2}\,,\quad&\psi_3 &= \Sigma^0\,,\quad &\psi_4&=\frac{p-\Xi^-}{\sqrt 2}\,,\nonumber\\
	\psi_5 &=i\frac{p+\Xi^-}{\sqrt 2}\,,&\psi_6 &= \frac{n+\Xi^0}{\sqrt 2}\,,\quad &\psi_7&= i\frac{n-\Xi^0}{\sqrt 2}\,,\quad &\psi_8&=\Lambda\,,\\
	\phi_1 &= \frac{\pi^+ + \pi^-}{\sqrt{2}}\,, \quad & \phi_2 &= i\frac{\pi^+ - \pi^-}{\sqrt{2}}\,, \quad & \phi_3 &= \pi^0\,, \quad & \phi_4 &= \frac{K^+ +K^-}{\sqrt{2}}\,, \nonumber \\
	\phi_5 &= i\frac{K^+ - K^-}{\sqrt{2}}\,, \quad & \phi_6 &= \frac{K^0 + \bar{K}^0}{\sqrt{2}}\,, \quad & \phi_7 &= i\frac{K^0 - \bar{K}^0}{\sqrt{2}}\,, \quad & \phi_8 &= \eta\,.
\end{alignat}
The decomposition of $B$ and $P$ into the Gell-Mann matrices $\lambda_i$ and the Cartesian octet baryon and octet meson fields $\psi_i$ and $\phi_i$ will be useful for our calculations.

From Eq.~(\ref{eq:leading-MB-Lagrangian}), we obtain the leading octet-meson-to-octet-baryon couplings by expanding $u$ in powers of meson fields. Then, the axial-vector-type coupling reads
\begin{align}
	\mathcal L_\text{a.v.}&=-\frac{\sqrt 2}{2f_0}\mathrm{tr}\left(D\bar B\gamma^\mu\gamma_5\{\partial_\mu P, B \}+F\bar B\gamma^\mu\gamma_5[\partial_\mu P,B ]\right)\, ,\label{eq:L-BBM-original}
\end{align}
while the Weinberg--Tomozawa-type coupling is
\begin{align}
	\mathcal{L}_\text{WT}&=\frac i{4f_0^2}\mathrm{tr}\left(\bar B\gamma^\mu\left[[P,\partial_\mu P],B\right]\right)\,.
\end{align}

For the decuplet baryons (denoted as $T$), we are only interested in the transition vertex to octet baryons and mesons ($TBP$), as we only allow for internal decuplet excitations. At leading order, one has~\cite{Holmberg:2018dtv}
\begin{align}
	\mathcal L_{TBP}&=-\frac{h_A}{2f_0}\left( \epsilon^{ade}\bar T^\mu_{abc}(\partial_\mu P)^b_d B^c_e+\epsilon_{ade}\bar B^e_c(\partial^\mu P)^d_b T^{abc}_\mu\right)\,.\label{eq:lagrangian-TBP}
\end{align}
Here, $T_{abc}^\mu$ ($T^{abc}_\mu$) is the (covariant) decuplet baryon field\footnote{The position as sub- and superscripts of the indices $abc$ does not change the numerical values of the decuplet baryon fields $T_{abc}^\mu$ and the $\epsilon$-tensor $\epsilon^{abc}$ (unlike the Lorentz index $\mu$). }. The different spin-3/2 baryon fields are collected in the completely symmetric tensor $T^{abc}_\mu$ with
\begin{gather}
	T^{111}_\mu=\Delta^{++}_\mu\,,\qquad \quad T^{112}_\mu=\frac{\Delta^+_\mu}{\sqrt 3}\,,\qquad\quad T^{122}_\mu=\frac{\Delta^0_\mu}{\sqrt 3}\,,\qquad \quad T^{222}_\mu=\Delta^-_\mu\,,\nonumber\\
	T^{113}_\mu=\frac{\Sigma^{*+}_\mu}{\sqrt 3}\,,\qquad\quad T^{123}_\mu=\frac{\Sigma^{*0}_\mu}{\sqrt 6}\,,\qquad\quad T^{223}_\mu=\frac{\Sigma^{*-}_\mu}{\sqrt 3}\,,\nonumber\\
	T^{133}_\mu=\frac{\Xi^{*0}_\mu}{\sqrt 3}\,,\qquad\quad T^{233}_\mu=\frac{\Xi^{*-}_\mu}{\sqrt 3}\,,\qquad\qquad T^{333}_\mu=\Omega^-_\mu\, .\label{eq:completely-symmetric-T_abc}
\end{gather}
Further, $B^c_e$ is the element in the $c$-th row and $e$-th column of the octet baryon matrix $B$. For the octet-decuplet baryon meson coupling $h_A$, we can, e.g., choose the large-$N_c$ value: $h_A=3g_A/\sqrt 2$ for the two-flavor case and $h_A=2\sqrt 2D=2\sqrt 2g_A(1-\alpha)$ for the three-flavor case, see Ref.~\cite{Holmberg:2018dtv} and the references therein. Ref.~\cite{Holmberg:2018dtv} also summarizes experimental values for $h_A$, which could be used alternatively.

In order to construct the potential, we first need to find a convenient and efficient way to deal with the flavor SU(3) algebra. For this, we follow Ref.~\cite{Rijken:2006ep} to rewrite the interaction Lagrangians as
\begin{align}
	\mathcal L_\text{a.v.}&=-\frac 12\frac{g_A}{2f_0} \Big((1-\alpha)\,\text{tr}\left(\lambda_i \left\{\lambda_k,\lambda_j\right\}\right)+\alpha \,\text{tr}\left(\lambda_i \left[\lambda_k,\lambda_j\right]\right)\Big)\bar \psi_i\gamma^\mu\gamma_5\psi_j\partial_\mu\phi_k\nonumber\\
	&\eqcolon- H_1[k,j,i]\bar \psi_i\gamma^\mu\gamma_5\psi_j\partial_\mu\phi_k\, ,\label{eq:cartesian-Lagrangian-av}\\
	\mathcal{L}_\text{WT}&=\frac{i}{16f_0^2}\,\text{tr}\left(\lambda_i\left[\left[\lambda_k,\lambda_l\right],\lambda_j\right]\right)\bar\psi_i\gamma^\mu\psi_j\phi_k\partial_\mu\phi_l\nonumber\\
	&\eqcolon-i H_2[k,l,j,i] \bar\psi_i\gamma^\mu\psi_j\phi_k\partial_\mu\phi_l\, ,\label{eq:cartesian-Lagrangian-WT}\\
	\mathcal L_{TBP}&=-\frac{h_A}{4f_0}\left( \epsilon^{ade}\tilde T^{(i)}_{abc}\,(\lambda_k)^b_d \,(\lambda_j)^c_e \,\bar\Psi^\mu_i\psi_j\partial_\mu \phi_k+\epsilon_{ade}\,(\lambda_i)^e_c\,(\lambda_k)^d_b \,\tilde T^{abc}_{(j)}\bar\psi_i\Psi_j^\mu\partial_\mu \phi_k\right)\nonumber\\
	&\eqcolon- H^\text{dec}_\text{out}[k,j,i]\bar\Psi^\mu_i\psi_j\partial_\mu \phi_k- H^\text{dec}_\text{in}[k,j,i]\bar\psi_i\Psi_j^\mu\partial_\mu \phi_k\,.\label{eq:cartesian-Lagrangian-TBP}
\end{align}
Here, $f_0$ is the octet meson decay constant in the chiral limit. The coupling constants $D$ and $F$ were rewritten to $\alpha$ and $g_A$, with $F=g_A\alpha$ and $D=g_A(1-\alpha)$. Again, $(\lambda_i)_b^a$ is the element in the $a$-th row and $b$-th column of the Gell-Mann matrix $\lambda_i$. Additionally, we split the completely symmetric tensor $T_{abc}^\mu$ up into a spin-3/2 field $\Psi^\mu_i$ and a numerical prefactor $\tilde T^{(i)}_{abc}$, which can be inferred from Eq.~(\ref{eq:completely-symmetric-T_abc}). The superscript $(i)$ indicates which decuplet baryon is chosen, running from 1 to 10 in the order of Eq.~(\ref{eq:completely-symmetric-T_abc}). Then
\begin{gather}
	T^\mu_{abc}=\sum_{i=1}^{10}\tilde T^{(i)}_{abc}\Psi_i^\mu\,.
\end{gather}
Another common way to write the interaction Lagrangian is to use the so-called isospin basis~\cite{Polinder:2006zh,Haidenbauer:2013oca,Haidenbauer:2023qhf,deSwart:1963pdg}. While we will use this basis later on, we do not need to express the Lagrangian in this basis. For later use, we list below the definition of the various coupling constants in the isospin basis, which can be expressed in terms of $f=g_A/(2f_0)=(F+D)/(2f_0)$ and the ratio $\alpha=F/(F+D)$:
\begin{alignat}{3}
	f_{NN\pi}&=f\,,\qquad&	f_{NN\eta}&=\frac 1{\sqrt 3}(4\alpha-1)f\,,\qquad &f_{\Lambda NK}&=-\frac 1{\sqrt{3}}(1+2\alpha)f\,,\nonumber\\
 f_{\Xi\Xi\pi}&=-(1-2\alpha)f\,,\qquad& f_{\Xi\Xi\eta}&=-\frac 1{\sqrt 3}(1+2\alpha)f\,,\qquad &f_{\Lambda \Xi K}&=\frac 1{\sqrt{3}}(4\alpha-1)f\,,\nonumber\\
 f_{\Sigma\Lambda\pi}&=\frac 2{\sqrt{3}}(1-\alpha)f\,,\qquad &f_{\Sigma\Sigma\eta}&=\frac 2{\sqrt 3}(1-\alpha)f\,,\qquad &f_{\Sigma NK}&=(1-2\alpha)f\,,\nonumber\\
 f_{\Sigma\Sigma\pi}&=2\alpha f\,,\qquad &f_{\Lambda\Lambda\eta}&=-\frac 2{\sqrt 3}(1-\alpha)f\,,\qquad &f_{\Sigma \Xi K}&=-f\,.\label{eq:f_BB'P}
\end{alignat}
The couplings are symmetric in the baryon indices, $f_{BB'P}=f_{B'BP}$.

\begin{figure}
	\centering
	\begin{tikzpicture}
		\begin{feynman}
			\def \l{1.5cm}
			\def\o{2.cm}
			\vertex at (0,-\l) (ld) {$m$};
			\vertex at (0,0) (lm);
			\vertex at (0,\l) (lu) {$i$};
			\vertex at (\o,-\l) (rd) {$n$};
			\vertex at (\o,0) (rm);
			\vertex at (\o,\l) (ru) {$j$};
			\diagram* {
				(ld)--[fermion](lm),
				(lm)--[fermion](lu),
				(rd)--[fermion](rm),
				(rm)--[fermion](ru),
			};
		\end{feynman}
		\draw[fill=lightgray] (1,0) ellipse (1.15cm and 0.5cm);
	\end{tikzpicture}
	\caption{Diagram of the process $\psi_m\psi_n\rightarrow \psi_i\psi_j$. The interaction, shown as the gray oval, is not specified here.}
	\label{fig:general-notation-truncated-meson-exchange}
\end{figure}
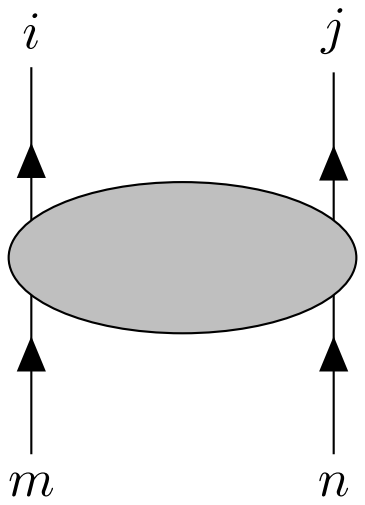

With Eqs.~(\ref{eq:cartesian-Lagrangian-av}) to~(\ref{eq:cartesian-Lagrangian-TBP}), we accomplish a separation of the interaction Lagrangians into purely kinematic terms of the Cartesian fields $\psi_i$, $\phi_i$, and $\Psi_i^\mu$, and corresponding functions $H_1$, $H_2$, $H^\text{dec}_\text{out}$, and $H^\text{dec}_\text{in}$ containing the SU(3) flavor symmetry. It is advantageous to keep this separation into the kinematic and SU(3) flavor terms also in the meson-exchange potentials. The potential of a process $B_1B_2\rightarrow B_1'B_2'$ can be expressed as
\begin{align}
	V(B_1B_2\rightarrow B_1'B_2')&=\bra{B'_1 B'_2} M \ket{B_1B_2}\nonumber\\
	&=\langle B_1'\vert i\rangle\langle B_2'\vert j\rangle\langle m\vert B_1\rangle\langle n\vert B_2\rangle M[i,j;m,n]\,,
\end{align}
where summation over repeated indices is implied and $M[i,j;m,n]$ represents the diagram of $\psi_m\psi_n\rightarrow\psi_i\psi_j$, see Fig.~\ref{fig:general-notation-truncated-meson-exchange}. 
We also need to calculate coefficients like $\langle m\vert B_1\rangle$. E.g., for $B_1=\Sigma^-$ we have
\begin{equation}
	\langle m\vert \Sigma^-\rangle =\bra{0}a_ma_{\Sigma^-}^\dagger\ket{0}=\bra{0}a_m\frac{a_1^\dagger-ia_2^\dagger}{\sqrt 2}\ket{0}=\frac {\delta_{1m}-i\delta_{2m}}{\sqrt 2}\,,
\end{equation}
where $a_x$ and $a_y^\dagger$ denote the corresponding annihilation and creation operators.

Next, we make use of the separability of all relevant interaction Lagrangians into purely kinematic and isospin-dependent terms. We rewrite the diagram in terms of the Cartesian fields as $M[i,j;m,n]=\mathcal M[i,j;m,n]\mathcal V$ for each fixed choice of exchanged mesons and intermediate baryons, so that
\begin{equation}
V(B_1B_2\rightarrow B_1'B_2')=\langle B_1'\vert i\rangle\langle B_2'\vert j\rangle\langle m\vert B_1\rangle\langle n\vert B_2\rangle \mathcal M[i,j;m,n]\mathcal V\,.\label{eq:final-potential-unuseful-form}
\end{equation}
Here, only $\mathcal M[i,j;m,n]$ depends on the SU(3) flavor symmetry, while $\mathcal V$ is purely kinematic and also depends on the respective masses. $\mathcal M[i,j;m,n]$ can be calculated straightforwardly by simply multiplying the functions $H_1$, $H_2$, $H^\text{dec}_\text{out}$, and $H^\text{dec}_\text{in}$ (see Eqs.~(\ref{eq:cartesian-Lagrangian-av}) to~(\ref{eq:cartesian-Lagrangian-TBP})) for the considered meson exchange process. 
 
\subsection{Potential in isospin basis}\label{sec:potential-isospin-basis}
 
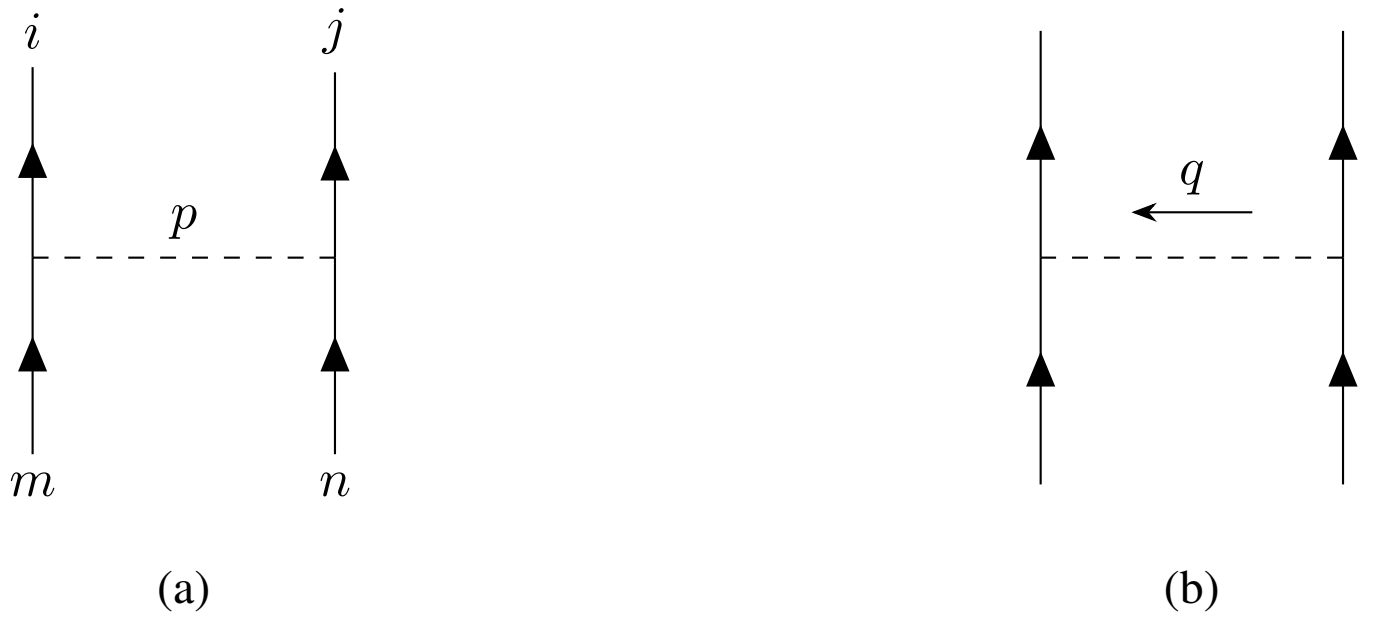
\begin{figure}
	\centering
	\begin{subfigure}{0.49\textwidth}
		\centering
		\begin{tikzpicture}
			\useasboundingbox (-0.4,-1.8) rectangle (2.4,1.8);
			\begin{feynman}
				\def \l{1.5cm}
				\def\o{2.cm}
				\vertex at (0,-\l) (ld) {$m$};
				\vertex at (0,0) (lm);
				\vertex at (0,\l) (lu) {$i$};
				\vertex at (\o,-\l) (rd) {$n$};
				\vertex at (\o,0) (rm);
				\vertex at (\o,\l) (ru) {$j$};
				\diagram* {
					(ld)--[fermion](lm),
					(lm)--[fermion](lu),
					(rd)--[fermion](rm),
					(rm)--[fermion](ru),
					(lm)--[dashed,edge label=$p$](rm),
				};
			\end{feynman}
		\end{tikzpicture}
		\caption{}
		\label{fig:1me-isospin}
	\end{subfigure}
	\hfill
	\begin{subfigure}{0.49\textwidth}
		\centering
		\begin{tikzpicture}
			\useasboundingbox (-0.4,-1.8) rectangle (2.4,1.8);
			\begin{feynman}
				\def \l{1.5cm}
				\def\o{2.cm}
				\vertex at (0,-\l) (ld);
				\vertex at (0,0) (lm);
				\vertex at (0,\l) (lu);
				\vertex at (\o,-\l) (rd);
				\vertex at (\o,0) (rm);
				\vertex at (\o,\l) (ru);
				\diagram* {
					(ld)--[fermion](lm),
					(lm)--[fermion](lu),
					(rd)--[fermion](rm),
					(rm)--[fermion](ru),
					(rm)--[dashed,momentum'={[arrow shorten=.3] $q$}](lm),
				};
			\end{feynman}
		\end{tikzpicture}
		\caption{}
		\label{fig:1me-kinematics}
	\end{subfigure}
	\caption{One-meson exchange diagram. (a) Notation for the isospin-dependent part: In Cartesian fields $\psi_m\psi_n\rightarrow \psi_i\psi_j$ with exchanged $\phi_p$. (b) Notation for the kinematic potential: The exchanged meson carries the momentum transfer $q$.}
	\label{fig:truncated-feynman-diagram-1me}
\end{figure}

We rewrite the potential defined in Eq.~(\ref{eq:final-potential-unuseful-form}) into a simpler, more intuitive form using the isospin basis. For illustrative purposes, we introduce this notation using the example of the well-known one-meson exchange (1ME). In terms of external Cartesian baryon fields $\psi_i$, the Feynman diagram for the one-meson exchange is shown in Fig.~\ref{fig:1me-isospin}. Its isospin-dependent part is easily calculated as
\begin{equation}
	\mathcal M^\text{1ME}[i,j;m,n]\coloneqq\sum_p^{'} H_1[p,m,i]H_1[p,n,j]\,,
\end{equation}
where the $'$ symbol indicates that we will pick out the relevant $p$ for the different meson types: $p= \{1,2,3 \}$ for a pion exchange, $p= \{ 4,5,6,7\}$ for a kaon exchange, and $p=8$ for an eta meson exchange.

Using Eq.~(\ref{eq:final-potential-unuseful-form}), the potential of the one-meson exchange of $B_1B_2\rightarrow B_1'B_2'$ reads 
\begin{align}
	V^{\text{1ME}}(B_1B_2\rightarrow B_1'B_2')&=\langle B_1'\vert i\rangle\langle B_2'\vert j\rangle\langle m\vert B_1\rangle\langle n\vert B_2\rangle \nonumber\\
	&\hspace{2cm}\times\sum_p^{'} H_1[p,m,i]H_1[p,n,j]\mathcal V^{\text{1ME}} \, ,\label{eq:V-OBE-def-1}
\end{align}
where $\mathcal V^{\text{1ME}}=(\mathbf q\cdot\boldsymbol{\sigma_1}\,\mathbf q\cdot\boldsymbol{\sigma_2})/(q^2-M^2)$, with the momentum transfer $q$ (see Fig.~\ref{fig:1me-kinematics}) and the mass $M$ of the exchanged meson, is the leading-order purely kinematic part of the potential. Although the above form of the final potential $V^{\text{1ME}}(B_1B_2\rightarrow B_1'B_2')$ would be sufficient, it is typically given in the more intuitive isospin basis, also used in Refs.~\cite{deSwart:1963pdg,Polinder:2006zh,Haidenbauer:2013oca,Haidenbauer:2023qhf}. In this notation, all external octet baryons are gathered in their respective isospin structures. The nucleon is an isospin doublet with $N=(p,n)^T$, the $\Lambda$ baryon is an isospin singlet $\Lambda$, and the $\Sigma$ baryon is an isospin triplet with $\mathbf\Sigma=(-\Sigma^+,\Sigma^0,\Sigma^-)^T$. Then
\begin{align}
	V^{\text{1ME}}(B_1B_2\rightarrow B_1'B_2')
	&\eqcolon(-)^{\#(\Sigma^+)} \sum_I C^{B_1B_2B_1'B_2'}(I)\mathcal I^{\text{1ME}}(I)f_{B_1B_1'P}f_{B_2B_2'P} \mathcal V^{\text{1ME}}\nonumber\\
	&\eqcolon(-)^{\#(\Sigma^+)} \sum_I C^{B_1B_2B_1'B_2'}(I)\mathcal N^{\text{1ME}} \mathcal V^{\text{1ME}}\nonumber\\
	&\eqcolon(-)^{\#(\Sigma^+)} \sum_I C^{B_1B_2B_1'B_2'}(I) V^{\text{1ME}}_I\,,\label{eq:V-OBE-def-2}
\end{align}
where the $f_{BB'P}$ are defined in Eq.~(\ref{eq:f_BB'P}) and the numerical isospin factors $\mathcal I^{\text{1ME}}(I)$ are obtained by comparing Eqs.~(\ref{eq:V-OBE-def-1}) and~(\ref{eq:V-OBE-def-2}). Together, both form the total isospin structure, written as $\mathcal N^{\text{1ME}}$, where we suppress its dependence on the isospin $I$ for the sake of brevity. Likewise, the dependence of $\mathcal V^{\text{1ME}}$ on the masses is also only implied. With $V^{\text{1ME}}_I=\mathcal N^{\text{1ME}} \mathcal V^{\text{1ME}}$, we also introduce the notion of an isospin potential here. For a specific isospin channel, the isospin potential $V^{\text{1ME}}_I$ only needs to be multiplied with the corresponding Clebsch--Gordan coefficients\footnote{Here, we only use the Clebsch--Gordan coefficients for the direct no-strangeness-transfer processes $YN\rightarrow Y'N'$. This choice will be motivated later in this section when summarizing the general construction of the potentials in the isospin basis.},
\begin{equation}
	C^{B_1B_2B_{1}'B_{2}'}(I)= \langle I^1 I^1_3 I^2 I^2_3\vert I I_3\rangle\langle I^{1'}I^{1'}_3I^{2'}I^{2'}_3\vert I I_3\rangle\,. \label{eq:CG-with-I}
\end{equation}
Note that we choose the variables $I$ ($I_3$) for the total isospin (and its third component) of both the initial and the final particles, $I\in I^1\otimes I^2$ and $I\in I^{1'}\otimes I^{2'}$. The appearance of the factor $(-)^{\#(\Sigma^+)}$ relates to the definition of $\mathbf\Sigma$, where the $\Sigma^+$ has a minus sign. 

Next, we discuss the isospin factors $\mathcal{I}^\text{1ME}(I)$ in more detail. After comparing Eqs.~(\ref{eq:V-OBE-def-1}) and~(\ref{eq:V-OBE-def-2}), the resulting isospin factors can be found in Tab.~\ref{tab:isospin-factors-OME}. Notice that for the pion exchange in the $NN\rightarrow NN$ channels, our isospin factors are equivalent to the expected isovector prefactor $ \boldsymbol{\tau_1}\cdot\boldsymbol{\tau_2}$.
\begin{table}
	\centering
	\caption{Isospin factors $\mathcal I^\text{1ME}(I)$ for the one-meson exchange diagrams.}
	\label{tab:isospin-factors-OME}
\setlength{\tabcolsep}{1.5em}
\begin{tabular}{cccc}
	\br
		channel&\multirow{2}{*}{$\eta$}&\multirow{2}{*}{$\pi$}&\multirow{2}{*}{$K$}\\
		(isospin)&&&\\
		\mr
		$NN\rightarrow NN$&&&\\
		$(I=0)$&1&$-3$&0\\
		$(I=1)$&1&1&0\rule[-0.5em]{0pt}{1.2em}\\
		\rule{0pt}{1.2em}$\Lambda N\rightarrow \Lambda N$&&&\\
		$(I=1/2)$&1&0&1\rule[-0.5em]{0pt}{1.2em}\\
		\rule{0pt}{1.2em}$\Lambda N\leftrightarrow \Sigma N$&&&\\
		$(I=1/2)$&0&$-\sqrt{3}$&$-\sqrt{3}$\rule[-0.5em]{0pt}{1.2em}\\
		\rule{0pt}{1.2em}$\Sigma N\rightarrow \Sigma N$&&&\\
		$(I=1/2)$&1&$-2$&$-1$\\
		$(I=3/2)$&1&1&2\\
		\br
	\end{tabular}
\end{table}		
As expected, we exactly reproduce the isospin factors listed in Ref.~\cite{Haidenbauer:2023qhf}. In addition to checking them with existing results in the literature, we can also verify the isospin factors for consistency with SU(3) flavor symmetry. The baryon-baryon potentials considered can be organized using the decomposition of the product of two octet representations into irreducible SU(3) representations, $8\otimes 8= 27\oplus 10\oplus 10^*\oplus 8_s\oplus 8_a\oplus 1$. The representations $27$, $8_s$, and $1$ are symmetric and $10$, $10^*$, and $8_a$ are antisymmetric under the interchange of the flavor labels of the two baryons. The potentials of the different isospin channels can then be expressed in terms of components $V^i$, where the superscript $i$ indicates the corresponding irreducible representation, see Tab.~\ref{tab:SU3-symmetry-irreducible-representations}\,\footnote{The flavor SU(3) symmetric contact interactions of the $YN$ potentials in Refs.~\cite{Polinder:2006zh,Haidenbauer:2013oca,Haidenbauer:2019boi,Haidenbauer:2023qhf} follow the same SU(3) symmetry relations.}. Here, we obtain different combinations of the components $V^i$ for the symmetric and antisymmetric contributions of the different isospin potentials. These relations can be reproduced by considering all one-meson exchange diagrams. While the symmetric contribution is obtained by adding up all different diagrams of a respective isospin channel, the antisymmetric contribution is reproduced by adding up all direct no-strangeness-transfer diagrams (here, the pion and eta meson exchanges) and subtracting all strangeness exchange diagrams (here, the kaon exchange). Apart from the kinematic potential $\mathcal V^\text{1ME}$, which is exactly the same for all one-meson exchanges in the flavor SU(3) symmetric case (equal meson masses), the isospin potentials only depend on the prefactors $\mathcal N^\text{1ME}$. Since the coupling constants $f_{BB'P}$ are known, the method described here is suitable for verifying the remaining part of $\mathcal N^\text{1ME}$, the isospin factors $\mathcal I^\text{1ME}(I)$.

\begin{table}
	\centering
	\caption{SU(3) symmetry relations of the potentials in the isospin basis~\cite{Polinder:2006zh,Haidenbauer:2013oca,Haidenbauer:2019boi,Haidenbauer:2023qhf}. Dashes denote contributions forbidden by the Pauli principle.}\label{tab:SU3-symmetry-irreducible-representations}
	\setlength{\tabcolsep}{1em}
	\begin{tabular}{ccc}
		\br
		channel & \multirow{2}{*}{symmetric contribution} & \multirow{2}{*}{antisymmetric contribution}\\
		(isospin)&&\\
		\mr 
		$NN\rightarrow NN$&&\\
		$(I=0)$&-- &$V^{10*}$\\
		$(I=1)$& $V^{27}$&--\rule[-0.5em]{0pt}{1.2em}\\
		\rule{0pt}{1.2em}$\Lambda N\rightarrow \Lambda N$&&\\
		$(I=1/2)$&$\frac 1{10}\left(9V^{27}+V^{8s}\right)$& $\frac 12 \left(V^{8a}+V^{10*}\right)$\rule[-0.5em]{0pt}{1.2em}\\
		\rule{0pt}{1.2em}$\Lambda N\leftrightarrow\Sigma N$&&\\
		$(I=1/2)$& $\frac 3{10}\left(-V^{27}+V^{8s}\right)$&$\frac 12 \left(-V^{8a}+V^{10*}\right)$\rule[-0.5em]{0pt}{1.2em}\\
		\rule{0pt}{1.2em}$\Sigma N\rightarrow\Sigma N$&&\\
		$(I=1/2)$& $\frac 1{10}\left(V^{27}+9V^{8s}\right)$&$\frac 12 \left(V^{8a}+V^{10*}\right)$\\
		$(I=3/2)$& $V^{27}$&$V^{10}$\\
		\br
	\end{tabular}
\end{table}

We now summarize the general construction of the potentials in the isospin basis. The potential of a process $B_1B_2\rightarrow B_1'B_2'$ is written as
\begin{align}
	V^\text{diagram}(B_1B_2\rightarrow B_1'B_2')&=(-)^{\#(\Sigma^+)} \sum_I C^{B_1B_2B_1'B_2'}(I)V_I^\text{diagram}\,,\\
	V_I^\text{diagram}&=\mathcal N^\text{diagram}\mathcal V^\text{diagram}\,.
\end{align}
Here, the possible two-meson exchange diagrams are the football, triangle, planar box, and crossed box diagrams, which can differ in the exchanged mesons and intermediate baryons. Throughout this paper, we denote the different diagram types by the pictograms \football, \trileft, \trileftdec, \triright, \trirightdec, \mbox{\boxdiagram,} \mbox{\boxdiagramleftdec,} \mbox{\boxdiagramrightdec,} \mbox{\boxdiagrambothdec,} \mbox{\crossedboxdiagram,} \crossedboxleftdec, \crossedboxrightdec, and \crossedboxbothdec, where double lines indicate intermediate decuplet baryons. Since, by definition, the potential only contains irreducible contributions, special care is needed for the planar box diagram \boxdiagram with only intermediate octet baryons. In Ref.~\cite{ourSecondPaper}, we will discuss how to separate the \boxdiagram diagram into its irreducible part and the iterated one-meson exchange. For each of the different diagrams listed above, we compute the isospin-dependent prefactors $\mathcal N^\text{diagram}$ and the purely kinematic and mass-dependent potentials $\mathcal V^\text{diagram}$. Multiplied together, they give the potential $V_I^\text{diagram}$ of an isospin channel. 

Additional care is needed for strangeness-exchange processes, e.g., the one-kaon exchange. While the isospin potential $V^\text{diagram}_I$ of the strangeness-exchange processes is first evaluated as $YN\rightarrow N'Y'$, we nevertheless use the Clebsch--Gordan coefficients for the direct no-strangeness-transfer process $YN\rightarrow Y'N'$. This choice relates to the procedure used to include strangeness exchange processes $YN\rightarrow N'Y'$ in the complete isospin potential, which will be discussed in detail in Ref.~\cite{ourSecondPaper}. There, we will manually exchange the outgoing baryons $N'$ and $Y'$ for the strangeness exchange processes, so that the positions of all external baryons match the definition of the isospin potential formulated for the direct no-strangeness-transfer process $YN\rightarrow Y'N'$. Eventually, this choice will come in handy for the implementation in momentum space, as we can then simply add up all isospin potentials $V_I^\text{diagram}$ and multiply this with the corresponding Clebsch--Gordan coefficients in the end. Then, the total two-meson exchange (2ME) isospin potential reads
\begin{equation}
	V_I^\text{2ME}=\sum_\text{diagrams} \mathcal N^\text{diagram}\mathcal V^\text{diagram}\,.
\end{equation}

For all different two-meson exchanges, we can straightforwardly calculate the isospin-dependent prefactors $\mathcal N^\text{diagram}$ by comparing
\begin{equation}
	V^\text{diagram}(B_1B_2\rightarrow B_1'B_2')=\langle B_1'\vert i\rangle\langle B_2'\vert j\rangle\langle m\vert B_1\rangle\langle n\vert B_2\rangle \mathcal M^\text{diagram}[i,j;m,n]\mathcal V^\text{diagram}\,,
\end{equation}
with
\begin{align}
	V^\text{diagram}(B_1B_2\rightarrow B_1'B_2')&=(-)^{\#(\Sigma^+)} \sum_I C^{B_1B_2B_1'B_2'}(I)\mathcal N^\text{diagram}\mathcal V^\text{diagram}\,.
\end{align}
We notice that the resulting $\mathcal N^\text{diagram}$ are always of the form
\begin{equation}
	\mathcal N^\text{diagram}=(\text{coupling constants})\, \mathcal I^\text{diagram}(I)\,,
\end{equation}
i.e., they depend on the respective coupling constants and the numerical isospin factors $\mathcal I^\text{diagram}(I)$. The dependence of $\mathcal N^{\text{diagram}}$ on the isospin $I$ is suppressed for the sake of brevity. Again, the isospin structure can be verified with the flavor SU(3) relations in Tab.~\ref{tab:SU3-symmetry-irreducible-representations}, and, if available, with results of the isospin factors $\mathcal I^\text{diagram}(I)$ in the literature.

On the other hand, the purely kinematic and mass-dependent functions $\mathcal V^\text{diagram}$ cannot be obtained trivially. Their computation will be the main part of this series of papers.
\section{Calculation strategy for the kinematic potential}\label{sec:calculation-strategy}

In this section, we set the stage for the calculation of the kinematic potential $\mathcal V$ in the center-of-mass frame. We begin by clarifying the Feynman rules and our approach to include intermediate decuplet baryons in Sec.~\ref{sec:Feynman-rules-and-decuplet-baryons}. After introducing the heavy baryon formalism in Sec.~\ref{sec:heavy-baryon-formalism}, our formulation of $\mathcal V$ in momentum space and the use of dispersion relations are discussed, see Sec.~\ref{sec:dispersion-relations}. Finally, we present the chosen baryon reference frame, see Sec.~\ref{sec:reference-frame}.

\subsection{Feynman rules and inclusion of decuplet baryons}\label{sec:Feynman-rules-and-decuplet-baryons}

A simple and straightforward way to construct the meson exchange potentials is to use Feynman rules. While the potential for irreducible contributions, such as the football, triangle, and crossed box diagrams, is obtained through $V=i(\text{Feynman rules})$, additional care is needed for the reducible planar box diagram. There, the iterated one-meson exchange must be explicitly excluded, as will be discussed in our second publication~\cite{ourSecondPaper}. Alternatively, we could also use the method of unitary transformation to construct the different irreducible two-meson exchange contributions~\cite{Epelbaum:1998ka}. We explicitly checked that, at the considered (next-to-leading) order, we obtain the same formulae for all two-meson exchange potentials using the two different methods.

Following the interaction Lagrangians in Eqs.~(\ref{eq:cartesian-Lagrangian-av}) to~(\ref{eq:cartesian-Lagrangian-TBP}), we obtain the Feynman rules
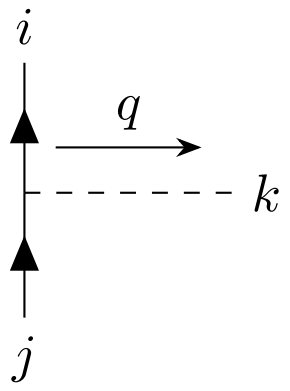
\begin{align}
 \raisebox{-0.5\height}{\begin{tikzpicture}[baseline=(ld.base)]
			\begin{feynman}
				\def\l{1.6}
				\def\ll{1.1}
				\def\w{.6}
				\vertex (ld) at (0,-\ll) {$j$};
				\vertex (lu) at (0,\ll){$i$};
				\vertex (rd) at (\l,-\w);
				\vertex (ru) at (\l,\w);
				\vertex (r) at (\l,0){$k$};
				\vertex (c) at (0,0);
				\diagram* {
					(ld) -- [fermion] (c),
					(c) -- [fermion] (lu),
					(c) -- [dashed,momentum=$q$] (r),
				};
			\end{feynman}
	\end{tikzpicture}}\quad&=\quad  \gamma_\mu \gamma_5 q^\mu \times H_1[k,j,i]\,,\label{eq:diagram-av}\\\nonumber\\ \raisebox{-0.5\height}
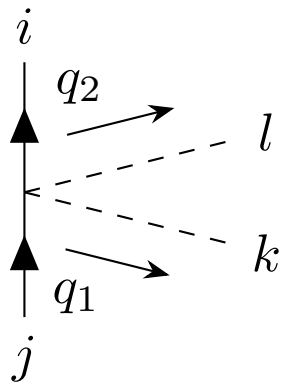
{\begin{tikzpicture}[baseline=(ld.base)]
		\begin{feynman}
			\def\l{1.6}
			\def\ll{1.1}
			\def\w{.4}
			\vertex (ld) at (0,-\ll) {$j$};
			\vertex (lu) at (0,\ll){$i$};
			\vertex (rd) at (\l,-\w){$k$};
			\vertex (ru) at (\l,\w){$l$};
			\vertex (r) at (\l,0);
			\vertex (c) at (0,0);
			\diagram* {
				(ld) -- [fermion] (c),
				(c) -- [fermion] (lu),
				(c) -- [dashed,momentum={[arrow shorten=.25] $q_2$}] (ru),
			(c) -- [dashed,momentum'={[arrow shorten=.25] $q_1$}] (rd),
			};
		\end{feynman}
\end{tikzpicture}}\quad&=\quad i \gamma_\mu (-q_1^\mu+q_2^\mu)\times H_2[k,l,j,i]\,,\label{eq:diagram-WT}\\\nonumber\\
 \raisebox{-0.5\height}
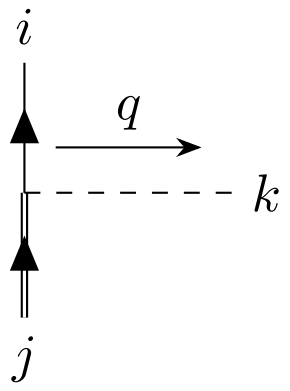
{\begin{tikzpicture}[baseline=(ld.base)]
		\begin{feynman}
			\def\l{1.6}
			\def\ll{1.1}
			\def\w{.6}
			\vertex (ld) at (0,-\ll) {$j$};
			\vertex (lu) at (0,\ll){$i$};
			\vertex (rd) at (\l,-\w);
			\vertex (ru) at (\l,\w);
			\vertex (r) at (\l,0){$k$};
			\vertex (c) at (0,0);
			\diagram* {
				(ld) -- [double] (c),
				(c) -- [fermion] (lu),
				(ld) -- [draw=none, postaction={/tikzfeynman/with arrow=0.5}] (c),
				(c) -- [dashed,momentum=$q$] (r),
			};
		\end{feynman}
\end{tikzpicture}}\quad&=\quad  q^\mu\times H_\text{in}^\text{dec}[k,j,i]\,,\\\nonumber\\
 \raisebox{-0.5\height}{\scalebox{1}
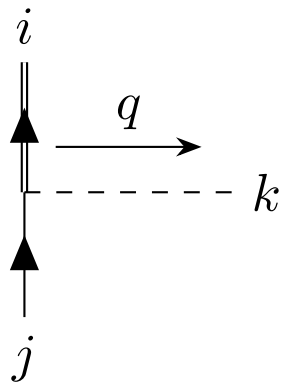
{\begin{tikzpicture}[baseline=(ld.base)]
		\begin{feynman}
			\def\l{1.6}
			\def\ll{1.1}
			\def\w{.4}
			\vertex (ld) at (0,-\ll) {$j$};
			\vertex (lu) at (0,\ll){$i$};
			\vertex (rd) at (\l,-\w);
			\vertex (ru) at (\l,\w);
			\vertex (r) at (\l,0){$k$};
			\vertex (c) at (0,0);
			\diagram* {
				(ld) -- [fermion] (c),
				(c) -- [double] (lu),
				(c) -- [draw=none, postaction={/tikzfeynman/with arrow=0.5}] (lu),
				(c) -- [dashed,momentum=$q$] (r),
			};
		\end{feynman}
\end{tikzpicture}}}\quad&=\quad  q^\mu \times H_\text{out}^\text{dec}[k,j,i]\,,\label{eq:diagram-dec}
\end{align}
where all meson momenta are outgoing. Since the SU(3) flavor structure contained in the  isospin-dependent functions $H_1$, $H_2$, $H^\text{dec}_\text{out}$, and $H^\text{dec}_\text{in}$  is already included in the prefactors $\mathcal N^\text{diagram}$ (see Sec.~\ref{sec:flavor-symmetry}), only Feynman rules stripped of the isospin-dependent parts are needed for the calculation of $\mathcal V$. This choice is maintained throughout the remainder of this publication. Diagrammatically, the Feynman rules needed for the purely kinematic potential $\mathcal V$ are indicated by the absence of indices of the Cartesian fields, such as $i$, $j$, or $k$. Then, Eqs.~(\ref{eq:diagram-av}) to~(\ref{eq:diagram-dec}) are recast as 
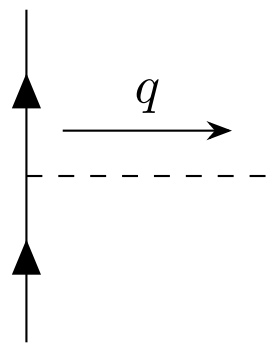
\begin{alignat}{2}
	\raisebox{-0.5\height}{\begin{tikzpicture}[baseline=(ld.base)]
			\begin{feynman}
				\def\l{1.6}
				\def\ll{1.1}
				\def\w{.6}
				\vertex (ld) at (0,-\ll) ;
				\vertex (lu) at (0,\ll);
				\vertex (rd) at (\l,-\w);
				\vertex (ru) at (\l,\w);
				\vertex (r) at (\l,0);
				\vertex (c) at (0,0);
				\diagram* {
					(ld) -- [fermion] (c),
					(c) -- [fermion] (lu),
					(c) -- [dashed,momentum=$q$] (r),
				};
			\end{feynman}
	\end{tikzpicture}}\quad=\quad & \gamma_\mu \gamma_5 q^\mu \,,\qquad\qquad\quad
	& \raisebox{-0.5\height}
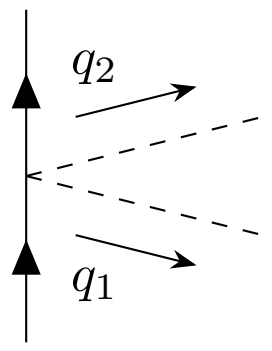
{\begin{tikzpicture}[baseline=(ld.base)]
			\begin{feynman}
				\def\l{1.6}
				\def\ll{1.1}
				\def\w{.4}
				\vertex (ld) at (0,-\ll) ;
				\vertex (lu) at (0,\ll);
				\vertex (rd) at (\l,-\w);
				\vertex (ru) at (\l,\w);
				\vertex (r) at (\l,0);
				\vertex (c) at (0,0);
				\diagram* {
					(ld) -- [fermion] (c),
					(c) -- [fermion] (lu),
					(c) -- [dashed,momentum={[arrow shorten=.25] $q_2$}] (ru),
					(c) -- [dashed,momentum'={[arrow shorten=.25] $q_1$}] (rd),
				};
			\end{feynman}
	\end{tikzpicture}}\quad=\quad &i \gamma_\mu (-q_1^\mu+q_2^\mu)\,,\label{eq:diagram-WT-new}\\\nonumber\\
	\raisebox{-0.5\height}
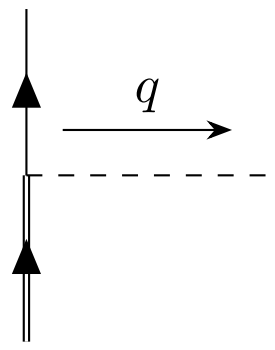
{\begin{tikzpicture}[baseline=(ld.base)]
			\begin{feynman}
				\def\l{1.6}
				\def\ll{1.1}
				\def\w{.6}
				\vertex (ld) at (0,-\ll) ;
				\vertex (lu) at (0,\ll);
				\vertex (rd) at (\l,-\w);
				\vertex (ru) at (\l,\w);
				\vertex (r) at (\l,0);
				\vertex (c) at (0,0);
				\diagram* {
					(ld) -- [double] (c),
					(c) -- [fermion] (lu),
					(ld) -- [draw=none, postaction={/tikzfeynman/with arrow=0.5}] (c),
					(c) -- [dashed,momentum=$q$] (r),
				};
			\end{feynman}
	\end{tikzpicture}}\quad=\quad & q^\mu\,,\qquad\qquad\quad
	&\raisebox{-0.5\height}{\scalebox{1}
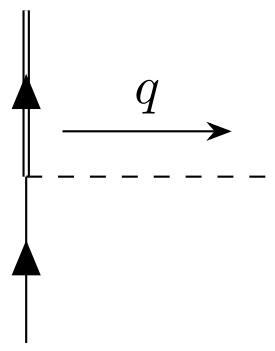
{\begin{tikzpicture}[baseline=(ld.base)]
				\begin{feynman}
					\def\l{1.6}
					\def\ll{1.1}
					\def\w{.4}
					\vertex (ld) at (0,-\ll) ;
					\vertex (lu) at (0,\ll);
					\vertex (rd) at (\l,-\w);
					\vertex (ru) at (\l,\w);
					\vertex (r) at (\l,0);
					\vertex (c) at (0,0);
					\diagram* {
						(ld) -- [fermion] (c),
						(c) -- [double] (lu),
						(c) -- [draw=none, postaction={/tikzfeynman/with arrow=0.5}] (lu),
						(c) -- [dashed,momentum=$q$] (r),
					};
				\end{feynman}
	\end{tikzpicture}}}\quad=\quad & q^\mu \,,\label{eq:diagram-dec-new}
\end{alignat}
for the computation of the kinematic potential $\mathcal V$. Here, the original definitions in Eqs.~(\ref{eq:diagram-av}) to~(\ref{eq:diagram-dec}) must  be kept in mind, especially for the Weinberg--Tomozawa vertex, where the two meson momenta $q_1^\mu$ and $q_2^\mu$ must be correctly linked to the Cartesian meson fields $\phi_k$ and $\phi_l$, respectively.

For in- and outgoing baryons, we use $u(\mathbf p)$ and $\bar u(\mathbf p')$, respectively. The meson propagator reads
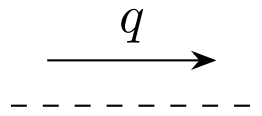
\begin{equation}
\raisebox{-0.5\height}{\scalebox{1}{\begin{tikzpicture}[baseline=(ld.base)]
			\begin{feynman}
				\def\l{1.6}
				\def\ll{1.1}
				\def\w{.4}
				\vertex (ld) at (0,-\ll);
				\vertex (lu) at (0,\ll);
				\vertex (rd) at (\l,-\w);
				\vertex (ru) at (\l,\w);
				\vertex (r) at (\l,0);
				\vertex (c) at (0,0);
				\diagram* {
					(c) -- [dashed,momentum=$q$] (r),
				};
			\end{feynman}
\end{tikzpicture}}}\quad=\quad \frac i{q^2-M^2+i\epsilon}\,,
\end{equation}
while the octet baryon and decuplet baryon propagators~\cite{Williams:1984cch} are
\begin{gather}
	\raisebox{-0.5\height}{\begin{tikzpicture}[baseline=(ld.base)]
			\begin{feynman}
				\def\l{1.6}
				\def\ll{1.1}
				\def\w{.6}
				\vertex (ld) at (0,-\ll);
				\vertex (lu) at (0,\ll);
				\vertex (rd) at (\l,-\w);
				\vertex (ru) at (\l,\w);
				\vertex (r) at (\l,0);
				\vertex (c) at (0,0);
				\diagram* {
					(c) -- [fermion,momentum=$k$] (r),
				};
			\end{feynman}
	\end{tikzpicture}}\quad=\quad i\frac{\slashed k+m}{k^2-m^2+i\epsilon}\,,\qquad
	 \nu\,\,\raisebox{-0.5\height}{\begin{tikzpicture}[baseline=(ld.base)]
			\begin{feynman}
				\def\l{1.6}
				\def\ll{1.1}
				\def\w{.4}
				\vertex (ld) at (0,-\ll);
				\vertex (lu) at (0,\ll);
				\vertex (rd) at (\l,-\w);
				\vertex (ru) at (\l,\w);
				\vertex (r) at (\l,0);
				\vertex (c) at (0,0);
				\diagram* {
					(c) -- [double,momentum=$k$] (r),
					(c) -- [draw=none, postaction={/tikzfeynman/with arrow=0.5}] (r),
				};
			\end{feynman}
	\end{tikzpicture}}\,\,\mu\quad=\quad -i \frac{2m\Delta_{\mu\nu}}{k^2-m^2+i\epsilon}\,,\\
\text{with}\qquad\Delta_{\mu\nu}=\frac{\slashed{k}+m}{2m}\left(g_{\mu\nu}-\frac 13 \gamma_\mu\gamma_\nu-\frac{2k_\mu k_\nu}{3m^2}+\frac{k_\mu\gamma_\nu-k_\nu \gamma_\mu}{3m}\right)\,.\label{eq:prop-decuplet}
\end{gather}

Fortunately, we do not have to compute all diagrams $\mathcal V$ with intermediate decuplet baryons separately. Instead, we make use of a convenient replacement rule to be able to use the same results as with intermediate octet baryons. For this, we consider the baryon leg with an intermediate octet baryon. Performing a $1/m$ expansion, we obtain:
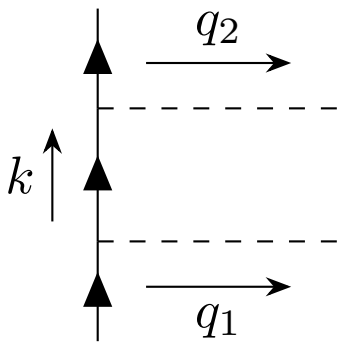
\begin{align}
	 \raisebox{-0.5\height}{\begin{tikzpicture}[baseline=(ld.base)]
			\begin{feynman}
				\def\l{1.6}
				\def\ll{1.1}
				\def\w{.44}
				\vertex (ld) at (0,-\ll);
				\vertex (lu) at (0,\ll);
				\vertex (ldd) at (0,-\w);
				\vertex (luu) at (0,\w);
				\vertex (rd) at (\l,-\w);
				\vertex (ru) at (\l,\w);
				\vertex (r) at (\l,0);
				\vertex (c) at (0,0);
				\diagram* {
					(ld) -- [fermion] (ldd),
					(ldd)--[fermion, momentum=$k$] (luu),
					(luu) -- [fermion] (lu),
					(ldd) -- [dashed, momentum'={[arrow shorten=.2] $q_1$}] (rd),
					(luu) -- [dashed, momentum={[arrow shorten=.2] $q_2$}] (ru),
				};
			\end{feynman}
	\end{tikzpicture}}\quad&=\quad\bar u(\mathbf{p}')\slashed q_2\gamma_5 i\frac{\slashed k+m}{k^2-m^2+i\epsilon}\slashed q_1\gamma_5 u(\mathbf{p})\nonumber\\
&=\quad iq_{1}^jq_{2}^i\frac{ \delta_{ij}+i\epsilon_{ijk}\sigma_k}{k_0-m+i\epsilon}+\mathcal O\left(\frac {Q^2}m\right)\,.
\end{align}
If the intermediate baryon is a spin-3/2 decuplet baryon, we then have
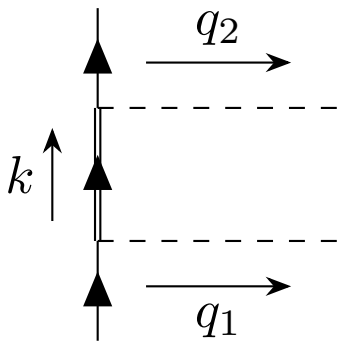
\begin{align}
	\raisebox{-0.5\height}{\begin{tikzpicture}[baseline=(ld.base)]
			\begin{feynman}
				\def\l{1.6}
				\def\ll{1.1}
				\def\w{.44}
				\vertex (ld) at (0,-\ll);
				\vertex (lu) at (0,\ll);
				\vertex (ldd) at (0,-\w);
				\vertex (luu) at (0,\w);
				\vertex (rd) at (\l,-\w);
				\vertex (ru) at (\l,\w);
				\vertex (r) at (\l,0);
				\vertex (c) at (0,0);
				\diagram* {
					(ld) -- [fermion] (ldd),
					(ldd)--[double, momentum=$k$] (luu),
					(ldd)--[draw=none, postaction={/tikzfeynman/with arrow=0.5}] (luu),
					(luu) -- [fermion] (lu),
					(ldd) -- [dashed, momentum'={[arrow shorten=.2] $q_1$}] (rd),
					(luu) -- [dashed, momentum={[arrow shorten=.2] $q_2$}] (ru),
				};
			\end{feynman}
	\end{tikzpicture}}\quad&=\quad\bar u(\mathbf{p}') q_2^\mu \frac{-2im\Delta_{\mu\nu}}{k^2-m^2+i\epsilon}q_1^\nu u(\mathbf{p})\nonumber\\
&=\quad iq_{1}^jq_{2}^i\frac{\frac 23 \delta_{ij}-\frac i3 \epsilon_{ijk}\sigma_k}{k_0-m+i\epsilon}+\mathcal O\left(\frac {Q^2}m\right)\,.
\end{align}
We readily notice that we can reuse our results for the intermediate octet baryons, while including some prefactors. For each intermediate decuplet baryon, we multiply our results with 
\begin{equation}
	\mathcal C_C =\frac 23\,, \qquad \mathcal C_{T}=\mathcal C_S =-\frac 13\,,
\end{equation}
for the cases of the central ($C$), tensor ($T$), and spin-spin ($S$) potentials, respectively. For convenience, we include these simple numerical factors in the isospin-dependent part of the potential, $\mathcal N^\text{diagram}$. Consequently, we only need to calculate $\mathcal V^\text{diagram}$ for \football, \trileft, \triright, \boxdiagram, and \crossedboxdiagram.

\subsection{Heavy baryon formalism}\label{sec:heavy-baryon-formalism}

In our calculation of $\mathcal V$, we make use of the heavy baryon formalism~\cite{Bernard:1992qa}. In this method, the four-momentum of a baryon is decomposed as
\begin{equation}
	p^\mu=mv^\mu+k^\mu\,,
\end{equation}
where $v^\mu$ is a vector fulfilling $v^2=1$, and $k^\mu$ is the small residual momentum, $\vert v\cdot k\vert \ll m$. The reference frame of the baryons is chosen by setting $v^\mu$. For $v^\mu=(1,\mathbf 0)$, we are in the baryon rest frame, in which we recover the Feynman rules presented in Sec.~\ref{sec:Feynman-rules-and-decuplet-baryons} after a $1/m$ expansion.

The large-component baryon fields $N_v$ are obtained via
\begin{equation}
	N_v=e^{imv\cdot x}P_v^+N\,,
\end{equation}
where $P_v^+=(1+\slashed v)/2$ is a projection operator.

We now consider $v^\mu=(v_0,i\mathbf v)$ with $\mathbf v=\vert\mathbf v\vert \hat e_z=\sqrt{1-v_0^2}\hat e_z$. The standard Dirac spinor is
\begin{equation}
	u_\text{Dirac}^{(s)}=\sqrt{\frac{E+m}{2m}}\begin{pmatrix}\chi^{(s)}\\\frac{\boldsymbol{\sigma}\cdot\mathbf p}{E+m}\chi^{(s)}\end{pmatrix}\,,
\end{equation}
where $\chi^{(s)}$ denotes a two-component spinor with spin $s$. After performing a $1/m$ expansion, we find the heavy-baryon version of the large component
\begin{equation}
	u_v^{(s)}(p)=\sqrt{\frac{1+v_0}2}\begin{pmatrix}
		\chi^{(s)}\\\frac{i\vert\mathbf v\vert\sigma_3}{1+v_0}\chi^{(s)}
	\end{pmatrix}\,,
\end{equation}
which, of course, fulfills $P_v^+ u_v^{(s)}=u_v^{(s)}$. The adjoint spinor, defined as $\bar u_v^{(s)}(p)=[u_v^{(s)}(p^*)]^\dagger\gamma^0$ for the complex-valued momentum $p$, reads
\begin{equation}
	\bar u_v^{(s)}(p)=\sqrt{\frac{1+v_0}{2}}\begin{pmatrix}\chi^{(s)\,\dagger},\, -\chi^{(s)\,\dagger}\frac{i\sigma_3\vert\mathbf v\vert}{1+v_0}\end{pmatrix}\,,
\end{equation}
which leads to the proper normalization
\begin{equation}
	\bar u_v^{(s)}(p)u_v^{(r)}(p)=\delta_{rs}\,,
\end{equation}
and the completeness relation
\begin{equation}
	\sum_su_v^{(s)}(p)\bar u_v^{(s)}(p)=P_v^+\,.
\end{equation}

In our calculations, we will encounter terms like $\bar u_v M u_v$, where $M$ is a $4\times4$ matrix with $2\times2$ blocks $m_{ij}$. This can be written as
\begin{align}
	\bar u_v^{(s)} M u_v^{(r)}&=\frac{1+v_0}2\begin{pmatrix}\chi^{(s)\,\dagger},\, -\chi^{(s)\,\dagger}\frac{i\sigma_3\vert\mathbf v\vert}{1+v_0}\end{pmatrix}\begin{pmatrix}m_{11}&m_{12}\\m_{21}&m_{22}
	\end{pmatrix}\begin{pmatrix}
		\chi^{(r)}\\\frac{i\vert\mathbf v\vert\sigma_3}{1+v_0}\chi^{(r)}
	\end{pmatrix}\nonumber\\
	&=\frac 12\chi^{(s)\,\dagger}\Big\{(1+v_0)m_{11} +(1-v_0)\sigma_3m_{22} \sigma_3\nonumber\\
	&\hspace{2cm}+i\sqrt{1-v_0^2}\left(m_{12}\sigma_3-\sigma_3m_{21}\right) \Big\}\chi^{(r)}\,.
\end{align}

We now briefly summarize all relevant heavy-baryon Feynman rules. As discussed in Sec.~\ref{sec:Feynman-rules-and-decuplet-baryons}, the used rules are again stripped of the flavor SU(3) symmetric parts to compute only the purely kinematic potential $\mathcal V$. In line with the notation in Eq.~(\ref{eq:diagram-WT-new}), the axial-vector-type coupling with outgoing meson momentum $q^\mu$ is
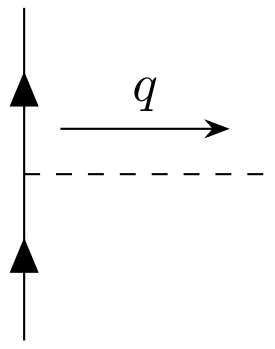
\begin{equation}
	 \raisebox{-0.5\height}{\begin{tikzpicture}[baseline=(ld.base)]
			\begin{feynman}
				\def\l{1.6}
				\def\ll{1.1}
				\def\w{.6}
				\vertex (ld) at (0,-\ll);
				\vertex (lu) at (0,\ll);
				\vertex (rd) at (\l,-\w);
				\vertex (ru) at (\l,\w);
				\vertex (r) at (\l,0);
				\vertex (c) at (0,0);
				\diagram* {
					(ld) -- [fermion] (c),
					(c) -- [fermion] (lu),
					(c) -- [dashed,momentum=$q$] (r),
				};
			\end{feynman}
	\end{tikzpicture}}\quad=\quad 2 S\cdot q\,,
\end{equation}
where $S^\mu=i\gamma^5\sigma^{\mu\nu}v_\nu/2$ is the Pauli--Lubanski spin vector and $\sigma^{\mu\nu}=i [ \gamma^\mu,\gamma^\nu]/2$. For the chosen $v^\mu=(v_0,i\mathbf v)$ with $\mathbf v=\vert\mathbf v\vert \hat e_z=\sqrt{1-v_0^2}\hat e_z$, we have
\begin{align}
	S^\mu&=\frac {v_0}2\Bigg(\begin{pmatrix}
		0&0\\ 0&0
	\end{pmatrix},\begin{pmatrix}
	\sigma_1&0\\0&\sigma_1
	\end{pmatrix},\begin{pmatrix}
	\sigma_2&0\\0&\sigma_2
	\end{pmatrix},\begin{pmatrix}
	\sigma_3&0\\0&\sigma_3
	\end{pmatrix}\Bigg)\nonumber\\
	&\qquad +i\frac{\vert\mathbf v\vert}{2}\Bigg(\begin{pmatrix}
		\sigma_3&0\\ 0&\sigma_3
	\end{pmatrix},\begin{pmatrix}
		0&i\sigma_2\\ i\sigma_2&0
	\end{pmatrix},\begin{pmatrix}
		0&-i\sigma_1\\ -i\sigma_1&0
	\end{pmatrix},\begin{pmatrix}
		0&0\\ 0&0
	\end{pmatrix}\Bigg)\,.
\end{align}

The Weinberg--Tomozawa vertex and the heavy-baryon propagator read
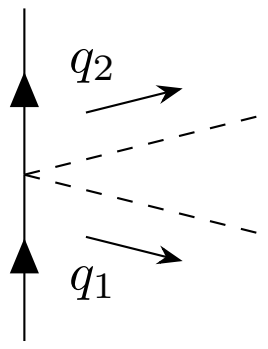
\begin{equation}
	 \raisebox{-0.5\height}{\begin{tikzpicture}[baseline=(ld.base)]
			\begin{feynman}
				\def\l{1.6}
				\def\ll{1.1}
				\def\w{.4}
				\vertex (ld) at (0,-\ll);
				\vertex (lu) at (0,\ll);
				\vertex (rd) at (\l,-\w);
				\vertex (ru) at (\l,\w);
				\vertex (r) at (\l,0);
				\vertex (c) at (0,0);
				\diagram* {
					(ld) -- [fermion] (c),
					(c) -- [fermion] (lu),
					(c) -- [dashed,momentum={[arrow shorten=.3] $q_2$}] (ru),
					(c) -- [dashed,momentum'={[arrow shorten=.3] $q_1$}] (rd),
				};
			\end{feynman}
	\end{tikzpicture}}\quad=\quad	i v\cdot (-q_1+q_2)\,,\qquad\qquad 	\raisebox{-0.5\height}
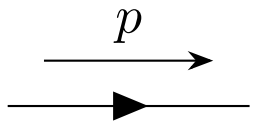
{\begin{tikzpicture}[baseline=(ld.base)]
	\begin{feynman}
		\def\l{1.6}
		\def\ll{1.1}
		\def\w{.6}
		\vertex (ld) at (0,-\ll);
		\vertex (lu) at (0,\ll);
		\vertex (rd) at (\l,-\w);
		\vertex (ru) at (\l,\w);
		\vertex (r) at (\l,0);
		\vertex (c) at (0,0);
		\diagram* {
			(c) -- [fermion,momentum=$p$] (r),
		};
	\end{feynman}
\end{tikzpicture}}\quad=\quad \frac{iP_v^+}{v\cdot k+i\epsilon}\,,
\end{equation}
where the residual momentum $k^\mu$ is defined via $p^\mu=m v^\mu+k^\mu$ and fulfills $\vert v\cdot k\vert \ll m$. $P_v^+$ is the projection operator onto the large-component baryon fields. For the purely kinematic Weinberg--Tomozawa vertex rule, we follow the same notation as used in Eq.~(\ref{eq:diagram-WT-new}). There, as mandated by the complete Feynman rule in Eq.~(\ref{eq:diagram-WT}), the mesons with momenta $q_1$ and $q_2$ are assigned to the Cartesian meson fields with indices $k$ and $l$, respectively.

It is a simple task to check that, in the baryon rest frame, $v^\mu=(1,\mathbf 0)$, we reproduce the Feynman rules from Sec.~\ref{sec:Feynman-rules-and-decuplet-baryons} after a $1/m$ expansion.

\subsection{Potential in momentum space using dispersion relations}\label{sec:dispersion-relations}

In this paper, we will compute the two-meson exchange potential $\mathcal V$ in momentum space. For this, we study the process $B_1(\mathbf p)+B_2(-\mathbf p)\rightarrow B_1'(\mathbf p')+B_2'(-\mathbf p')$ in the center-of-mass frame. The result will be decomposed into
\begin{equation}
	\mathcal V(\mathbf q)=\mathcal V_C\,+\, \mathcal V_S\,\boldsymbol{\sigma_1}\cdot\boldsymbol{\sigma_2}\,+\,\mathcal V_T\,\mathbf q\cdot\boldsymbol{\sigma_1}\,\mathbf q\cdot\boldsymbol{\sigma_2}\,,
\end{equation}
where $\mathbf q=\mathbf p'-\mathbf p$ is the three-momentum transfer of the baryons. Unlike for the $NN$ potential, we can also have a soft energy transfer $q_0$ in the case of the hyperon-nucleon potential:
\begin{equation}
	q_0=m_{B_1'}-m_{B_1}=m_{B_2}-m_{B_2'}=\begin{cases}
		0\,,&\text{for } YN\rightarrow Y'N'\,,\\
		m_N-m_Y\,,&\text{for } YN\rightarrow N'Y'\,.
	\end{cases}\label{eq:def-q_0}
\end{equation}
Here, the $\Lambda$ and $\Sigma$ baryons are assigned the common mass $m_Y$, in line with the employed power counting laid out in Sec.~\ref{sec:introduction}. Notice that, for the strangeness exchange diagrams, i.e., $YN\rightarrow N'Y'$, the three-momentum transfer $\mathbf q$ is now defined as the three-momentum transfer between $N'$ and $Y$. Clearly, this is at odds with the definition for direct diagrams (no strangeness transfer), i.e., $YN\rightarrow Y'N'$, where $\mathbf q$ is the three-momentum transfer between the final ($Y'$) and initial hyperon ($Y$). While a simple fix of this issue will be presented in Ref.~\cite{ourSecondPaper}, it is advantageous to first calculate the strangeness exchange diagrams in the way explained above.

Given the complicated nature of two-meson exchanges, a direct calculation of the potential $\mathcal V$ from Feynman diagrams does not represent the most efficient approach. Instead, it is easier to compute its imaginary part at analytically continued momenta. We can then make use of the dispersion relation to recover the original potential $\mathcal V(q^2)$, where $q^2=q_0^2-\mathbf{q}^2$. The spectral representation reads
\begin{equation}
	\mathcal V_{C,S,T}(q^2)=\frac 2\pi \int_{\mu_\text{thr.}}^\infty d\mu\mu \frac{\text{Im\,}\mathcal V_{C,S,T}(\mu^2+i\epsilon)}{\mu^2-q^2}\,.
\end{equation}
 The argument of the potential inside the integral, $\mu^2+i\epsilon$, is consistent with the choice for the analytically continued $\vert\mathbf q\vert$,
\begin{equation}
	\vert \mathbf q\vert \rightarrow\epsilon-i\sqrt{\mu^2-q_0^2}\, ,\qquad\Rightarrow\qquad q^2=q_0^2-\vert \mathbf q\vert ^2\rightarrow\mu^2+i\epsilon\,.
\end{equation}

Following our notation from Sec.~\ref{sec:potential-isospin-basis}, we also write the isospin potential in the spectral representation
\begin{align}
	V_{I;\,C,S,T}(q^2)&=\sum_\text{diagrams}\frac 2\pi \int_{\mu_\text{thr.}}^\infty d\mu\mu \frac{\mathcal N\,\text{Im\,}\mathcal V_{C,S,T}(\mu^2+i\epsilon)}{\mu^2-q^2}\nonumber\\
	&\eqcolon\sum_\text{diagrams}\frac 2\pi \int_{\mu_\text{thr.}}^\infty d\mu\mu \frac{\rho_{C,S,T}(\mu)}{\mu^2-q^2}\,,
\end{align}
where the spectral functions are defined as $\rho_{C,S,T}(\mu)\coloneq\mathcal N\,\text{Im\,}\mathcal V_{C,S,T}(\mu^2+i\epsilon)$. The sum indicates that we include all possible diagrams. These spectral functions will be the main result of this work. For all practical uses of the potentials in momentum space, we must also consider subtractions to make the integrals of the spectral representation finite. Then, at the considered order of chiral EFT, one can use the subtracted dispersion relations~\cite{Kaiser:1997mw,Kaiser:1998wa}
\begin{align}
	V_{I;\,C,S}(q^2)&=\sum_\text{diagrams} \frac 2\pi \int_{\mu_\text{thr.}}^\infty \frac{d\mu\mu}{(\mu^2-q_0^2)^2} \frac{\mathbf q^4}{\mu^2-q^2}\rho_{C,S}(\mu)\,,\\
	V_{I;\,T}(q^2)&=-\sum_\text{diagrams}\frac 2\pi \int_{\mu_\text{thr.}}^\infty \frac{d\mu\mu}{\mu^2-q_0^2} \frac{\mathbf q^2}{\mu^2-q^2}\rho_{T}(\mu)\,,
\end{align}
where we applied non-relativistic subtractions in $\mathbf q^2$. 

To verify our results, we use two different options to calculate the imaginary part of the potential. First, we straightforwardly extract it using the Feynman rules laid out in Sec.~\ref{sec:Feynman-rules-and-decuplet-baryons}. The second, more elegant way is to use Cutkosky cutting rules~\cite{Cutkosky:1960sp}. There, we let the exchanged particles go on-shell and thus replace their propagators 
\begin{equation}
	\frac 1{p^2-M^2+i\epsilon}\quad \rightarrow\quad (-2\pi i)\delta(p^2-M^2)\theta(p_0)\,.\label{eq:cutkosky-rules}
\end{equation}
As a result, the discontinuity is obtained, which is related to the imaginary part via
\begin{equation}
	\text{disc\,}\mathcal V=2i\,\text{Im\,}\mathcal V\,.
\end{equation}

A careful reader will recognize that we have left out some of the usual explanations up to this point. Typically, one only cuts through the two exchanged meson lines. This corresponds to studying the process $B\bar B\rightarrow$ 2 mesons $\rightarrow B\bar B$, i.e., letting the intermediate mesons go on-shell. Consequently, the threshold for this process is the sum of the exchanged meson masses, here $\mu_\text{thr.}^\text{norm.}=M_1+M_2$. Such a cut is, of course, directly related to unitarity, and this contribution to the potential will be referred to as the normal contribution; accordingly, we call $\mu_\text{thr.}^\text{norm.}$ the normal threshold.

But the procedure described above is only a part of the complete physical description. For scattering processes of the lightest particles, as it is the case for well-known multi-pion exchange two- or many-nucleon potentials, it is indeed the only contribution. In the case of hyperon-nucleon potentials, we now have both different baryon and meson masses. In line with Refs.~\cite{Karplus:1958zz,Nambu:1958zze,Zwicky:2016lka,Zhiboedov}, we also encounter anomalous contributions to the imaginary part of the potential. Physically, they are directly related to the leading Landau singularity~\cite{Landau:1959fi} of the triangle diagram\footnote{\label{fn:coleman-norton}The anomalous threshold considered here should not be confused with the Coleman--Norton realization of the triangle singularity in the physical region~\cite{Coleman:1965xm}. Apart from different and mutually exclusive mass requirements, the latter requires real loop momenta, contrary to the anomalous threshold.}. They only appear for certain configurations of the baryon masses. For our NLO two-meson exchange $YN$ potential, this requires an intermediate baryon to be lighter than at least one of the adjacent external baryons. This can only occur for $\pi K$, $\eta K$, and $KK$ exchange diagrams with at least one intermediate nucleon.

Using Cutkosky cutting rules, the anomalous contribution is obtained by cutting through both meson lines and the intermediate nucleon line. Unlike the unitary cut for the normal contribution, this cut cannot be interpreted in a simple fashion. Notice that the configuration where all three intermediate particles go on-shell requires a complex-valued loop momentum~\cite{Karplus:1958zz,Abreu:2017ptx}. It is advantageous to choose the integration variables such that the delta functions of the meson cuts have their zeros at real values, while the pole of the intermediate nucleon propagator is located at a complex value. Since the delta function in the cutting rule is only well-defined if its zero lies on the real integration domain, the rule, as given in Eq.~(\ref{eq:cutkosky-rules}), cannot be applied to the nucleon propagator. Instead, the cut is interpreted as a contour integral along a small circle around the complex pole of the nucleon propagator, i.e., as its residue~\cite{Cachazo:2008vp,Arkani-Hamed:2008owk,Kosower:2011ty,Abreu:2017ptx}. This procedure amounts to an analytic continuation of the cutting rule to complex-valued momenta. Then, the anomalous contribution is found to emerge from the normal contribution through an appropriate analytic continuation in the baryon masses~\cite{Mandelstam:1960zz}. We provide a detailed discussion of the cutting rule for complex-valued momenta, the corresponding analytic continuation, and its usage for the computation of the anomalous contribution in Sec.~\ref{sec:triangles-kinematics-anomalous}.

As expected, we find that the threshold for the anomalous contribution lies slightly lower than the one for the normal contribution. For the different meson exchanges, we find
\begin{alignat}{2}
	&\pi K:\qquad\quad &\mu_\text{thr.}^\text{anom.}&=\sqrt{M_K^2+M_\pi^2+2M_\pi\sqrt{M_K^2-(m_Y-m_N)^2}}\,,\label{eq:threshold-anom-piK}\\
	&\eta K:\qquad\quad &\mu_\text{thr.}^\text{anom.}&=\sqrt{M_K^2+M_\eta^2+2M_\eta\sqrt{M_K^2-(m_Y-m_N)^2}}\,,\label{eq:threshold-anom-etaK}\\
	&KK:\qquad\quad &\mu_\text{thr.}^\text{anom.}&=2\sqrt{M_K^2-(m_Y-m_N)^2}\,.\label{eq:threshold-anom-KK}
\end{alignat}
Note that these thresholds follow automatically from both independent derivations of the kinematic potential $\mathcal V$ we perform. Furthermore, the anomalous thresholds can be easily reproduced by a $1/m$ expansion of the threshold given in Ref.~\cite{Karplus:1958zz}, and they can also be extracted from the Landau equations~\cite{Landau:1959fi} (procedure described in Ref.~\cite{Zwicky:2016lka}).

A more extensive study of the anomalous contribution and threshold can be found in Appendix~\ref{sec:triangles-alternative-anomalous}, starting from Eq.~(\ref{eq:anomalous-triangle-limits-dx-integration}). There, the anomalous contribution is directly calculated from Feynman diagrams, and the (unphysical but theoretically interesting) case of $M_K^2<(m_Y-m_N)^2$ is also discussed. In this case, one eventually finds, e.g., $\mu_\text{thr.}^\text{anom.}=0$ for the $KK$ exchange. Given that the condition $M_K^2<(m_Y-m_N)^2$ cannot be fulfilled in the applicability range of chiral EFT, we will not discuss this case in what follows.

\subsection{Choice of baryon reference frame}\label{sec:reference-frame}

Before computing the imaginary part of the potential, we must first set the reference frame for the baryons by choosing $v^\mu$. At the same time, we will rigorously define the process, $B\bar B\rightarrow$ 2 mesons $\rightarrow B\bar B$, corresponding to the unitary cut through the diagram. Since the anomalous contribution merely represents a generalization where additionally the intermediate nucleon goes on-shell, we will reuse the same setup to compute it.

For $YN$ potentials, we have to distinguish between two situations: the case without and the case with strangeness transfer between the baryon legs in the initial and final states. For the simpler direct no-strangeness-transfer processes, the procedure is analogous to the SU(2) $NN$ case: Using Cutkosky cutting rules, we study the process $Y\bar Y\rightarrow \text{2 mesons}\rightarrow \bar NN$, see Fig.~\ref{fig:diagram-no-strangeness-transfer}. Therein, the processes of $Y\bar Y\rightarrow$ 2 mesons and 2 mesons $\rightarrow \bar NN$ are denoted by $\mathcal A$ and $\mathcal B$, respectively. Four-momentum conservation imposes
\begin{equation}
	p_1-p_{1'}=l_1+l_2=-p_2+p_{2'}\,.
\end{equation}
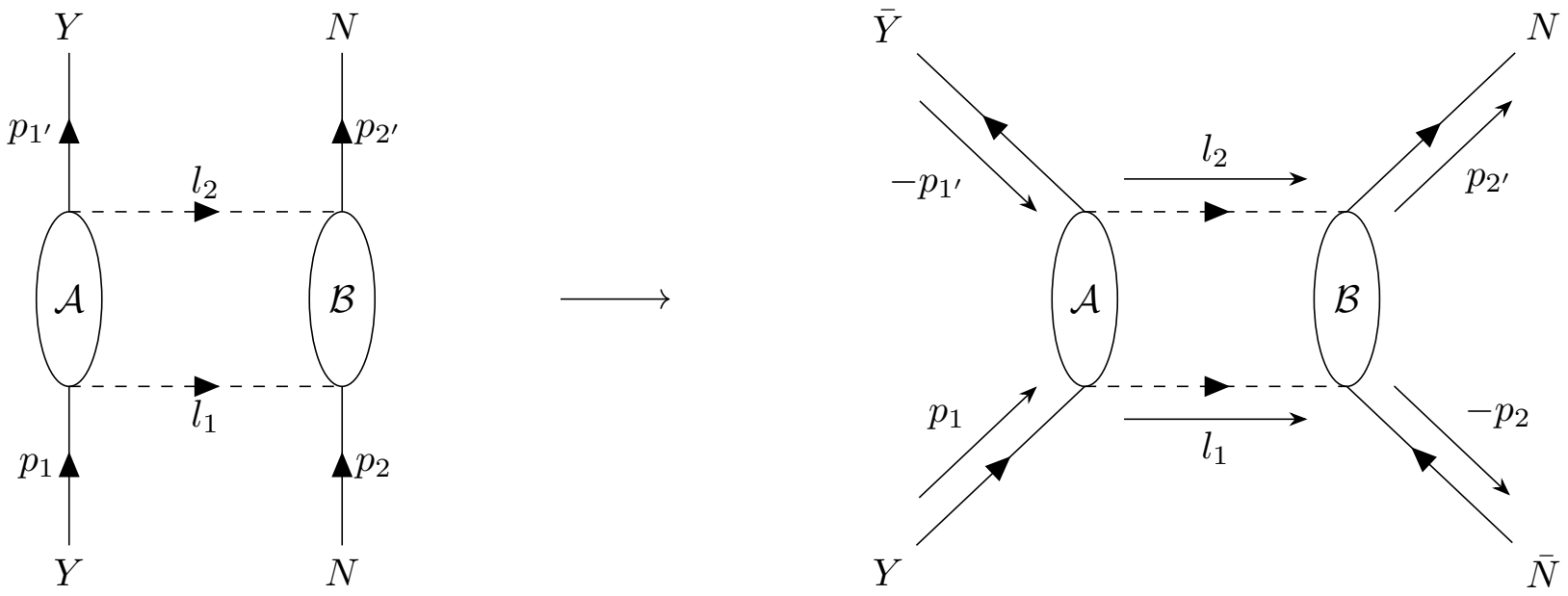
\begin{figure}
	\centering
	\scalebox{0.75}{\begin{tikzpicture}
			\begin{feynman}
				\def \l{2.5cm}
				\def\o{2.5cm}
				\def\u{.8cm}
				\draw (0,0) ellipse (0.3cm and .8cm);
				\draw (\o,0) ellipse (0.3cm and .8cm);
				\vertex at (0,0){$\mathcal A$};
				\vertex at (\o,0){$\mathcal B$};
				\vertex at (0,-\l) (ld){$Y$};
				\vertex at (0,0) (lm);
				\vertex at (0,\l) (lu){$Y$} ;
				\vertex at (\o,-\l) (rd){$N$} ;
				\vertex at (\o,0) (rm);
				\vertex at (\o,\l) (ru){$N$} ;
				\vertex at (0,-\u) (ldm);
				\vertex at (0,\u) (lum);
				\vertex at (\o,\u) (rum);
				\vertex at (\o,-\u) (rdm);
				\diagram* {
					(ld)--[fermion,edge label={$p_1$}](ldm),
					(lum)--[fermion,edge label={$p_{1'}$}](lu),
					(rd)--[fermion,edge label'={$p_2$}](rdm),
					(rum)--[fermion,edge label'={$p_{2'}$}](ru),
					(lum)--[charged scalar,edge label={$l_2$}](rum),
					(ldm)--[charged scalar,edge label'={$l_1$}](rdm),
				};
			\end{feynman}
			\draw[->] (4.5,0) -- (5.5,0);
			\begin{feynman}
				\def \l{2.5cm}
				\def\o{11.7cm}
				\def\ro{13.5cm}
				\def\lo{9.3cm}
				\def\llo{7.5cm}
				\def\u{.8cm}
				\draw (\lo,0) ellipse (0.3cm and .8cm);
				\draw (\o,0) ellipse (0.3cm and .8cm);
				\vertex at (\lo,0){$\mathcal A$};
				\vertex at (\o,0){$\mathcal B$};
				\vertex at (\llo,-\l) (ld){$Y$};
				\vertex at (\lo,0) (lm);
				\vertex at (\llo,\l) (lu){$\bar Y$} ;
				\vertex at (\ro,-\l) (rd){$\bar N$} ;
				\vertex at (\o,0) (rm);
				\vertex at (\ro,\l) (ru){$N$} ;
				\vertex at (\lo,-\u) (ldm);
				\vertex at (\lo,\u) (lum);
				\vertex at (\o,\u) (rum);
				\vertex at (\o,-\u) (rdm);
				\diagram* {
					(ld)--[fermion,momentum={$p_1$}](ldm),
					(lu)--[anti fermion,momentum'={$-p_{1'}$}](lum),
					(rdm)--[anti fermion,momentum={$-p_2$}](rd),
					(rum)--[fermion,momentum'={$p_{2'}$}](ru),
					(lum)--[charged scalar,momentum={$l_2$}](rum),
					(ldm)--[charged scalar,momentum'={$l_1$}](rdm),
				};
			\end{feynman}
	\end{tikzpicture}}
	\caption{Schematic figure of the direct (no-strangeness-transfer) $YN$ potential and its form used for Cutkosky cutting rules.}
	\label{fig:diagram-no-strangeness-transfer}
\end{figure}

Using the heavy baryon formalism to decompose the baryon momenta as $p_i^\mu=mv^\mu+k^\mu_i$, we choose the reference frame as $v^\mu=(0,i \hat e_z)$. Then, we use $p_{1,1'}^\mu=(\pm \mu/2,\mathbf 0)+\tilde m_Y v^\mu$ with $\tilde m_Y=\sqrt{m_Y^2-\mu^2/4}$ and $p_{2,2'}^\mu=(\mp \mu/2,\mathbf 0)+\tilde m_N v^\mu$ with $\tilde m_N=\sqrt{m_N^2-\mu^2/4}$. Therefore, the baryon momenta fulfill the desired relations
\begin{equation}
	p_{1,1'}^2=m_Y^2\,,\qquad p_{2,2'}^2=m_N^2\,,\qquad\text{and}\qquad (p_1-p_{1'})^2=(-p_2+p_{2'})^2=\mu^2\,.
\end{equation}
Furthermore, the four-momentum-conserving delta function reduces to
\begin{equation}
	\delta^{(4)}(p_1-p_{1'}-l_1-l_2)=\delta(\mu-l_1^0-l_2^0)\delta^{(3)}(\mathbf l_1+\mathbf l_2)\,,
\end{equation}
with $l_{1,2}^\mu=(l_{1,2}^0,\mathbf l_{1,2})$. Consequently, we can carry out our calculations in the center-of-mass frame of the two mesons, and we can trivially solve one of the three-momentum integrations.

\begin{figure}
	\centering
	\scalebox{0.75}{\begin{tikzpicture}
			\begin{feynman}
				\def \l{2.5cm}
				\def\o{2.5cm}
				\def\u{.8cm}
				\draw (0,0) ellipse (0.3cm and .8cm);
				\draw (\o,0) ellipse (0.3cm and .8cm);
				\vertex at (0,0){$\mathcal A$};
				\vertex at (\o,0){$\mathcal B$};
				\vertex at (0,-\l) (ld){$Y$};
				\vertex at (0,0) (lm);
				\vertex at (0,\l) (lu){$N$} ;
				\vertex at (\o,-\l) (rd){$N$} ;
				\vertex at (\o,0) (rm);
				\vertex at (\o,\l) (ru){$Y$} ;
				\vertex at (0,-\u) (ldm);
				\vertex at (0,\u) (lum);
				\vertex at (\o,\u) (rum);
				\vertex at (\o,-\u) (rdm);
				\diagram* {
					(ld)--[fermion,edge label={$p_1$}](ldm),
					(lum)--[fermion,edge label={$p_{1'}$}](lu),
					(rd)--[fermion,edge label'={$p_2$}](rdm),
					(rum)--[fermion,edge label'={$p_{2'}$}](ru),
					(lum)--[charged scalar,edge label={$l_2$}](rum),
					(ldm)--[charged scalar,edge label'={$l_1$}](rdm),
				};
			\end{feynman}
			\draw[->] (4.5,0) -- (5.5,0);
			\begin{feynman}
				\def \l{2.5cm}
				\def\o{11.7cm}
				\def\ro{13.5cm}
				\def\lo{9.3cm}
				\def\llo{7.5cm}
				\def\u{.8cm}
				\draw (\lo,0) ellipse (0.3cm and .8cm);
				\draw (\o,0) ellipse (0.3cm and .8cm);
				\vertex at (\lo,0){$\mathcal A$};
				\vertex at (\o,0){$\mathcal B$};
				\vertex at (\llo,-\l) (ld){$Y$};
				\vertex at (\lo,0) (lm);
				\vertex at (\llo,\l) (lu){$\bar N$} ;
				\vertex at (\ro,-\l) (rd){$\bar N$} ;
				\vertex at (\o,0) (rm);
				\vertex at (\ro,\l) (ru){$Y$} ;
				\vertex at (\lo,-\u) (ldm);
				\vertex at (\lo,\u) (lum);
				\vertex at (\o,\u) (rum);
				\vertex at (\o,-\u) (rdm);
				\diagram* {
					(ld)--[fermion,momentum={$p_1$}](ldm),
					(lu)--[anti fermion,momentum'={$-p_{1'}$}](lum),
					(rdm)--[anti fermion,momentum={$-p_2$}](rd),
					(rum)--[fermion,momentum'={$p_{2'}$}](ru),
					(lum)--[charged scalar,momentum={$l_2$}](rum),
					(ldm)--[charged scalar,momentum'={$l_1$}](rdm),
				};
			\end{feynman}
	\end{tikzpicture}}
	\caption{Schematic figure of the strangeness exchange  $YN$ potential and its form used for Cutkosky cutting rules.}
	\label{fig:diagram-strangeness-transfer}
\end{figure}
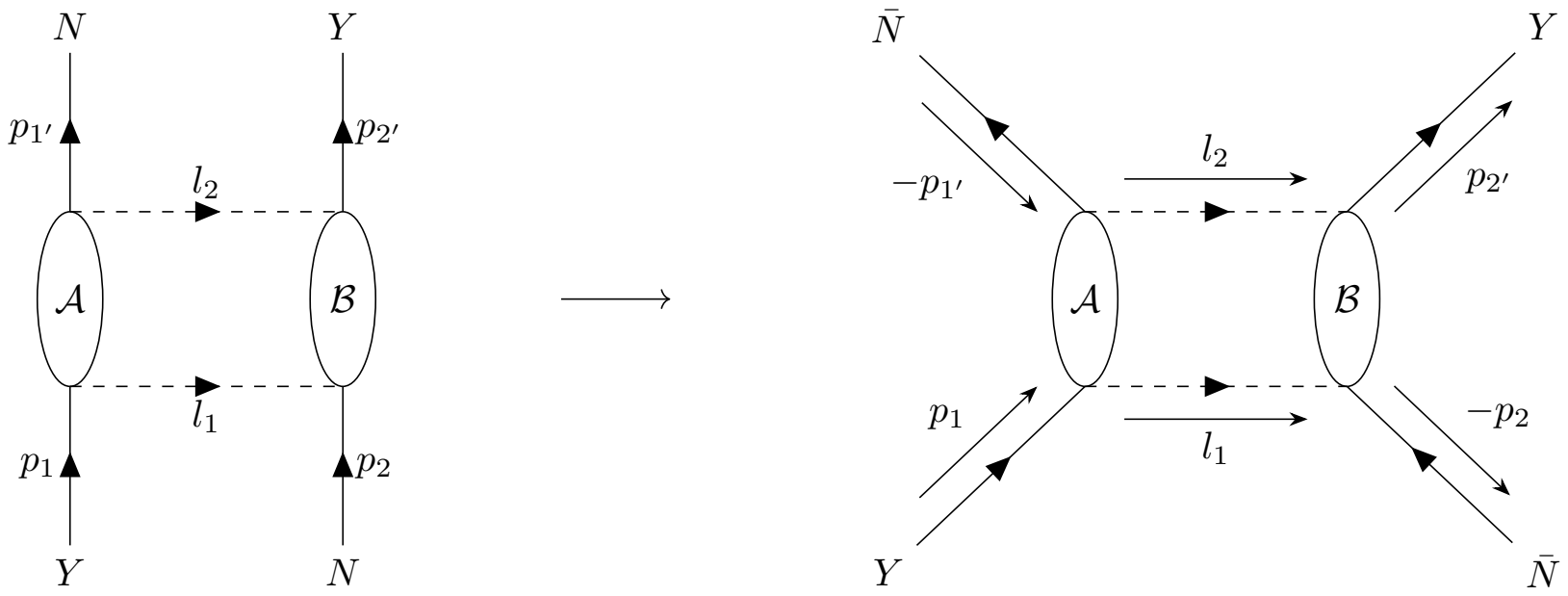

We now consider the strangeness transfer process $Y\bar N\rightarrow \text{2 mesons}\rightarrow \bar N Y$, see Fig.~\ref{fig:diagram-strangeness-transfer}.
Given the hyperon-nucleon mass difference, it is not convenient anymore to use the reference frame defined via $v^\mu=(0,i\mathbf v)$. Instead, it is advantageous to use
\begin{equation}
	v^\mu=(v_0,i\mathbf v)\,, \qquad v_0=\frac{\delta m}\mu\,,\qquad \mathbf v=\vert \mathbf v\vert \hat e_z=\sqrt{1-v_0^2} \hat e_z\,,\label{eq:def-v}
\end{equation}
with $\delta m=m_Y-m_N$. The baryon momentum four-vectors are 
\begin{equation}
	p_{1,1'}^\mu=p_{2',2}^\mu=(\pm \mu/2,\mathbf 0)+\tilde mv^\mu\,,
\end{equation}
and the baryon masses are
\begin{equation}
	m_{1,1'}=m_{2',2}=\bar m\pm\frac{\delta m}2\,,\qquad\qquad\bar m=\frac{m_N+m_Y}2\,.
\end{equation}
Exploiting the on-shell condition for the external baryons,
\begin{equation}
	p_{1,1'}^2=p_{2',2}^2=\frac{\mu^2}4+v^2\tilde m^2\pm\mu v_0\tilde m=m_{2',2}^2=\left(\bar m\pm\frac{\delta m}2\right)^2\,,
\end{equation}
we find the following solutions for the variable $\tilde m$,
\begin{equation}
	\tilde m=\begin{cases}
		\bar m+\frac{\delta m^2-\mu^2}{8\bar m}+\mathcal O\left(\frac{Q^3}{m^2}\right)\,,\\
		-\bar m\mp\delta m-\frac{\delta m^2-\mu^2}{8\bar m}+\mathcal O\left(\frac{Q^3}{m^2}\right)\,.
	\end{cases}
\end{equation}
Notice that the $\pm$ notation stems from whether we consider particle 1 or $1'$ (or, alternatively, $2'$ and $2$). Here, the positive-mass solution
\begin{equation}
	\tilde m=\bar m+\frac{\delta m^2-\mu^2}{8\bar m}+\mathcal O\left(\frac{Q^3}{m^2}\right)\,,
\end{equation} 
is independent of the particle choice and is adopted in what follows. For the expansion, we treated both $\mu$ and $\delta m$ as being of the order of the soft scale $Q$. Note also that the higher-order terms do depend on the particle choice. After requiring the on-shell condition for the mesons, the four-momentum conservation takes the desired form
\begin{equation}
	\delta^{(4)}(p_1-p_{1'}-l_1-l_2)=\delta\left(\mu-\omega_1-\omega_2+\mathcal O\left(\frac{Q^3}{m^2}\right)\right)\delta^{(3)}\left(\mathbf l_1+\mathbf l_2+\mathcal O\left(\frac{Q^3}{m^2}\right)\right)\,,
\end{equation}
where we have used 
\begin{equation}
	l_{1,2}^\mu=(\omega_{1,2},\mathbf l_{1,2})\,,
\end{equation}
for the on-shell mesons with four-momentum $l_{1,2}$ and positive energy, see Eq.~(\ref{eq:cutkosky-rules}). Consequently, we can work in the center-of-mass system of the two exchanged mesons, which simplifies our calculations significantly. Notice that taking into account higher-order corrections in the four-momentum conservation would lead to a departure from the center-of-mass system, but these corrections only appear at $\mathcal O(Q^3/m^2)=\mathcal O(Q^5/\Lambda_b^4)$. In our NLO calculation of the two-meson exchanges, we can therefore safely ignore these deviations.

We now come back to the evaluation of the imaginary part of the potential. A generic potential, e.g., the one depicted in Fig.~\ref{fig:diagram-no-strangeness-transfer}, can be written as
\begin{equation}
	\mathcal V=\int\frac{d^4l_1}{(2\pi)^4}\frac{d^4l_2}{(2\pi)^4}\frac{i^2\,\mathcal A\,\mathcal B}{\left[l_1^2-M_1^2+i\epsilon\right]\left[l_2^2-M_2^2+i\epsilon\right]}(2\pi)^4\delta^{(4)}\left(p_1-p_{1'}-l_1-l_2\right)\,.
\end{equation}
Next, we make use of the cutting rule in Eq.~(\ref{eq:cutkosky-rules}) and replace the meson propagators accordingly. The quantity we obtain is the discontinuity, $\text{disc\,}(\mathcal V)$. After that, we solve the $dl_{1,2}^0$ integrations using the delta functions coming from the cutting rule in Eq.~(\ref{eq:cutkosky-rules}), 
\begin{equation}
	\int \frac{dl_i^0}{2\pi}f(l_i^0)(-2\pi i)\delta\left((l_i^0)^2-\mathbf l_i^2-M_i^2\right)\theta(l_i^0)=-i\frac{f(\omega_i)}{2\omega_i}\,,\quad \quad\text{ for }i=1,2\,,
\end{equation}
with $\omega_i=\sqrt{\mathbf l_i^2+M_i^2}$. From now on, the on-shell nature of the intermediate mesons will always be implied, i.e., we write $l_i^\mu=(\omega_i,\mathbf l_i)$. As in Eq.~(\ref{eq:def-v}), we choose $v^\mu=(v_0,i\mathbf v)$ with $v_0=\delta m/\mu$ and $\mathbf v=\sqrt{1-v_0^2}\hat e_z$. To account for both the direct and exchange diagrams (no strangeness and strangeness exchange, respectively), we define
\begin{equation}
\delta m=\begin{cases}
		0\,,&\text{for } YN\rightarrow Y'N'\,,\\
		m_Y-m_N\,,&\text{for } YN\rightarrow N'Y'\,.
	\end{cases}
\end{equation}
The four-momentum-conserving delta function, therefore, reads
\begin{equation}
	\delta^{(4)}(p_1-p_{1'}-l_1-l_2)=\delta(\mu-\omega_1-\omega_2)\delta^{(3)}(\mathbf l_1+\mathbf l_2)\,.
\end{equation}
Finally, we obtain for the discontinuity
\begin{equation}
	\text{disc\,}(\mathcal V)=\int\frac{d^3l_1}{(2\pi)^3}\frac{d^3l_2}{(2\pi)^3}\frac{\mathcal A\,\mathcal B}{2\omega_12\omega_2}(2\pi)\delta(\mu-\omega_1-\omega_2)(2\pi)^3\delta^{(3)}\left(\mathbf l_1+\mathbf l_2\right)\,,\label{eq:disc-V-general}
\end{equation}
which is related to the imaginary part of the potential via
\begin{equation}
	\text{disc\,}(\mathcal V)=2i\text{\,Im\,}(\mathcal V)\,.
\end{equation}
\section{Football diagram}\label{sec:football}

In order to calculate the football diagram, we split the isospin potential into two factors: $V^{\football}_I=\mathcal N^{\football}\mathcal V^{\football}$. The calculation of the isospin-dependent prefactor $\mathcal N^{\football}$ is described in Sec.~\ref{sec:football-isospin}, following the formalism of Sec.~\ref{sec:flavor-symmetry}. The kinematic potential $\mathcal V^{\football}$ is computed in Sec.~\ref{sec:football-kinematics}, along the lines of Sec.~\ref{sec:calculation-strategy}.

\subsection{Isospin-dependent part}\label{sec:football-isospin}

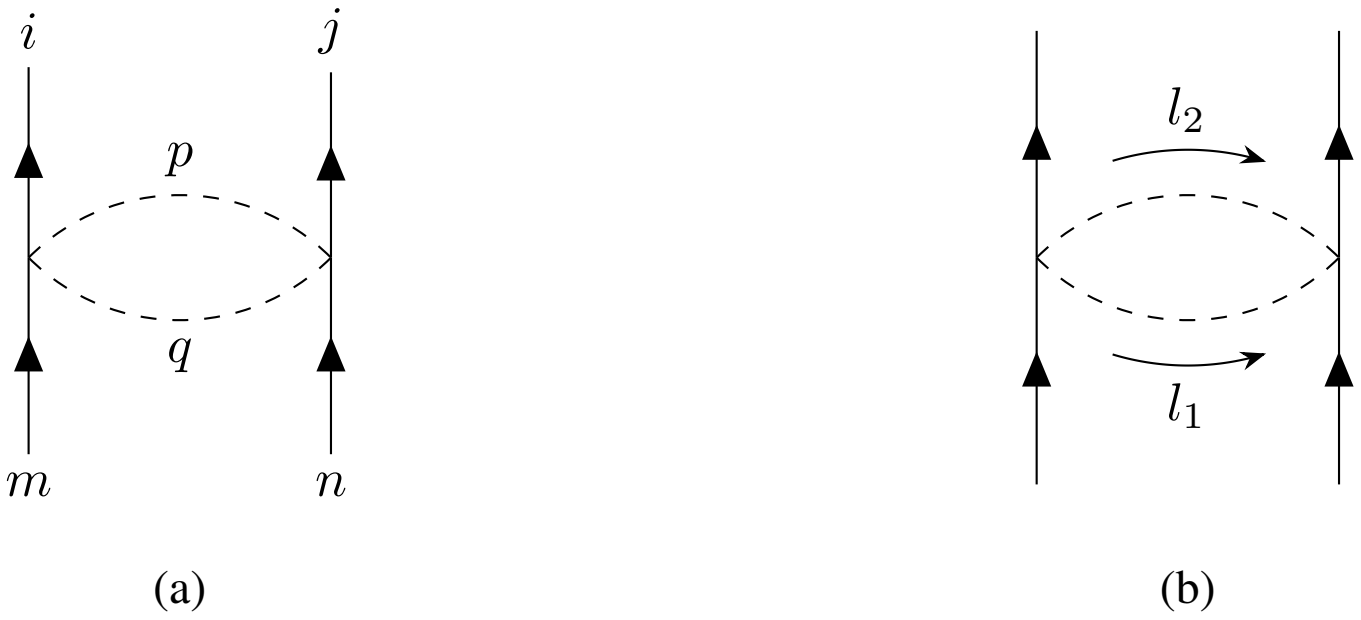
\begin{figure}
	\centering
	\begin{subfigure}{0.49\textwidth}
		\centering
		\begin{tikzpicture}
			\useasboundingbox (-0.4,-1.8) rectangle (2.4,1.8);
			\begin{feynman}
				\def \l{1.5cm}
				\def\o{2.cm}
				\vertex at (0,-\l) (ld) {$m$};
				\vertex at (0,0) (lm);
				\vertex at (0,\l) (lu) {$i$};
				\vertex at (\o,-\l) (rd) {$n$};
				\vertex at (\o,0) (rm);
				\vertex at (\o,\l) (ru) {$j$};
				\diagram* {
					(ld)--[fermion](lm),
					(lm)--[fermion](lu),
					(rd)--[fermion](rm),
					(rm)--[fermion](ru),
					(lm)--[in=135,out=45,dashed,edge label=$p$](rm),
					(rm)--[in=-45,out=-135, dashed,edge label=$q$](lm),
				};
			\end{feynman}
		\end{tikzpicture}
		\caption{}
		\label{fig:football-isospin}
	\end{subfigure}
	\hfill
	\begin{subfigure}{0.49\textwidth}
		\centering
		\begin{tikzpicture}
			\useasboundingbox (-0.4,-1.8) rectangle (2.4,1.8);
			\begin{feynman}
				\def \l{1.5cm}
				\def\o{2.cm}
				\vertex at (0,-\l) (ld);
				\vertex at (0,0) (lm);
				\vertex at (0,\l) (lu);
				\vertex at (\o,-\l) (rd);
				\vertex at (\o,0) (rm);
				\vertex at (\o,\l) (ru);
				\diagram* {
					(ld)--[fermion](lm),
					(lm)--[fermion](lu),
					(rd)--[fermion](rm),
					(rm)--[fermion](ru),
					(lm)--[in=135,out=45,dashed,momentum={[arrow shorten=.3] $l_2$}](rm),
					(lm)--[in=225,out=-45, dashed,momentum'={[arrow shorten=.3] $l_1$}](rm),
				};
			\end{feynman}
		\end{tikzpicture}
		\caption{}
		\label{fig:football-kinematics}
	\end{subfigure}
	\caption{Football diagram. (a) Notation for the isospin-dependent part: In Cartesian fields $\psi_m\psi_n\rightarrow \psi_i\psi_j$ with exchanged $\phi_p$, $\phi_q$. (b) Notation for the kinematic potential: The exchanged mesons have momenta $l_1$ and $l_2$.}
	\label{fig:football}
\end{figure}

The isospin-dependent part of the football diagram is determined by following the steps of Sec.~\ref{sec:flavor-symmetry}. The SU(3) flavor symmetric structure of the football diagram \football in terms of external Cartesian baryons $\psi_i$ (see also Fig.~\ref{fig:football-isospin}) has the form
\begin{equation}
	\mathcal M^{\football}[i,j;m,n]\coloneqq\sum_{p,q}^{'}H_2[q,p,m,i]H_2[q,p,n,j]\,.\label{eq:M-football}
\end{equation}
Again, the $'$ symbol indicates that we pick out the relevant $p$ and $q$ for the different meson types: $p,q= \{1,2,3 \}$ for a pion, $p,q= \{ 4,5,6,7\}$ for a kaon, and $p,q=8$ for an eta meson. For unequal meson types, both orderings of $p$ and $q$ are included.

Comparing the resulting potential
\begin{align}
	V^{\football}(B_1B_2\rightarrow B_1'B_2')&=\langle B_1'\vert i\rangle\langle B_2'\vert j\rangle\langle m\vert B_1\rangle\langle n\vert B_2\rangle\nonumber\\
	&\hspace{2cm}\times\sum_{p,q}^{'}H_2[q,p,m,i]H_2[q,p,n,j]\mathcal V^{\football}\, ,
\end{align}
to the more convenient notation in the isospin basis,
\begin{equation}
	V^{\football}(B_1B_2\rightarrow B_1'B_2')=(-)^{\#(\Sigma^+)}\sum_IC^{B_1B_2B_1'B_2'}(I)\mathcal{N}^{\football}\mathcal V^{\football}\,,
\end{equation}
we obtain
\begin{equation}
	\mathcal N^{\football}=\mathcal{I}^{\football}(I)\frac 1{(4f_0^2)^2}\,.\label{eq:football-isospin-factor}
\end{equation}
Here, the isospin factors $\mathcal I^{\football}(I)$ can be found in Tab.~\ref{tab:isospin-factors-football}. They differ from the results of Ref.~\cite{Haidenbauer:2013oca} by a factor of $-4$, which stems from a different choice of splitting up the Weinberg--Tomozawa vertex into the isospin-dependent and purely kinematic parts. We further verified that the isospin-dependent prefactors $\mathcal N^{\football}$, and thus in turn the isospin factors in Tab.~\ref{tab:isospin-factors-football}, fulfill the SU(3) symmetry relations of Tab.~\ref{tab:SU3-symmetry-irreducible-representations}, see the discussion in Sec.~\ref{sec:potential-isospin-basis}. Note that in Ref.~\cite{Haidenbauer:2013oca}, $K$ and $\overline K$ are listed as separate intermediate mesons, while in our results, we simply add them up.
\begin{table}
	\centering
	\caption{Isospin factors $\mathcal I^{\football}(I)$ for the different two-meson exchange football diagrams.}
	\label{tab:isospin-factors-football}
	\setlength{\tabcolsep}{1em}
	\begin{tabular}{ccccc}
		\br
		channel&\multirow{2}{*}{$\pi\pi$}&\multirow{2}{*}{$\pi K$}&\multirow{2}{*}{$\eta K$}&\multirow{2}{*}{$KK$}\\
		(isospin)&&&&\\
		\mr
		$NN\rightarrow NN$&&&&\\
		$(I=0)$&$6$&0&$0$&$-6$\\
		$(I=1)$&$-2$&0&0&$-10$\rule[-0.5em]{0pt}{1.2em}\\
		\rule{0pt}{1.2em}$\Lambda N\rightarrow \Lambda N$&&&&\\
		$(I=1/2)$&0&$-9/2$&$-9/2$&0\rule[-0.5em]{0pt}{1.2em}\\
		\rule{0pt}{1.2em}$\Lambda N\leftrightarrow \Sigma N$&&&&\\
		$(I=1/2)$&0&$9/2$&$9/2$&0\rule[-0.5em]{0pt}{1.2em}\\
		\rule{0pt}{1.2em}$\Sigma N \rightarrow \Sigma N$&&&&\\
		$(I=1/2)$&$8$&$3/2$&$3/2$&$4$\\
		$(I=3/2)$&$-4$&$-3$&$-3$&$-2$\\
		\br
		\end{tabular}
\end{table}	

\subsection{Spectral function}\label{sec:football-kinematics}

The spectral function of the \football can be conveniently derived using Cutkosky cutting rules. The alternative calculation using Feynman rules can be found in Appendix~\ref{sec:football-alternative}.

We start with the expression for the potential in the heavy baryon approach, see also Fig.~\ref{fig:football-kinematics},
\begin{align}
	\mathcal V^{\football}&=\frac i2\int\frac{d^4l_1}{(2\pi)^4}\frac{d^4l_2}{(2\pi)^4}\frac{\left[v\cdot(l_1-l_2)\right]\left[v\cdot(l_2-l_1)\right]}{\left[l_1^2-M_1^2+i\epsilon\right]\left[l_2^2-M_2^2+i\epsilon\right]}\nonumber\\
	&\hspace{2cm}\times(2\pi)^4\delta^{(4)}\left(p_1-p_{1'}-l_1-l_2\right)\,,
\end{align}
where $p_{1,1'}^\mu$ denote the four-momenta of the external baryons. The factor of $1/2$ is a symmetry factor, which, for unequal meson types, is compensated by considering both possible orderings of $p$ and $q$ in Eq.~(\ref{eq:M-football}). Next, we go into the reference frame specified in Sec.~\ref{sec:reference-frame}, then use Cutkosky cutting rules, and subsequently perform the $dl_{1,2}^0$ integrations with the appearing delta functions. As established in Eq.~(\ref{eq:disc-V-general}), the discontinuity reads
\begin{align}
	\text{disc}\left(\mathcal V^{\football}\right)&=\frac i2 \int \frac{d^3l_1}{(2\pi)^3}\frac{d^3l_2}{(2\pi)^3}\frac{\left[v\cdot(l_1-l_2)\right]^2}{2\omega_12\omega_2}\nonumber\\
	&\hspace{2cm}\times(2\pi)^3\delta^{(3)}(\mathbf l_1+\mathbf l_2)(2\pi)\delta(\mu-\omega_1-\omega_2)\,,\label{eq:discV_football_starting_point}
\end{align}
where $l_i^\mu=(\omega_i,\mathbf l_i)$. After performing one of the $d^3l_i$ integrations with the delta function, we obtain
\begin{align}
	\text{disc}\left(\mathcal V^{\football}\right)&=\frac i2 \int \frac{d^3l}{(2\pi)^3}\frac{\left[v_0(\omega_1-\omega_2)-2i\mathbf v\cdot\mathbf l\right]^2}{2\omega_12\omega_2}(2\pi)\delta(\mu-\omega_1-\omega_2)\,,
\end{align}
with $\omega_{i}=\sqrt{\mathbf l^2+M_i^2}$. As expected, no dependence on spin matrix expectation values appears, and the football diagram thus contributes only to the central potential. The remaining $d^3l$ integration can be performed in spherical coordinates. We first focus on the numerator in the square brackets. Using the definition of $v^\mu$ in Eq.~(\ref{eq:def-v}), we have
\begin{align}
	\left[v_0(\omega_1-\omega_2)-2i\mathbf v\cdot\mathbf l\right]^2
	&=v_0^2(\omega_1-\omega_2)^2-4i\vert \mathbf v\vert\vert\mathbf l\vert xv_0(\omega_1-\omega_2)-4\mathbf v^2\mathbf l^2 x^2\nonumber\\
	&=-4\mathbf l^2x^2+\frac{\delta m^2}{\mu^2}\left((\omega_1-\omega_2)^2+4\mathbf l^2x^2\right)+ix(\cdots)\,,
\end{align}
where $x=\cos\theta$ is the cosine of the angle between $\mathbf v=\hat e_z\vert\mathbf v\vert$ and $\mathbf l$ in spherical coordinates. Since we integrate $dx$ over the symmetric interval $[-1,1]$, we can discard the linear term. Next, we rewrite the delta function, together with some prefactors, as
\begin{align}
	\frac 1{2\omega_12\omega_2}&\delta(\mu-\omega_1-\omega_2)\nonumber\\
	&=\frac 1{2\omega_12\omega_2}\left\vert-\frac{\vert\mathbf l\vert}{\omega_1}-\frac{\vert\mathbf l\vert}{\omega_2}\right\vert^{-1}\delta\left(\vert \mathbf l\vert-\frac{\sqrt{(\mu^2-(M_1+M_2)^2)(\mu^2-(M_1-M_2)^2)}}{2\mu}\right)\nonumber\\
	&=\frac 1{4\vert\mathbf l\vert\mu}\delta\left(\vert\mathbf l\vert-\frac{w}2\right)\,.\label{eq:simplification-energy-delta-function}
\end{align}
Here, we defined the energy $w$ as
\begin{equation}
	w=\frac{\sqrt{(\mu^2-(M_1+M_2)^2)(\mu^2-(M_1-M_2)^2)}}\mu\,.
\end{equation}
Since $\omega_1+\omega_2\geq M_1+M_2$, Eq.~(\ref{eq:simplification-energy-delta-function}) directly leads to the normal threshold $\mu_\text{thr.}^\text{norm.}=M_1+M_2$. Below it, the two-meson phase space, and thus the normal contribution, vanishes. For later use, we also note that on the support of the delta function, the meson energies read $\omega_i=\sqrt{M_i^2+w^2/4}$.

Since our expression does not depend on the azimuthal angle, the $d\varphi$ integration is trivial. We use the delta function to perform the $d\vert\mathbf l\vert$ integration, while the remaining integration over $x=\cos\theta$ is a simple polynomial. After simplification, we arrive at
\begin{align}
	\text{disc}\left(\mathcal V^{\football}_C\right)&=\frac{-i}{48\pi}\frac{\sqrt{(\mu^2-(M_1+M_2)^2)(\mu^2-(M_1-M_2)^2)}^3}{\mu^4}\nonumber\\
	&\quad+\frac{i}{48\pi}\frac{\sqrt{(\mu^2-(M_1+M_2)^2)(\mu^2-(M_1-M_2)^2) }}{\mu^6} \delta m^2 \nonumber\\
	&\qquad\times \left(3\left(M_1^2-M_2^2\right)^2+(\mu^2-(M_1+M_2)^2)(\mu^2-(M_1-M_2)^2) \right)\nonumber\\
	&=2i\frac{1}{96\pi}\left\{ -\frac{w^3}\mu+\frac{\delta m^2}{\mu^2}\frac{w}\mu\left(3\frac{(M_1^2-M_2^2)^2}{\mu^2}+w^2\right)\right\}\,.
\end{align}
Using $\text{disc\,}\mathcal V^{\football}_C=2i\text{\,Im\,}\mathcal V^{\football}_C$ and $\rho_C^{\football}=\mathcal N^{\football}\text{\,Im\,}\mathcal V_C^{\football}$, we obtain the spectral function as
\begin{align}
	\rho^{\football}_C
	&=\frac{\mathcal N^{\football}}{96\pi}\left\{ -\frac{w^3}\mu+\frac{\delta m^2}{\mu^2}\frac{w}\mu\left(3\frac{(M_1^2-M_2^2)^2}{\mu^2}+w^2\right)\right\}\,,\label{eq:football-spectral-function-C}
\end{align}
which is verified in Appendix~\ref{sec:football-alternative} using a different method. The isospin-dependent prefactor $\mathcal N^{\football}$ can be found in Eq.~(\ref{eq:football-isospin-factor}). For $\delta m=0$, we of course reproduce the well-known results from previous calculations~\cite{Haidenbauer:2013oca,Petschauer2011,Petschauer:2020urh}.
\section{Triangle diagrams}\label{sec:triangles}

To calculate the triangle diagrams, we split them into $V^{\trileft}_I=\mathcal N^{\trileft}\mathcal V^{\trileft}$, and analogously for \mbox{\triright.} The calculation of the isospin-dependent prefactors $\mathcal N^{\trileft}$ and $\mathcal N^{\triright}$ is detailed in Sec.~\ref{sec:triangles-isospin}, following the formalism of Sec.~\ref{sec:flavor-symmetry}. The kinematic potentials $\mathcal V^{\trileft}$ and $\mathcal V^{\triright}$ are then computed in Secs.~\ref{sec:triangles-kinematics-normal} and~\ref{sec:triangles-kinematics-anomalous}, using the method of Sec.~\ref{sec:calculation-strategy}.

\subsection{Isospin-dependent part}\label{sec:triangles-isospin}

\begin{figure}
	\centering
	\begin{subfigure}{0.49\textwidth}
		\centering
		\resizebox{0.995\linewidth}{!}{\begin{tikzpicture}
			\useasboundingbox (-0.6,-1.8) rectangle (2.6,1.8);
			\begin{feynman}
				\def \l{1.5cm}
				\def\o{2.cm}
				\def\u{0.6cm}
				\vertex at (0,-\l) (ld) {$m$};
				\vertex at (0,0) (lm);
				\vertex at (0,\l) (lu) {$i$};
				\vertex at (0,\u) (lum);
				\vertex at (0,-\u) (ldm);
				\vertex at (\o,-\l) (rd) {$n$};
				\vertex at (\o,0) (rm);
				\vertex at (\o,\l) (ru) {$j$};
				\vertex at (\o,\u) (rum);
				\vertex at (\o,-\u) (rdm);
				\diagram* {
					(ld)--[fermion](ldm),
					(ldm)--[fermion,edge label=$b$](lum),
					(lum)--[fermion](lu),
					(rd)--[fermion](rm),
					(rm)--[fermion](ru),
					(lum)--[dashed,edge label=$p$](rm),
					(rm)--[dashed,edge label=$q$](ldm),
				};
			\end{feynman}
		\end{tikzpicture}
		\begin{tikzpicture}
			\useasboundingbox (-0.6,-1.8) rectangle (2.6,1.8);
			\begin{feynman}
				\def \l{1.5cm}
				\def\o{2.cm}
				\def\u{0.6cm}
				\vertex at (0,-\l) (ld) {$m$};
				\vertex at (0,0) (lm);
				\vertex at (0,\l) (lu) {$i$};
				\vertex at (0,\u) (lum);
				\vertex at (0,-\u) (ldm);
				\vertex at (\o,-\l) (rd) {$n$};
				\vertex at (\o,0) (rm);
				\vertex at (\o,\l) (ru) {$j$};
				\vertex at (\o,\u) (rum);
				\vertex at (\o,-\u) (rdm);
				\diagram* {
					(rd)--[fermion](rdm),
					(rum)--[anti fermion,edge label=$b$](rdm),
					(rum)--[fermion](ru),
					(ld)--[fermion](lm),
					(lm)--[fermion](lu),
					(rdm)--[dashed,edge label=$q$](lm),
					(lm)--[dashed,edge label=$p$](rum),
				};
			\end{feynman}
		\end{tikzpicture}}
		\caption{}
		\label{fig:truncated-feynman-diagram-triangles}
	\end{subfigure}
	\hfill 
	\begin{subfigure}{0.49\textwidth}
	\centering
	\resizebox{0.995\linewidth}{!}{\begin{tikzpicture}
		\useasboundingbox (-0.6,-1.8) rectangle (2.6,1.8);
		\begin{feynman}
			\def \l{1.5cm}
			\def\o{2.cm}
			\def\u{0.6cm}
			\vertex at (0,-\l) (ld);
			\vertex at (0,0) (lm);
			\vertex at (0,\l) (lu) ;
			\vertex at (0,\u) (lum);
			\vertex at (0,-\u) (ldm);
			\vertex at (\o,-\l) (rd);
			\vertex at (\o,0) (rm);
			\vertex at (\o,\l) (ru) ;
			\vertex at (\o,\u) (rum);
			\vertex at (\o,-\u) (rdm);
			\diagram* {
				(ld)--[fermion](ldm),
				(ldm)--[fermion,momentum=$k$](lum),
				(lum)--[fermion](lu),
				(rd)--[fermion](rm),
				(rm)--[fermion](ru),
				(lum)--[dashed,momentum={[arrow shorten=.2] $l_2$}](rm),
				(ldm)--[dashed,momentum'={[arrow shorten=.2] $l_1$}](rm),
			};
		\end{feynman}
	\end{tikzpicture}
	\begin{tikzpicture}
		\useasboundingbox (-0.6,-1.8) rectangle (2.6,1.8);
		\begin{feynman}
			\def \l{1.5cm}
			\def\o{2.cm}
			\def\u{0.6cm}
			\vertex at (0,-\l) (ld) ;
			\vertex at (0,0) (lm);
			\vertex at (0,\l) (lu) ;
			\vertex at (0,\u) (lum);
			\vertex at (0,-\u) (ldm);
			\vertex at (\o,-\l) (rd) ;
			\vertex at (\o,0) (rm);
			\vertex at (\o,\l) (ru) ;
			\vertex at (\o,\u) (rum);
			\vertex at (\o,-\u) (rdm);
			\diagram* {
				(rd)--[fermion](rdm),
				(rdm)--[fermion,momentum'=$\bar k$](rum),
				(rum)--[fermion](ru),
				(ld)--[fermion](lm),
				(lm)--[fermion](lu),
				(lm)--[dashed,momentum'={[arrow shorten=.2] $l_1$}](rdm),
				(lm)--[dashed,momentum={[arrow shorten=.2] $l_2$}](rum),
			};
		\end{feynman}
	\end{tikzpicture}}
	\caption{}
	\label{fig:triangle-diagram-kin}
	\end{subfigure}
	\caption{Triangle diagrams. (a) Notation for isospin-dependent part: In Cartesian fields $\psi_m\psi_n\rightarrow \psi_i\psi_j$ with exchanged mesons $\phi_p$, $\phi_q$, while the intermediate baryon is of the type $\psi_b$. (b) Notation for the kinematic potentials: The exchanged mesons have momenta $l_1$ and $l_2$, while the intermediate baryon has momenta $k$ and $\bar k$, for \trileft and \triright, respectively.}
	\label{fig:triangle}
\end{figure}
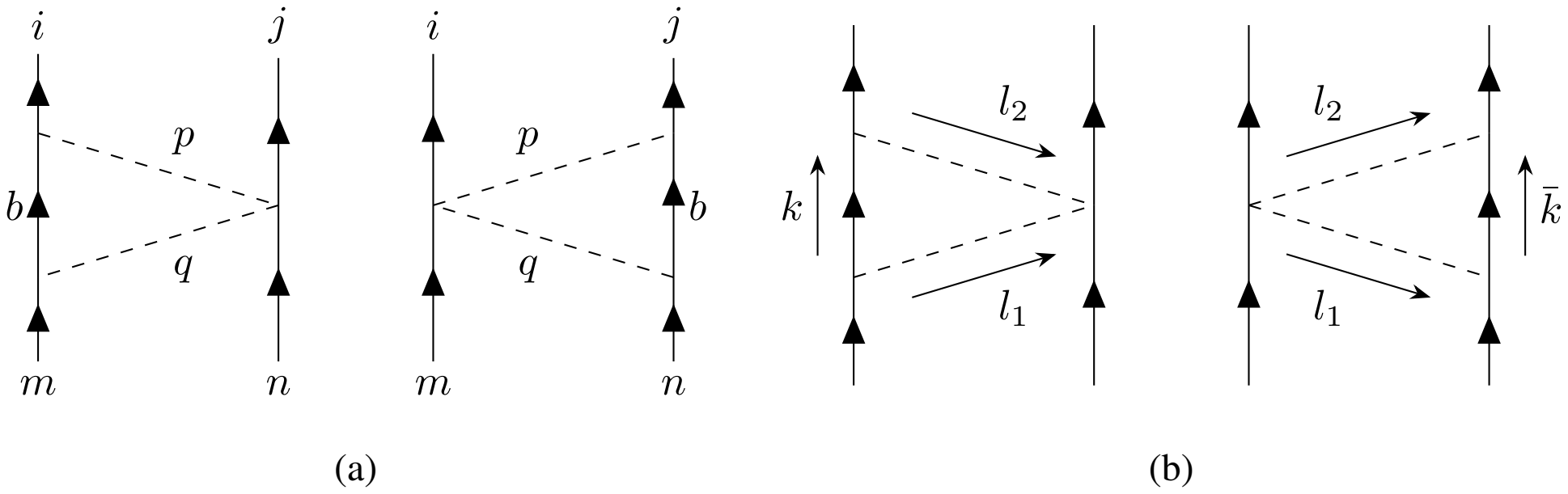

The isospin-dependent parts of the triangle diagrams with intermediate octet baryons (denoted by \trileft and \triright) in terms of external $\psi_i$ (see also Fig.~\ref{fig:truncated-feynman-diagram-triangles}) are 
\begin{align}
	\mathcal M^{\trileft }[i,j;m,n]&\coloneqq\sum_{p,q,b}^{'}H_1[p,b,i]H_1[q,m,b]H_2[q,p,n,j]\,, \\
	\mathcal M^{\triright }[i,j;m,n]&\coloneqq\sum_{p,q,b}^{'}H_1[p,b,j]H_1[q,n,b]H_2[q,p,m,i]\,.
\end{align}
The $'$ symbol indicates that we will pick out the relevant $p$, $q$, and $b$ for the process considered. Recall that, for the meson indices $p$ and $q$, we use $p,q= \{1,2,3 \}$ for a pion, $p,q= \{ 4,5,6,7\}$ for a kaon, and $p,q=8$ for an eta meson. Similarly, $b=\{ 1,2,3\}$ for an intermediate $\Sigma$ baryon, $b=8$ for an intermediate $\Lambda$ baryon, and $b=\{4,5,6,7\} $ for both intermediate nucleon and cascade particles.

Consequently, the potentials of the particle process $B_1B_2\rightarrow B_1'B_2'$ for the triangle diagrams are
\begin{align}
	V^{\trileft}(B_1B_2\rightarrow B_1'B_2')&=\langle B_1'\vert i\rangle\langle B_2'\vert j\rangle\langle m\vert B_1\rangle\langle n\vert B_2\rangle \nonumber\\
	&\hspace{2cm}\times\sum_{p,q,b}^{'}H_1[p,b,i]H_1[q,m,b]H_2[q,p,n,j]\mathcal V^{\trileft}\,,\label{eq:V-triangleleft-def-1}\\
	V^{\triright}(B_1B_2\rightarrow B_1'B_2')&=\langle B_1'\vert i\rangle\langle B_2'\vert j\rangle\langle m\vert B_1\rangle\langle n\vert B_2\rangle \nonumber\\
	&\hspace{2cm}\times\sum_{p,q,b}^{'}H_1[p,b,j]H_1[q,n,b]H_2[q,p,m,i]\mathcal V^{\triright}\,.\label{eq:V-triangleright-def-1}
\end{align}

It is more convenient to express our results in the isospin basis,
\begin{align}
	V^{\trileft}(B_1B_2\rightarrow B_1'B_2')&=(-)^{\#(\Sigma^+)}\sum_I C^{B_1B_2B_1'B_2'} (I)\mathcal N^{\trileft}\mathcal V^{\trileft}\,,\\
	V^{\triright}(B_1B_2\rightarrow B_1'B_2')&=(-)^{\#(\Sigma^+)}\sum_I C^{B_1B_2B_1'B_2'} (I)\mathcal N^{\triright}\mathcal V^{\triright}\,,
\end{align}
where
\begin{align}
	\mathcal N^{\trileft}&= \mathcal I^{\trileft}(I) f_{B_1B_IP_1}f_{B_IB_1'P_2}\frac 1{4f_0^2}\,,\label{eq:triangle-left-isospin}\\
	\mathcal N^{\triright}&= \mathcal I^{\triright}(I) f_{B_2B_IP_1}f_{B_IB_2'P_2}\frac 1{4f_0^2}\,.\label{eq:triangle-right-isospin}
\end{align}
Following our notation for mesons, the meson $P_1$ has label $q$ and $P_2$ has label $p$. The isospin factors $\mathcal I^{\trileft}(I)$ and $\mathcal I^{\triright}(I)$ can be found in Tab.~\ref{tab:isospin-factors-triangles}. Note that the calculation of the isospin factors for \trileft diagrams with both intermediate $N$ and $\Xi$ states is a bit more subtle. For the calculation in \textit{Mathematica}~\cite{Mathematica}, both $N$ and $\Xi$ are assigned the same label $b=\{4,5,6,7\}$; therefore, the results are mixed and need to be disentangled. E.g., for the process $\Lambda p\rightarrow \Lambda p$, we have the final result
\begin{equation}
 \frac{-12f^2(-1+\alpha)\alpha}{4f_0^2}\overset{!}{=}\frac{C^{\Lambda p\Lambda p}}{4f_0^2} \left(\mathcal I^{\trileft}_N f_{N\Lambda K}^2+\mathcal I^{\trileft}_\Xi f_{\Xi\Lambda K}^2\right)\,.
\end{equation}
Using $C^{\Lambda p\Lambda p}=1$, $f_{N\Lambda K}=-(1+2\alpha)f/\sqrt 3$, and $f_{\Xi\Lambda K}=(4\alpha-1)f/\sqrt 3$, and comparing the coefficients of the polynomial in $\alpha$, we obtain the correct results $\mathcal I^{\trileft}_N=3$ and $\mathcal I^{\trileft}_\Xi=-3$, see Tab.~\ref{tab:isospin-factors-triangles}. Compared to the isospin factors in Ref.~\cite{Haidenbauer:2013oca}, we need to multiply our results by a factor of 2. This is consistent with their different choice of separating the Weinberg--Tomozawa vertex into an isospin-dependent and kinematic part\footnote{The careful reader will notice that Ref.~\cite{Haidenbauer:2013oca} used, in fact, different choices for the separation of the Weinberg--Tomozawa vertex into an isospin-dependent and kinematic part for the football and triangle diagrams.}. We further verified that the sum of the resulting isospin-dependent prefactors, $\mathcal N^{\trileft}+\mathcal N^{\triright}$, fulfills the SU(3) symmetry relations of Tab.~\ref{tab:SU3-symmetry-irreducible-representations}, which in turn confirms the isospin factors of Tab.~\ref{tab:isospin-factors-triangles}, see Sec.~\ref{sec:potential-isospin-basis}.

Instead of calculating all isospin factors explicitly, we can perform general considerations based on symmetry arguments and possible vertices: 
\begin{enumerate}[label=(\roman*), ref=(\roman*)]
	\item \label{en:blank} Because of strangeness conservation, strangeness exchange diagrams \trileft and \triright do not contribute to $NN\rightarrow NN$. In Tab.~\ref{tab:isospin-factors-triangles}, diagrams that conflict with strangeness conservation and, therefore, have vanishing isospin factors, occupy empty space in the table.
	\item \label{en:--} There is a handful of zero-valued vertices, even though they would conserve strangeness. For the axial-vector vertex type, these are $\Lambda\Lambda \pi $ and $\Lambda\Sigma \eta$ vertices. This feature is related to isospin conservation: The coupling of the isospin of two $\Lambda$ baryons is $I_\Lambda\otimes I_\Lambda= 0\otimes 0=0$, which cannot couple to the isospin of a pion, $I_\pi=1$. Likewise, the coupling of a $\Lambda$ and a $\Sigma$ is $I_\Lambda\otimes I_\Sigma=0\otimes 1=1$, which cannot couple to the isospin of an eta meson, $I_\eta=0$. Diagrams that include this type of zero-valued vertices \textit{and} would otherwise be allowed by strangeness conservation are depicted with ``--'' in Tab.~\ref{tab:isospin-factors-triangles}. 
	\item \label{en:/} Another type of zero-valued vertex appears for the Weinberg--Tomozawa vertices, namely the $BB'\eta\eta$, $BB'\eta\pi$, $\Lambda\Lambda MM'$, and $\Lambda\Sigma MM'$ transitions for arbitrary baryons $B,B'$ and mesons $M,M'$. This also explains the absence of $\eta\eta$ and $\pi\eta$ exchange triangle diagrams. Diagrams involving such zero-valued vertices, which would otherwise be allowed by strangeness conservation, are depicted with ``$/$'' in Tab.~\ref{tab:isospin-factors-triangles}. 
	\item[(iv)] If we compare the \trileft and \triright isospin parts of the potential, they only differ in exchanging $i\leftrightarrow j$ and $m\leftrightarrow n$. For $NN\rightarrow NN$, this effectively changes nothing, as going from \trileft to \triright merely changes the external baryons, which are the same. For the strangeness exchange cases (i.e., $K\pi$ and $K\eta$) of $\Lambda N\rightarrow N\Lambda$ and $\Sigma N\rightarrow N\Sigma$, we encounter a similar situation. Therefore, the \trileft and \triright diagrams have the same isospin factors for these cases.
\end{enumerate}

\begin{table}
	\centering
	\caption{Isospin factors $\mathcal I^{\trileft}(I)$ and $\mathcal I^{\triright}(I)$ for the two-meson exchange triangle diagrams. The order of the mesons does not matter here. Most zero-valued diagrams can be classified following the enumeration in the main text:~\ref{en:blank} blank spaces refer to diagrams forbidden by strangeness conservation,~\ref{en:--} dashes ``--'' refer to vanishing diagrams due to zero-valued axial-vector vertices,~\ref{en:/} slashes ``$/$'' refer to vanishing diagrams due to zero-valued Weinberg--Tomozawa vertices.}
	\label{tab:isospin-factors-triangles}
	\resizebox{\textwidth}{!}{
	\begin{tabular}{@{\hspace{.2em}}cc @{\extracolsep{\halffill}} c |cccc @{\extracolsep{\halffill}} c |cccc@{\hspace{.2em}}}
		\specialrule{1pt}{0pt}{0pt}
		\rule{0pt}{1.2em}channel&\multirow{2}{*}{$B_I$}&&\multirow{2}{*}{$\pi\pi \,{\triright}$}&\multirow{2}{*}{$\pi K \,{\triright}$}&\multirow{2}{*}{$\eta K \,{\triright}$}&\multirow{2}{*}{$KK \,{\triright}$}&&\multirow{2}{*}{$\pi\pi \,{\trileft}$}&\multirow{2}{*}{$\pi K \,{\trileft}$}&\multirow{2}{*}{$\eta K \,{\trileft}$}&\multirow{2}{*}{$KK \,{\trileft}$}\\
		(isospin)&&&&&&&&&&&\rule[-0.5em]{0pt}{1.2em}\\\hline
		\rule{0pt}{1.2em}$NN\rightarrow NN$&&&&&&&&&&&\\
		$(I=0)$&$N$&&$6$&&&&&6&&&\\
		&$\Sigma$&&&&&$-6$&&&&&$-6$\\
		&$\Lambda$&&&&&0&&&&&0\rule[-0.5em]{0pt}{1.2em}\\
		\rule{0pt}{1.2em}$(I=1)$&$N$&&$-2$&&&&&$-2$&&&\\		
		&$\Sigma$&&&&&$-4$&&&&&$-4$\\
		&$\Lambda$&&&&&$-2$&&&&&$-2$\rule[-0.5em]{0pt}{1.2em}\\\hline
		\rule{0pt}{1.2em}$\Lambda N\rightarrow \Lambda N$&&&&&&&&&&&\\
		$(I=1/2)$&$N$&&/&$3\sqrt 3/2$&$3/2$&&&&$3\sqrt 3/2$&$3/2$&3\\
		&$\Sigma$&&&$-3\sqrt 3/2$&--&/&&0&$-3\sqrt 3 /2$&--&\\
		&$\Lambda$&&&--&$-3/2$&/&&--&--&$-3/2$&\\
		&$\Xi$&&&&&&&&&&$-3$\rule[-0.5em]{0pt}{1.2em}\\\hline
		\rule{0pt}{1.2em}$\Lambda N\rightarrow \Sigma N$&&&&&&&&&&&\\
		$(I=1/2)$&$N$&&/&$3/2$&$-3\sqrt 3/2$&&&&$-3\sqrt 3/2$&$-3/2$&$-\sqrt 3$\\
		&$\Sigma$&&&$-3$&$3\sqrt 3/2$&/&&$2\sqrt 3$&$3\sqrt 3/2$&--&\\
		&$\Lambda$&&&$3/2$&--&/&&--&--&$3/2$&\\
		&$\Xi$&&&&&&&&&&$-\sqrt 3$\rule[-0.5em]{0pt}{1.2em}\\\hline
		\rule{0pt}{1.2em}$\Sigma N\rightarrow \Lambda N$&&&&&&&&&&&\\
		$(I=1/2)$&$N$&&/&$-3\sqrt 3/2$&$-3/2$&&&&$3/2$&$-3\sqrt 3/2$&$-\sqrt 3$\\
		&$\Sigma$&&&$3\sqrt 3/2$&--&/&&$2\sqrt 3$&$-3$&$3\sqrt 3/2$&\\
		&$\Lambda$&&&--&$3/2$&/&&--&$3/2$&--&\\
		&$\Xi$&&&&&&&&&&$-\sqrt 3$\rule[-0.5em]{0pt}{1.2em}\\\hline
		\rule{0pt}{1.2em}$\Sigma N \rightarrow \Sigma N$&&&&&&&&&&&\\
		$(I=1/2)$&$N$&&$8$&$1/2$&$-\sqrt 3/2$&&&&$1/2$&$-\sqrt 3/2$&5\\
		&$\Sigma$&&&$-1$&$\sqrt 3/2$&$-2$&&2&$-1$&$\sqrt 3/2$&\\
		&$\Lambda$&&&$1/2$&--&2&&2&$1/2$&--&\\
		&$\Xi$&&&&&&&&&&$-1$\rule[-0.5em]{0pt}{1.2em}\\
		\rule{0pt}{1.2em}$(I=3/2)$&$N$&&$-4$&$-1$&$\sqrt 3$&&&&$-1$&$\sqrt 3$&2\\
		&$\Sigma$&&&2&$-\sqrt 3$&1&&$-1$&2&$-\sqrt 3$&\\
		&$\Lambda$&&&$-1$&--&$-1$&&$-1$&$-1$&--&\\
		&$\Xi$&&&&&&&&&&$-4$\rule[-0.5em]{0pt}{1.2em}\\
		\specialrule{1pt}{0pt}{0pt}
		\end{tabular}}
\end{table}	

We now focus on the case where we have an intermediate decuplet baryon. The isospin-dependent parts for external $\psi_i$ are

\begin{align}
	\mathcal M^{\trileftdec }[i,j;m,n]&\coloneqq\sum_{p,q,t}^{'}H^\text{dec}_\text{in} [p,t,i]H^\text{dec}_\text{out}[q,m,t]H_2[q,p,n,j]\,, \\
	\mathcal M^{\trirightdec }[i,j;m,n]&\coloneqq\sum_{p,q,t}^{'}H^\text{dec}_\text{in} [p,t,j]H^\text{dec}_\text{out}[q,n,t]H_2[q,p,m,i]\,.
\end{align}
The $'$ symbol indicates that we pick out the relevant $p$, $q$, and $t$ for the process considered. Recall that, for the meson indices $p$ and $q$, we use $p,q= \{1,2,3 \}$ for a pion, $p,q= \{ 4,5,6,7\}$ for a kaon, and $p,q=8$ for an eta meson. For the decuplet baryons, we use $t=\{ 1,2,3,4\}$ for an intermediate $\Delta$, $t=\{5,6,7 \}$ for an intermediate $\Sigma^*$, $t= \{8,9 \}$ for an intermediate $\Xi^*$, and $t=10 $ for an intermediate $\Omega$.

Then, the potentials of the process $B_1B_2\rightarrow B_1'B_2'$ for the triangle diagrams with an intermediate decuplet baryon have the form
\begin{align}
	V^{\trileftdec}(B_1B_2\rightarrow B_1'B_2')&=\langle B_1'\vert i\rangle\langle B_2'\vert j\rangle\langle m\vert B_1\rangle\langle n\vert B_2\rangle \nonumber\\
	&\hspace{1cm}\times\sum_{p,q,t}^{'}H^\text{dec}_\text{in} [p,t,i]H^\text{dec}_\text{out}[q,m,t]H_2[q,p,n,j]\mathcal C\,\mathcal V^{\trileft}\,,\\
	V^{\trirightdec}(B_1B_2\rightarrow B_1'B_2')&=\langle B_1'\vert i\rangle\langle B_2'\vert j\rangle\langle m\vert B_1\rangle\langle n\vert B_2\rangle \nonumber\\
	&\hspace{1cm}\times\sum_{p,q,t}^{'}H^\text{dec}_\text{in} [p,t,j]H^\text{dec}_\text{out}[q,n,t]H_2[q,p,m,i]\mathcal C\,\mathcal V^{\triright}\,.
\end{align}
Following the same steps as in the octet case, we can reexpress our results in the isospin basis,
\begin{align}
	V^{\trileftdec}(B_1B_2\rightarrow B_1'B_2')&=(-)^{\#(\Sigma^+)}\sum_I C^{B_1B_2B_1'B_2'} (I)\mathcal N^{\trileftdec}\mathcal V^{\trileft}\,,\\
	V^{\trirightdec}(B_1B_2\rightarrow B_1'B_2')&=(-)^{\#(\Sigma^+)}\sum_I C^{B_1B_2B_1'B_2'} (I)\mathcal N^{\trirightdec}\mathcal V^{\triright}\,,
\end{align}
where, by comparing, we obtain
\begin{align}
	\mathcal N^{\trileftdec}&=\mathcal C\, \mathcal I^{\trileftdec}(I) \left(\frac{h_A}{2f_0}\right)^2\frac 1{4f_0^2}\,,\label{eq:triangle-left-dec-isospin}\\
	\mathcal N^{\trirightdec}&=\mathcal C\, \mathcal I^{\trirightdec}(I) \left(\frac{h_A}{2f_0}\right)^2\frac 1{4f_0^2}\,.\label{eq:triangle-right-dec-isospin}
\end{align}
Here, the factor of $\mathcal C=\mathcal C_C =2/3$ comes from the spin-$3/2$ structure, as compared to the spin-$1/2$ baryons: For an intermediate decuplet baryon, we have $\mathcal S^i\mathcal S^{j\dagger}=(2\delta^{ij}-i\epsilon^{ijk}\sigma^k)/3$ (for octet baryons $\sigma^i\sigma^j=\delta^{ij}+i\epsilon^{ijk}\sigma^k$), and, since the triangle diagrams only contribute to the central potential, we obtain the factor of $2/3$. The resulting isospin factors can be found in Tab.~\ref{tab:isospin-factors-triangles-dec}. We verified that the sum of the resulting isospin-dependent prefactors, $\mathcal N^{\trileftdec}+\mathcal N^{\trirightdec}$, and thus in turn the isospin factors of Tab.~\ref{tab:isospin-factors-triangles-dec}, fulfill the SU(3) symmetry relations of Tab.~\ref{tab:SU3-symmetry-irreducible-representations}, see Sec.~\ref{sec:potential-isospin-basis}.

To the best of our knowledge, there are no results in the literature for a general SU(3) case, to which we can compare our results of the isospin factors in Tab.~\ref{tab:isospin-factors-triangles-dec}\,\footnote{Refs.~\cite{Petschauer2011,Petschauer:2013axa} work in the particle basis and do not provide isospin factors.}. Such a comparison is, however, still possible for intermediate $N$ and $\Delta$ baryons. It is possible to extract the corresponding isospin factors from Refs.~\cite{Kaiser:1997mw,Kaiser:1998wa}. Their results can additionally be reproduced by examining the isospin structure of a triangle diagram with an intermediate nucleon,
\begin{equation}
	\epsilon^{abc}\tau_i^c\tau_j^b\tau_j^a=-2i\boldsymbol{\tau_i}\cdot\boldsymbol{\tau_j}\,.
\end{equation}
If we have an intermediate $\Delta$ baryon, we obtain 
\begin{equation}
	\epsilon^{abc}\tau_i^c T_j^b T_j^{a\dagger}=-2i\left(-\frac 13\right)\boldsymbol{\tau_i}\cdot \boldsymbol{\tau_j}\,,
\end{equation}
where we used $T^iT^{j\dagger}=(2\delta^{ij}-i\epsilon^{ijk}\tau^k)/3$ for the isospin-3/2-to-isospin-1/2 transition matrix $T$. Consequently, for the $NN$ system with an intermediate $\Delta$, we expect
\begin{equation}
	\mathcal I^{\trileftdec}=-\frac 13 \mathcal I^{\trileft}\,,\qquad\qquad\mathcal I^{\trirightdec}=-\frac 13 \mathcal I^{\triright}\,.
\end{equation}
Taking the isospin factors from Tabs.~\ref{tab:isospin-factors-triangles} and~\ref{tab:isospin-factors-triangles-dec}, we obtain
\begin{align}
	\mathcal I^{\trileftdec}(1)&=\frac 23=-\frac 13 (-2) =-\frac 13 \mathcal I^{\trileft}(1)\,,\qquad\mathcal I^{\trileftdec}(0)=-2=-\frac 13 6 =-\frac 13 \mathcal I^{\trileft}(0)\,,
\end{align}
which is consistent with these expectations.

We also comment on the possible vertices. The isospin $I_P$ of the exchanged meson $P$ must coincide with the coupling of the isospins of the octet $B$ and decuplet baryon $T$, i.e., $I_P\in I_T\otimes I_B$. Then, we obtain the same possible vertices for the $\Sigma^*$ and $\Xi^*$ as compared to the corresponding octet particles, $I_\Sigma=I_{\Sigma^*}=1$ and $I_\Xi=I_{\Xi^*}=1/2$. The $\Delta$ baryon has four states, i.e., $I_\Delta=3/2$, and therefore
\begin{gather}
	I_\Delta\otimes I_N=2\oplus 1\,,\qquad\quad I_\Delta\otimes I_\Sigma=\frac 52\oplus \frac 32\oplus \frac 12\,,\qquad\quad I_\Delta\otimes I_\Lambda=\frac 32\,.
\end{gather}
Consequently, the only possible $TBP$ vertices (see Lagrangian in Eq.~(\ref{eq:lagrangian-TBP})) including a $\Delta$ are $\Delta N \pi$ and $\Delta\Sigma K$. No vertices with a $\Lambda$ baryon or an eta meson exist due to isospin conservation, and also no $\Delta\Xi P$ vertex is possible due to strangeness conservation.

\begin{table}
	\centering
	\caption{Isospin factors $\mathcal I^{\trileftdec}(I)$ and $\mathcal I^{\trirightdec}(I)$ for the two-meson exchange triangle diagrams with intermediate decuplet baryons. The order of the mesons does not matter here. For the notation of zero-valued diagrams indicated by blank spaces, dashes ``--'', and slashes ``$/$'', see Tab.~\ref{tab:isospin-factors-triangles}.}
	\label{tab:isospin-factors-triangles-dec}
	\setlength{\tabcolsep}{.8em}
	\resizebox{\textwidth}{!}{
	\begin{tabular}{@{\hspace{.2em}}cc @{\extracolsep{\halffill}} c |cccc @{\extracolsep{\halffill}} c |cccc@{\hspace{.2em}}}
		\specialrule{1pt}{0pt}{0pt}
		\rule{0pt}{1.2em}channel&\multirow{2}{*}{$T_I$}&&\multirow{2}{*}{$\pi\pi \,{\trirightdec}$}&\multirow{2}{*}{$\pi K \,{\trirightdec}$}&\multirow{2}{*}{$\eta K \,{\trirightdec}$}&\multirow{2}{*}{$KK \,{\trirightdec}$}&&\multirow{2}{*}{$\pi\pi \,{\trileftdec}$}&\multirow{2}{*}{$\pi K \,{\trileftdec}$}&\multirow{2}{*}{$\eta K \,{\trileftdec}$}&\multirow{2}{*}{$KK \,{\trileftdec}$}\\
		(isospin)&&&&&&&&&&&\rule[-0.5em]{0pt}{1.2em}\\\hline
		\rule{0pt}{1.2em}$NN\rightarrow NN$&&&&&&&&&&&\\
		$(I=0)$&$\Delta$&&$-2$&&&&&$-2$&&&\\
		&$\Sigma^*$&&&&&$-1$&&&&&$-1$\rule[-0.5em]{0pt}{1.2em}\\
		\rule{0pt}{1.2em}$(I=1)$&$\Delta$&&$2/3$&&&&&$2/3$&&&\\		
		&$\Sigma^*$&&&&&$-2/3$&&&&&$-2/3$\rule[-0.5em]{0pt}{1.2em}\\\hline
		\rule{0pt}{1.2em}$\Lambda N\rightarrow \Lambda N$&&&&&&&&&&&\\
		$(I=1/2)$&$\Delta$&&/&--&--&&&&--&--&--\\
		&$\Sigma^*$&&&$3/4$&--&/&&0&$3/4$&--&\\
		&$\Xi^*$&&&&&&&&&&$-3/2$\rule[-0.5em]{0pt}{1.2em}\\\hline
		\rule{0pt}{1.2em}$\Lambda N\rightarrow \Sigma N$&&&&&&&&&&&\\
		$(I=1/2)$&$\Delta$&&/&$2$&--&&&&--&--&--\\
		&$\Sigma^*$&&&$-1/2$&$3/4$&/&&$-1$&$-3/4$&--&\\
		&$\Xi^*$&&&&&&&&&&$-1/2$\rule[-0.5em]{0pt}{1.2em}\\\hline
		\rule{0pt}{1.2em}$\Sigma N\rightarrow \Lambda N$&&&&&&&&&&&\\
		$(I=1/2)$&$\Delta$&&/&--&--&&&&$2$&--&--\\
		&$\Sigma^*$&&&$-3/4$&--&/&&$-1$&$-1/2$&$3/4$&\\
		&$\Xi^*$&&&&&&&&&&$-1/2$\rule[-0.5em]{0pt}{1.2em}\\\hline
		\rule{0pt}{1.2em}$\Sigma N \rightarrow \Sigma N$&&&&&&&&&&&\\
		$(I=1/2)$&$\Delta$&&$-8/3$&$2/3$&--&&&&$2/3$&--&$4/3$\\
		&$\Sigma^*$&&&$-1/6$&$1/4$&$-1/3$&&$1/3$&$-1/6$&$1/4$&\\
		&$\Xi^*$&&&&&&&&&&$-1/6$\rule[-0.5em]{0pt}{1.2em}\\
		\rule{0pt}{1.2em}$(I=3/2)$&$\Delta$&&$4/3$&$-4/3$&--&&&&$-4/3$&--&$7/3$\\
		&$\Sigma^*$&&&$1/3$&$-1/2$&$1/6$&&$-1/6$&$1/3$&$-1/2$&\\
		&$\Xi^*$&&&&&&&&&&$-2/3$\rule[-0.5em]{0pt}{1.2em}\\
		\specialrule{1pt}{0pt}{0pt}
		\end{tabular}}
\end{table}	

\subsection{Spectral function of the normal contribution}\label{sec:triangles-kinematics-normal}

The spectral functions of the triangle diagrams \trileft and \triright are derived using Cutkosky cutting rules. An alternative calculation using Feynman rules is presented in Appendix~\ref{sec:triangles-alternative}.

Using the heavy-baryon Feynman rules, we start with
\begin{align}
	\mathcal V^{\trileft}&=i\int\frac{d^4l_1}{(2\pi)^4}\frac{d^4l_2}{(2\pi)^4}\frac{v\cdot(l_1-l_2)}{\left[l_1^2-M_1^2+i\epsilon\right]\left[l_2^2-M_2^2+i\epsilon\right]}\frac{\bar u_v 2S\cdot l_2 P_v^+2S\cdot l_1 u_v}{\delta_1-v\cdot l_1+i\epsilon}\nonumber\\
	&\hspace{2cm}\times(2\pi)^4\delta^{(4)}\left(p_1-p_{1'}-l_1-l_2\right)\,,\\
	\mathcal V^{\triright}&=i\int\frac{d^4l_1}{(2\pi)^4}\frac{d^4l_2}{(2\pi)^4}\frac{v\cdot(-l_1+l_2)}{\left[l_1^2-M_1^2+i\epsilon\right]\left[l_2^2-M_2^2+i\epsilon\right]}\frac{\bar u_v 2S\cdot l_2 P_v^+2S\cdot l_1 u_v}{\delta_2+v\cdot l_1+i\epsilon}\nonumber\\
	&\hspace{2cm}\times(2\pi)^4\delta^{(4)}\left(p_1-p_{1'}-l_1-l_2\right)\,.
\end{align}
Here, we obtained the heavy-baryon propagator for \trileft as follows. From momentum conservation, the intermediate baryon has the momentum $k^\mu=p_1^\mu-l_1^\mu$. Naturally, we can express the intermediate baryon momentum via $k^\mu=m_{1I}v^\mu+\tilde k^\mu$, where $m_{1I}$ is the mass of the intermediate baryon and $\tilde k^\mu$ a residual momentum satisfying $\vert\tilde k\cdot v\vert\ll m_{1I}$. The heavy-baryon propagator for \trileft is then given by
\begin{equation}
	\frac 1{v\cdot\tilde k+i\epsilon}=\frac 1{-v\cdot l_1+v\cdot p_1-m_{1I}+i\epsilon}=\frac 1{\delta_1-v\cdot l_1+i\epsilon}\,,
\end{equation}
where $\delta_1=m_1-m_{1I}$. Likewise, for \triright, the intermediate baryon has momentum $\bar k^\mu=p_2^\mu+l_1^\mu=m_{2I}v^\mu+\tilde{\bar k}^\mu$. Then, the heavy-baryon propagator for \triright reads
\begin{equation}
	\frac 1{v\cdot\tilde{\bar k}+i\epsilon}=\frac 1{v\cdot l_1+v\cdot p_2-m_{2I}+i\epsilon}=\frac 1{\delta_2+v\cdot l_1+i\epsilon}\,,
\end{equation}
with $\delta_2=m_2-m_{2I}$. We observe that it is possible to obtain the results for \triright by simply replacing the corresponding variables in \trileft. Both diagrams only differ by the terms
\begin{align}
	&\trileft:\qquad\quad \frac{v\cdot (l_1-l_2)}{\delta_1-v\cdot l_1+i\epsilon}\,,\\
	&\triright:\qquad\quad\frac{v\cdot(-l_1+l_2)}{\delta_2+v\cdot l_1+i\epsilon}=\frac{v\cdot(l_1-l_2)}{-\delta_2-v\cdot l_1-i\epsilon}\,.
\end{align}
Thus, in order to obtain the results for \triright, we need to replace $v^\mu\rightarrow-v^\mu$ and $\delta_1\rightarrow\delta_2$. This corresponds to replacing $\delta m\rightarrow-\delta m$ and $\delta_1\rightarrow\delta_2$ (after the substitution $x\rightarrow-x$ in the angular integration). Alternatively, one could also replace $\delta_1\rightarrow-\delta_2$ and switch the $i\epsilon$ prescription in the baryon propagator as $+i\epsilon\rightarrow-i\epsilon$. Keeping this in mind, we now proceed only with the calculation of \trileft.

After setting the mesons on-shell by performing the $dl_{1,2}^0$ integrations with the Cutkosky cutting rules, we obtain the discontinuity as
\begin{align}
	\text{disc}\left(\mathcal V^{\trileft}\right)&=-i\int\frac{d^3l_1}{(2\pi)^3}\frac{d^3l_2}{(2\pi)^3}\frac{v\cdot(l_1-l_2)}{2\omega_12\omega_2}\frac{\bar u_v 2S\cdot l_2 P_v^+2S\cdot l_1 u_v}{\delta_1-v\cdot l_1}\nonumber\\
	&\hspace{2cm}\times(2\pi)\delta(\mu-\omega_1-\omega_2)(2\pi)^3\delta^{(3)}\left(\mathbf l_1+\mathbf l_2\right)\,.
\end{align}
Next, we use the spatial delta function and Eq.~(\ref{eq:simplification-energy-delta-function}) to simplify the result to
\begin{align}
	\text{disc}\left(\mathcal V^{\trileft}\right)&=-i\int\frac{d^3l}{(2\pi)^3}\bar u_v 2S\cdot l_2 P_v^+2S\cdot l_1 u_v\frac{v\cdot(l_1-l_2)}{\delta_1-v\cdot l_1}(2\pi)\frac {\delta\left(\vert\mathbf l\vert-\frac{w}2\right)}{4\vert\mathbf l\vert\mu}\,,
\end{align}
which we solve in spherical coordinates using
\begin{equation}
	\frac{v\cdot (l_1-l_2)}{\delta_1-v\cdot l_1}=-2+(2\delta_1-\delta m)\frac{\delta_1-v_0\omega_1-i\vert \mathbf v\vert\vert\mathbf l\vert x}{(\delta_1-v_0\omega_1)^2+\vert \mathbf v\vert^2\vert\mathbf l\vert^2 x^2}\,,\label{eq:result-fraction-triangle-WTvertex-propagator}
\end{equation}
where $x=\cos \theta$. With $l_{1,2}^\mu=(\omega_{1,2},\pm \mathbf l)$, we also find 
\begin{align}
	\bar u_v 2S\cdot l_2 P_v^+2S\cdot l_1 u_v&=-\mathbf l^2+l_z^2-l_z^2v_0^2-\omega_1\omega_2+\omega_1\omega_2v_0^2+il_z(\omega_1-\omega_2)v_0\vert\mathbf v\vert\nonumber\\
	&\hspace{2cm}-(\omega_1+\omega_2)\vert\mathbf v\vert(-l_x\sigma_2+l_y\sigma_1)\nonumber\\
	&=\vert\mathbf l\vert^2(-1+x^2-v_0^2x^2)+\omega_1\omega_2(-1+v_0^2)+ix\vert\mathbf l\vert (\omega_1-\omega_2)v_0\vert\mathbf v\vert\nonumber\\
	&\hspace{2cm}+(\omega_1+\omega_2)(\mathbf l\times\boldsymbol \sigma)_z\vert\mathbf v\vert\,.\label{eq:spin-structure-triangle}
\end{align}

Here, we notice that the terms linear in $l_x=\vert\mathbf l\vert \sin\theta\cos\varphi$ and $l_y=\vert\mathbf l\vert\sin\theta\sin\varphi$ yield vanishing contributions when performing the integration in spherical coordinates. Consequently, no terms involving expectation values of the Pauli spin matrices occur, and the triangle diagram only contributes to the central potential. Then, after performing the trivial $d\varphi$ and $d\vert\mathbf l\vert$ integrations, we obtain
\begin{equation}
	\text{disc}\left(\mathcal V^{\trileft}_C\right)=-i\frac w{16\pi\mu}\int_{-1}^1 dx\, S^{\trileft}_C(x)\left\{-2+\frac{2\delta_1-\delta m}{\vert\mathbf v\vert\frac w2 (b_1+ix)}   \right\}\,, \label{eq:disc-V-triangle-before-dx}
\end{equation}
with $b_1=2(\delta_1-v_0\omega_1)/(\vert\mathbf v\vert w)$ and
\begin{equation}
	S^{\trileft}_C(x)=\vert\mathbf l\vert^2(-1+x^2-v_0^2x^2)+\omega_1\omega_2(-1+v_0^2)+ix\vert\mathbf l\vert (\omega_1-\omega_2)v_0\vert\mathbf v\vert\,.\label{eq:S(x)}
\end{equation}

Since we integrate $dx$ over the symmetric interval $[-1,1]$, we can also discard all terms odd in $x$. Then
\begin{align}
	\text{disc}\left(\mathcal V^{\trileft}_C\right)&=-i \frac{w}{16\pi\mu}\int_{-1}^1dx\left\{ -2C_0-2C_2x^2+\frac{B(\tilde C_0+\tilde C_2x^2)}{b_1^2+x^2}\right\}\,,
\end{align}
with
\begin{align}
	v_0&= \frac{\delta m}\mu\,,\\
	a_1&=\frac{\delta_1-v_0\omega_1}{\vert\mathbf v\vert }\,,\\
	b_1&=\frac{2a_1}w=\frac{2(\delta_1-v_0\omega_1)}{\vert \mathbf v\vert w}\,,\\
	B&=4\frac{2\delta_1-\delta m}{(1-v_0^2)w^2}\,,\\
	C_0&=\left[ -\frac{\mu^2}2+\frac{M_1^2+M_2^2}2+v_0^2\left(\frac{\mu^2}2-\frac{M_1^2+M_2^2}2-\frac{w^2}4\right) \right]\,,\\
	C_2&=\frac{w^2}4(1-v_0^2)\,,\\
	\tilde C_0&=(\delta_1-v_0\omega_1)C_0=a_1\vert\mathbf v\vert C_0\,,\\
	\tilde C_2&=(\delta_1-v_0\omega_2)C_2=(a_1\vert\mathbf v\vert +v_0(\omega_1-\omega_2))C_2\,,\\
	w&=\frac{\sqrt{(\mu^2-(M_1+M_2)^2)(\mu^2-(M_1-M_2)^2)}}{\mu}\,.\label{eq:energy-function-w}
\end{align}

After performing the $dx$ integration, our final result reads
\begin{align}
	\text{disc}\left(\mathcal V^{\trileft}_C\right)&=-2i	\frac{w }{16\pi\mu}\Biggl\{(\mu^2-(M_1^2+M_2^2))\left(1-\frac{\delta m^2}{\mu^2}\right)-\frac{w^2}6\left(1-4\frac{\delta m^2}{\mu^2}\right)\nonumber\\
	&\hspace{1.5cm}+\tilde C_2B+B\left(\frac{\tilde C_0}{b_1}-\tilde C_2b_1\right) \arctan\left(\frac 1{b_1}\right)\Biggr\}\nonumber\\
	&=-2i	\frac{w}{16\pi\mu}\Biggl\{(\mu^2-(M_1^2+M_2^2))\left(1-v_0^2\right)-\frac{w^2}6\left(1-4v_0^2\right)\nonumber\\
	&\hspace{1.5cm}+(2\delta_1-\delta m)(a_1\vert\mathbf v\vert+v_0(\omega_1-\omega_2))\Biggl.\nonumber\\
	&\hspace{1.5cm}+\Biggl.(2\delta_1-\delta m)\frac 2w\left(\frac{C_0}{\vert\mathbf v\vert }-\vert\mathbf v\vert a_1^2-a_1v_0(\omega_1-\omega_2)\right)\arctan\left(\frac 1{b_1}\right)\Biggr\}\,.
\end{align}

Using $\text{disc\,}\mathcal V^{\trileft}_C=2i\text{\,Im\,}\mathcal V^{\trileft}_C$ and $\rho_C^{\trileft}=\mathcal N^{\trileft}\text{\,Im\,}\mathcal V_C^{\trileft}$, we obtain the spectral function as

\begin{align}
	\rho^{\trileft}_C&=-\frac{\mathcal N^{\trileft}}{16\pi}\frac{w}\mu\Biggl\{(\mu^2-(M_1^2+M_2^2))\left(1-v_0^2\right)-\frac{w^2}6\left(1-4v_0^2\right)\nonumber\\
	&\hspace{2cm}+(2\delta_1-\delta m)(a_1\vert\mathbf v\vert+v_0(\omega_1-\omega_2))\Biggl.\nonumber\\
	&\hspace{2cm}+\Biggl.(2\delta_1-\delta m)\frac 2w\left(\frac{C_0}{\vert\mathbf v\vert }-\vert\mathbf v\vert a_1^2-a_1v_0(\omega_1-\omega_2)\right)\arctan\left(\frac 1{b_1}\right)\Biggr\}\,.\label{eq:triangle-left-spectral-function-C}
\end{align}
As established above, the results for $\triright$ are readily obtained by replacing $\delta_1\rightarrow -\delta_2$, and thus $a_1\rightarrow a_2$ and $b_1\rightarrow b_2$. The additional replacement $+i\epsilon\rightarrow-i\epsilon$ inside the baryon propagator does not induce a change for the normal contribution. Then
\begin{align}
	\rho^{\triright}_C&=-\frac{\mathcal N^{\triright}}{16\pi}\frac{w}\mu\Biggl\{(\mu^2-(M_1^2+M_2^2))\left(1-v_0^2\right)-\frac{w^2}6\left(1-4v_0^2\right)\nonumber\\
	&\hspace{2cm}+(-2\delta_2-\delta m)(a_2\vert\mathbf v\vert+v_0(\omega_1-\omega_2))\Biggl.\nonumber\\
	&\hspace{2cm}+\Biggl.(-2\delta_2-\delta m)\frac 2w\left(\frac{C_0}{\vert\mathbf v\vert }-\vert\mathbf v\vert a_2^2-a_2v_0(\omega_1-\omega_2)\right)\arctan\left(\frac 1{b_2}\right)\Biggr\}\,,\label{eq:triangle-right-spectral-function-C}
\end{align}
with
\begin{equation}
	a_2=\frac{-\delta_2-v_0\omega_1}{\vert\mathbf v\vert }\,,\qquad \quad b_2=\frac{2a_2}w\,.
\end{equation}

We have numerically verified that this result coincides with the one from the explicit calculation, see Appendix~\ref{sec:triangles-alternative}. In fact, the result presented in this section is more useful for further applications, since the spectral function is given in a closed form (unlike in Appendix~\ref{sec:triangles-alternative}). Notice that we keep the isospin prefactors $\mathcal N^{\trileft}$ and $\mathcal N^{\triright}$ general, see Eqs.~(\ref{eq:triangle-left-isospin}) and~(\ref{eq:triangle-right-isospin}), respectively. If the intermediate baryon is a decuplet particle, the usage of the appropriate isospin-dependent prefactor $\mathcal N^{\trileftdec}$ or $\mathcal N^{\trirightdec}$ is implied, see Eqs.~(\ref{eq:triangle-left-dec-isospin}) and~(\ref{eq:triangle-right-dec-isospin}), respectively.

Our results are consistent with the ones from earlier calculations: For $\delta m=0$ and $\delta_1=0$, we obtain the results for an intermediate octet baryon of Refs.~\cite{Petschauer2011,Petschauer:2013axa,Petschauer:2020urh}, while for $\delta m=0$ and $\delta_1=m_{8}-m_{10}=-\Delta$, we obtain the results for an intermediate decuplet baryon~\cite{Petschauer2011,Petschauer:2013axa}. For illustrative purposes, we also show that we reproduce the well-known results with intermediate $\Delta$'s in the flavor SU(2) case~\cite{Kaiser:1998wa}. Indeed, setting $M_1=M_2=M_\pi$, $\delta m=0$, and $\delta_1=m_N-m_\Delta=-\Delta$, we have
\begin{align}
\rho_C^{\trileftdec}=\rho_C^{\trirightdec}&=-\frac{\mathcal N^{\trileftdec}}{8\pi}\Biggl\{ \frac{\sqrt{\mu^2-4M_\pi^2}}{12\mu}\left(-8M_\pi^2+12\Delta^2+5\mu^2\right)\nonumber\\
&\hspace{2cm}+\frac\Delta\mu\left(2M_\pi^2-2\Delta^2-\mu^2\right)\arctan\frac{\sqrt{\mu^2-4M_\pi^2}}{2\Delta} \Biggr\}\,.
\end{align}
Then, using $\mathcal I^{\trileftdec}=\mathcal I^{\trirightdec}=2\boldsymbol{\tau_1}\cdot\boldsymbol{\tau_2}/3$ and the SU(2) large-$N_c$ value of $h_A=3g_A/\sqrt 2$, we find
\begin{equation}
	\mathcal N^{\trileftdec}+\mathcal N^{\trirightdec}=2\, \mathcal C_C \,\mathcal I^{\trileftdec}\left(\frac{h_A}{2f_0}\right)^2\frac 1{4f_0^2}=\boldsymbol{\tau_1}\cdot\boldsymbol{\tau_2}\frac{g_A^2}{4f_0^4}\,.
\end{equation}
Consequently, 
\begin{align} 
	V^{\trileftdec\,+\,\trirightdec}&=P[\mathbf q^2]-\boldsymbol{\tau_1}\cdot\boldsymbol{\tau_2}\frac{g_A^2}{192\pi^2f_0^4}\left\{ (6\tilde\Sigma-\tilde w^2)L+12\Delta^2\tilde\Sigma D \right\}\,,
\end{align}
with
\begin{gather}
	L=\frac{\tilde w}{\vert\mathbf q\vert}\ln\frac{\tilde w+\vert\mathbf q\vert}{2M_\pi}\,,\qquad\quad
	\tilde w=\sqrt{\mathbf q^2+4M_\pi^2}\,,\qquad\quad
	\tilde\Sigma=2M_\pi^2+\mathbf q^2-2\Delta^2\,,\\
	D=\frac 1\Delta\int_{2M_\pi}^\infty\frac{d\mu}{\mu^2+\mathbf q^2}\arctan\frac{\sqrt{\mu^2-4M_\pi^2}}{2\Delta}\,,
\end{gather}
which has the same non-polynomial momentum dependence as in Ref.~\cite{Kaiser:1998wa} (up to a factor of $-1$, coming from a different convention for the potential). The polynomial momentum dependence of the potential is gathered in $P[\mathbf q^2]$.

\subsection{Spectral function of the anomalous contribution}\label{sec:triangles-kinematics-anomalous}

\begin{figure}
	\centering
	\begin{subfigure}{.49\linewidth}
		\centering
		\resizebox{\linewidth}{!}{
			\begin{tikzpicture}[scale=1.4]
				\useasboundingbox (-2.1,-1.5) rectangle (3.3,2.5);
			\draw[->] (-2, -0) -- (2.5, -0) node[right] {Re$(x)$};
			\draw[->] (-0, -1.5) -- (-0, 1.75) node[above] {Im$(x)$};
				\draw (-1.5,0.1)--(-1.5,-.1)  node[below]{$-1$};
				\draw (1.5,0.1)--(1.5,-.1)  node[below]{$1$};
				
				\draw[thick, red, ->] (-1.5, 0) -- (1.5, 0);
				\node[red, above] at (-.75, 0) {$\mathcal C$};
				
				\node[black] at (0,-1) {\scalebox{1.0}{\ding{53}}};
				\node[black,right] at (0,-1) {$\,\,b_1<0$};
		\end{tikzpicture}}
		\caption{}
		\label{fig:contour-a}
	\end{subfigure}
	\begin{subfigure}{.49\linewidth}
		\centering
		\resizebox{\linewidth}{!}{
			\begin{tikzpicture}[scale=1.4]
				\useasboundingbox (-2.1,-1.5) rectangle (3.3,2.5);
			\draw[->] (-2, -0) -- (2.5, -0) node[right] {Re$(x)$};
			\draw[->] (-0, -1.5) -- (-0, 1.75) node[above] {Im$(x)$};
				\draw (-1.5,0.1)--(-1.5,-.1)  node[below]{$-1$};
				\draw (1.5,0.1)--(1.5,-.1)  node[below]{$1$};
				
				
				\node[red, above] at (-.75, 0.05) {$\mathcal C'$};
				\draw[thick, red, ->] plot[smooth, tension=0.7] coordinates {(-1.5,0) (-0.35,0.16)(-0.3,1)(0,1.3)(0.3,1) (0.35,0.16) (1.5,0)};
				\draw[thick, gray,dashed, ->] plot[smooth, tension=0.9] coordinates {(-0.06,-.85) (-.15,0)(-.06,.85)};
				
				\node[gray] at (0,-1) {\scalebox{1.0}{\ding{53}}};
				\node[black] at (0,1) {\scalebox{1.0}{\ding{53}}};
				\node[black,right] at (0.2,1) {$\,\,b_1>0$};
		\end{tikzpicture}}
		\caption{}
		\label{fig:contour-b}
	\end{subfigure}
	\begin{subfigure}{.49\linewidth}
		\centering
		\resizebox{\linewidth}{!}{
			\begin{tikzpicture}[scale=1.4]
					\useasboundingbox (-2.1,-1.5) rectangle (3.3,2.5);
				\draw[->] (-2, -0) -- (2.5, -0) node[right] {Re$(x)$};
				\draw[->] (-0, -1.5) -- (-0, 1.75) node[above] {Im$(x)$};
				\draw (-1.5,0.1)--(-1.5,-.1)  node[below]{$-1$};
				\draw (1.5,0.1)--(1.5,-.1)  node[below]{$1$};
				
				\draw[thick, red, ->] (-1.5, 0) -- (1.5, 0);
				
				\node[red, above] at (-.75, 0.0) {$\mathcal C$};
				\node[red, left] at (-.25, 1.2) {$\gamma$};
				\draw[thick, red,
				decoration={markings, mark=at position 0.18 with {\arrow{<}}},
				postaction={decorate}]
				(0, 1) circle (0.3);				
				\node[black] at (0,1) {\scalebox{1.0}{\ding{53}}};
				\node[black,right] at (0.2,1) {$\,\,b_1>0$};
		\end{tikzpicture}}
		\caption{}
		\label{fig:contour-c}
	\end{subfigure}
		\begin{subfigure}{.49\linewidth}
			\centering
			\resizebox{\linewidth}{!}{
				\begin{tikzpicture}[scale=1.4]
					\useasboundingbox (-2.1,-1.5) rectangle (3.3,2.5);
					\draw[->] (-2, -0) -- (2.5, -0) node[right] {Re$(x)$};
					\draw[->] (-0, -1.5) -- (-0, 1.75) node[above] {Im$(x)$};
					\draw (-1.5,0.1)--(-1.5,-.1)  node[below]{$-1$};
					\draw (1.5,0.1)--(1.5,-.1)  node[below]{$1$};
					
					\draw[thick, red, ->] (-1.5, 0) -- (1.5, 0);
					
					\node[red, above] at (-.75, 0.0) {$\mathcal C$};
					\node[red!40, left] at (-.25, 1.2) {$\gamma$};
					\draw[thick, red!40,
					decoration={markings, mark=at position 0.18 with {\arrow{<}}},
					postaction={decorate}]
					(0, 1) circle (0.3);				
					\node[gray] at (0,1) {\scalebox{1.0}{\ding{53}}};
					\draw[thick, gray,dashed,->]
					(0.03,1.1)
					to[out=89,   in=255, looseness=1] (0.08, 1.6)
					to[out=75,   in=180, looseness=1] (0.2, 1.75)
					to[out=0,   in=100, looseness=1.1]                (2.5, 0.25)
					to[out=280,   in=15, looseness=1]                (2.35, 0.1)
					to[out=195,   in=15, looseness=1]                (1.97, 0.05);
					
					\draw[thick, red,
					decoration={markings, mark=at position 0.18 with {\arrow{<}}},
					postaction={decorate}]
					(1.86, 0) circle (0.3);				
					\node[red, right] at (2.03, -0.38) {$\gamma$};
					\node[black] at (1.86, 0) {\scalebox{1.0}{\ding{53}}};
					\node[black,above, align=center] at (1.4,.3) {$\mu<M_1+M_2$\\$\,\,\Rightarrow\,\,ib_1>1$};
			\end{tikzpicture}}
			\caption{}
			\label{fig:contour-d}
	\end{subfigure}
	\caption{Deformation of the $dx$ integration contour for the anomalous contribution of the triangle diagram $\trileft$. The pole of the baryon propagator is always located at $x=ib_1$. In (a) to (c), $\mu>M_1+M_2$. (a) Original contour $\mathcal C$ for a diagram that only exhibits a normal contribution. The pole of the baryon propagator at $x=ib_1$ lies below $\mathcal C$ since $b_1<0$. (b) Analytic continuation of the baryon propagator pole at $x=ib_1$ to positive $b_1$ by lowering the mass of the intermediate baryon (dashed gray arrow), with the deformed integration contour $\mathcal C'$. (c) The integration contour $\mathcal C'$ is equivalent to the original contour $\mathcal C$ plus an additional small circle $\gamma$ around the baryon propagator pole $x=ib_1$. The integral along the latter gives the residue and eventually the anomalous contribution. (d) Continuation to $\mu<M_1+M_2$ (dashed gray arrow), where $b_1$ becomes purely imaginary and the pole moves via infinity onto the real axis, until the pole reaches the endpoint $x=ib_1=1$ (endpoint singularity). This point defines the anomalous threshold in Eq.~(\ref{eq:anomalous-threshold}).}
	\label{fig:contour-anomalous-triangle}
\end{figure}
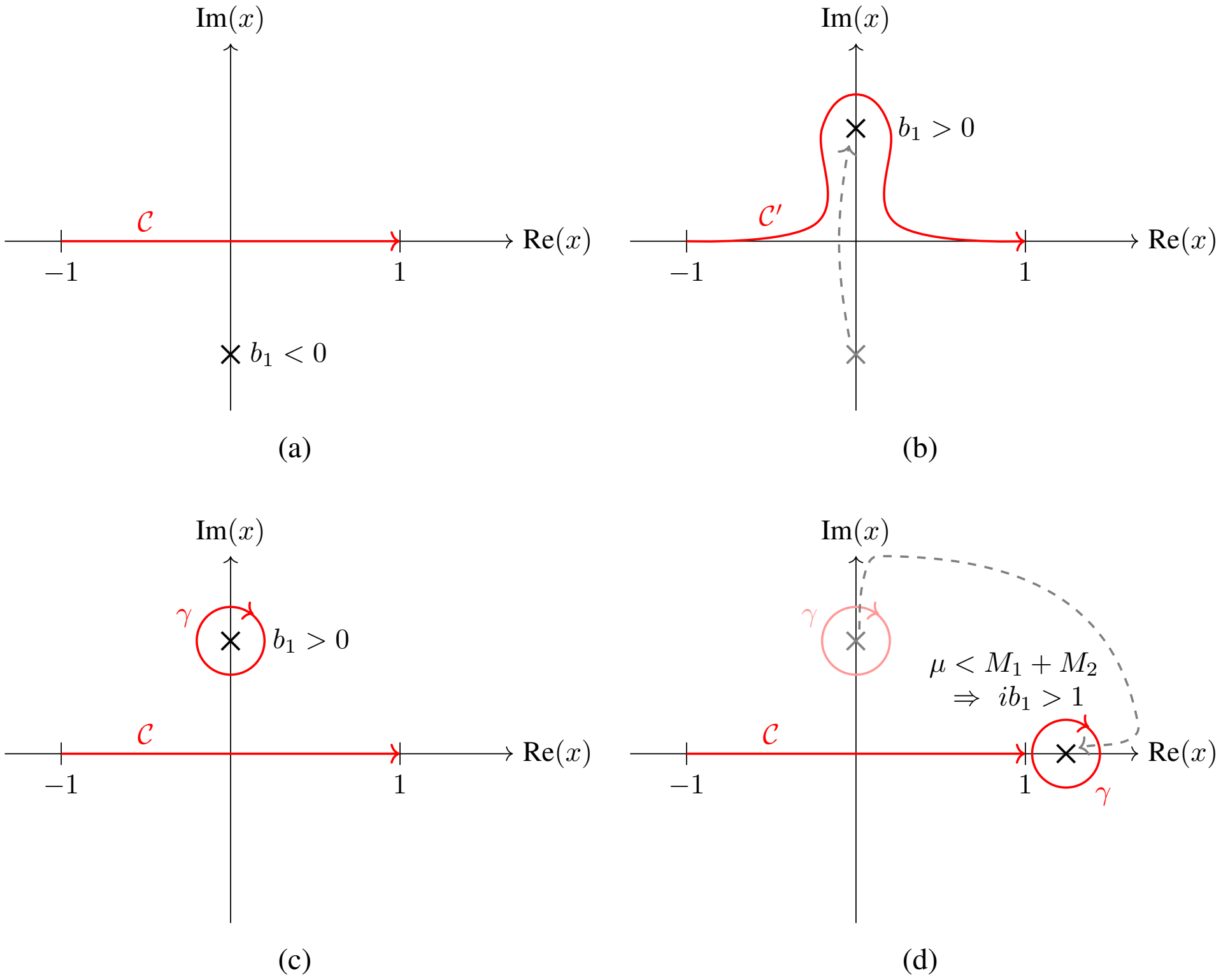

Since the anomalous contribution is obtained by additionally setting the intermediate nucleon on-shell, we study the pole structure of its propagator and the corresponding cut more closely. As described in Sec.~\ref{sec:dispersion-relations}, we cannot use the standard Cutkosky cutting rule with a delta function since the pole of the nucleon propagator is located at complex momenta. Instead, such a cut must be interpreted as a contour integral along a small circle $\gamma$ around the complex pole, i.e., as its residue~\cite{Cachazo:2008vp,Arkani-Hamed:2008owk,Kosower:2011ty,Abreu:2017ptx}. For the triangle diagram, the denominator of the nucleon propagator is $g(x)=\delta_1-v\cdot l_1=\vert\mathbf v\vert\frac w2 (b_1+ix)$, and the pole is located at $\cos\theta= x=ib_1=i2(\delta_1-v_0\omega_1)/(\vert\mathbf v\vert w)$. The generalized cutting rule then reads
\begin{align}
	\int dx\frac{f(x)}{g(x)}\xrightarrow[\text{cut}]{\text{\phantom{xx}Cutkosky\phantom{xx}}}\oint_\gamma dx \frac{f(x)}{g(x)}=(-2\pi i)\frac{f(ib_1)}{g'(ib_1)}\,,\label{eq:cutkosky-cut-generalized}
\end{align}
where the remaining dependence of the potential (and after cutting its discontinuity) is kept in $f(x)$. Here, we already used the correct orientation of the contour $\gamma$, which in our case is clockwise. In general, however, the orientation is not known a priori. Thus, it is necessary to fix the orientation of the contour by an analytic continuation from the known case of only a normal contribution, as visualized in Fig.~\ref{fig:contour-anomalous-triangle}. In fact, the procedure detailed therein describes a simple and convenient method to calculate the discontinuity, and thus the spectral function, of the anomalous contribution. Generally, the anomalous contribution can be obtained from the normal one through an appropriate analytic continuation in the baryon masses~\cite{Mandelstam:1960zz}.

We start with the computation of the normal contribution as presented in Sec.~\ref{sec:triangles-kinematics-normal} for a diagram that \textit{only} exhibits a normal contribution. After setting the mesons on-shell, the discontinuity reads (see Eq.~(\ref{eq:disc-V-triangle-before-dx}))
\begin{equation}
	\text{disc}\left(\mathcal V^{\trileft}_C\right)=-i\frac w{16\pi\mu}\int_{\mathcal C}dx\, S^{\trileft}_C(x)\left\{-2+\frac{2\delta_1-\delta m}{\vert\mathbf v\vert\frac w2 (b_1+ix)}   \right\}\,,
\end{equation}
where $S^{\trileft}_C(x)$ is defined in Eq.~(\ref{eq:S(x)}) and the initial contour $\mathcal C$ goes from $-1$ to 1 along the real axis, see Fig.~\ref{fig:contour-a}. The corresponding integral eventually results in the normal contribution. Here, it is essential to notice that for all \trileft diagrams without anomalous contributions, the complex baryon propagator pole at $x=ib_1$ always lies below the contour $\mathcal C$. This follows since the intermediate baryon is at least as heavy as the initial hyperon, i.e., $\delta_1=m_1-m_{1I}=m_Y-m_{1I}\leq0$, and thus $b_1=2(\delta_1-v_0\omega_1)/(\vert\mathbf v\vert w)\leq0$. The case of $\delta_1=\delta m=b_1=0$ is not of interest here, as there, the baryon propagator does not contribute at all. Note that here, and until the discussion of Fig.~\ref{fig:contour-d}, we only consider $\mu>\mu_\text{thr.}^\text{norm.}=M_1+M_2$.

Next, we analytically continue the mass of the intermediate baryon to the nucleon mass. This is exactly the configuration where we expect anomalous contributions. There, all \trileft diagrams with an intermediate nucleon adjacent to at least one external hyperon have $b_1>0$. Consequently, the complex pole at $x=ib_1$ travels to the upper half plane in Fig.~\ref{fig:contour-b}. In this process, the pole drags the integration contour along. The resulting contour $\mathcal C'$ is easily found to be equivalent to the original one $\mathcal C$ plus an additional clockwise circle $\gamma$ around the pole at $x=ib_1$, see Fig.~\ref{fig:contour-c}. We obtain the total discontinuity as
\begin{equation}
	\text{disc}\left(\mathcal V^{\trileft}_{C,\,\text{tot}}\right)=-i\frac w{16\pi\mu}\left(\int_{\mathcal C}dx+\oint_\gamma dx\right) S^{\trileft}_C(x)\left\{-2+\frac{2\delta_1-\delta m}{\vert\mathbf v\vert\frac w2 (b_1+ix)}   \right\}\,,\label{eq:disc-triangle-tot}
\end{equation}
where the first integral along $\mathcal C$ gives us the normal contribution as computed in Sec.~\ref{sec:triangles-kinematics-normal} and the second integral along the circle $\gamma$ gives the residue, which eventually results in the anomalous contribution. The second integral exactly corresponds to the generalized cutting rule in Eq.~(\ref{eq:cutkosky-cut-generalized}).

The existence criterion for the anomalous contribution clearly follows as $b_1>0$. Within our NLO analysis of the $YN$ two-meson exchange potential where we only consider an averaged hyperon mass $m_{\Lambda,\Sigma}=m_Y$, this translates to the following simple rule: An anomalous contribution only occurs in diagrams where an intermediate nucleon is adjacent to at least one external heavier hyperon. Analogously, the same rule follows from the criterion $l_{02}>0$ in the alternative calculation of the spectral function in Appendix~\ref{sec:triangles-alternative-anomalous}.

Finally, the threshold of the anomalous contribution is determined using the procedure presented in Fig.~\ref{fig:contour-d}. For this, we continue the kinematic variable $\mu$ to values slightly below the normal threshold $\mu_\text{thr.}^\text{norm.}=M_1+M_2$. As $\mu$ approaches the normal threshold from above, $w\rightarrow0^+$ and the pole at $x=ib_1=2ia_1/w$ moves along the positive imaginary axis to $+i\infty$. When $\mu$ is lowered below $M_1+M_2$, the energy $w$ becomes purely imaginary, $w=i\vert w\vert$\footnote{We numerically checked that the energy $w$ has positive imaginary part at $\mu+i\epsilon$ with $\mu$ slightly below the normal threshold.}. Then, the pole returns from infinity along the positive real axis, $x=2a_1/\vert w\vert$, as illustrated by the gray dashed arrow in Fig.~\ref{fig:contour-d}. It is only possible to further lower $\mu$ until the pole at $x=ib_1=2a_1/\vert w\vert$ on the real axis reaches the endpoint $x=1$ of the original integration contour $\mathcal C$. Here, we now encounter an endpoint singularity of the $dx$ integration which corresponds to the leading Landau singularity. Using the constraint
\begin{equation}
	ib_1=\frac{2a_1}{\vert w\vert}>1\,,\qquad\quad\Leftrightarrow\qquad\quad 4a_1^2+w^2>0\,,\label{eq:endpoint-criterion}
\end{equation}
we obtain the anomalous threshold
\begin{equation}
	\mu_\text{thr.}^\text{anom.}=\sqrt{-2\delta_1^2+M_1^2+M_2^2+2\delta_1\delta m+2\sqrt{(\delta_1^2-M_1^2)((\delta_1-\delta m)^2-M_2^2)}}\,.\label{eq:anomalous-threshold}
\end{equation}
This result reduces to the anomalous thresholds for the $\pi K$, $\eta K$, and $KK$ exchanges as given in Eqs.~(\ref{eq:threshold-anom-piK}) to~(\ref{eq:threshold-anom-KK}).

We now proceed with the computation of the anomalous contribution of the \trileft diagram using Eq.~(\ref{eq:disc-triangle-tot}). Then, only the pole term contributes along $\gamma$ and
\begin{align}
	\text{disc}\left(\mathcal V^{\trileft}_{C,\,a}\right)&=-i\frac w{16\pi\mu}\oint_\gamma dx\,S^{\trileft}_C(x)\frac{2\delta_1-\delta m}{i\vert\mathbf v\vert \frac w2(x-ib_1)}\nonumber\\
	&=-i\frac w{16\pi\mu}(-2\pi i)\underset{x=ib_1}{\text{ Res }}\left(S^{\trileft}_C(x)\frac{2\delta_1-\delta m}{i\vert\mathbf v\vert \frac w2(x-ib_1)}\right)\nonumber\\
	&=-i\frac w{16\pi\mu}(-2\pi i)\,S^{\trileft}_C(ib_1)\frac{2\delta_1-\delta m}{i\vert\mathbf v\vert \frac w2}\nonumber\\
	&=2i\frac {2\delta_1-\delta m}{8\mu\vert\mathbf v\vert}\,S^{\trileft}_C(ib_1)\nonumber\\
	&=2i\frac {2\delta_1-\delta m}{8\mu\vert\mathbf v\vert}\left(-\frac{w^2}4-\mathbf v^2a_1^2-\omega_1\omega_2\mathbf v^2-a_1(\omega_1-\omega_2)v_0\vert\mathbf v\vert\right)\,,
\end{align}
with $a_1=wb_1/2=(\delta_1-v_0\omega_1)/\vert\mathbf v\vert$.

Using $\text{disc\,}\mathcal V^{\trileft}_{C,\,a}=2i\text{\,Im\,}\mathcal V^{\trileft}_{C,\,a}$ and $\rho_{C,\,a}^{\trileft}=\mathcal N^{\trileft}\text{\,Im\,}\mathcal V_{C,\,a}^{\trileft}$, we obtain the spectral function as
\begin{equation}
	\rho_{C,\,a}^{\trileft}=\mathcal N^{\trileft}\frac{2\delta_1-\delta m}{8\mu\vert\mathbf v\vert}\left(-\frac{w^2}4-\mathbf v^2a_1^2-\omega_1\omega_2\mathbf v^2-a_1(\omega_1-\omega_2)v_0\vert\mathbf v\vert\right)\,.\label{eq:triangle-left-spectral-function-Ca}
\end{equation}

Again, the results for the \triright diagram can be obtained by replacing $\delta_1\rightarrow\delta_2$ and $\delta m\rightarrow-\delta m$. Notice that using this replacement rule does not change the position of the baryon propagator pole relative to the contour $\mathcal C$. Then 
\begin{equation}
	\rho_{C,\,a}^{\triright}=\mathcal N^{\triright}\frac{2\delta_2+\delta m}{8\mu\vert\mathbf v\vert}\left(-\frac{w^2}4-\mathbf v^2a_2^2-\omega_1\omega_2\mathbf v^2-a_2(\omega_1-\omega_2)v_0\vert\mathbf v\vert\right)\,,\label{eq:triangle-right-spectral-function-Ca}
\end{equation}
with $a_2=(-\delta_2-v_0\omega_1)/\vert\mathbf v\vert$. Alternatively, the \triright results can be reproduced by the replacements $\delta_1\rightarrow-\delta_2$ and $+i\epsilon\rightarrow-i\epsilon$ in the baryon propagator. The latter does not change anything. With the former, however, the pole $x=ib_2$ lies above $\mathcal C$ for \triright diagrams with only normal contributions ($b_2>0$) and is moved into the lower half plane ($b_2<0$) for those with an anomalous contribution. Unlike for the \trileft diagram, the circle $\gamma$ is now oriented counterclockwise, i.e., $(-2\pi i)\rightarrow(+2\pi i)$ in Eq.~(\ref{eq:cutkosky-cut-generalized}). This overall minus sign is compensated by the sign of the prefactor $-2\delta_2-\delta m$ obtained from the naive substitution. Finally, we recover Eq.~(\ref{eq:triangle-right-spectral-function-Ca}).

We numerically verified that these results agree with the ones from the Feynman-diagram-based calculations, see Appendix~\ref{sec:triangles-alternative}. Notice that we keep the isospin prefactors $\mathcal N^{\trileft}$ and $\mathcal N^{\triright}$ general, see Eqs.~(\ref{eq:triangle-left-isospin}) and~(\ref{eq:triangle-right-isospin}), respectively. If the intermediate baryon is a decuplet particle, the usage of the appropriate isospin-dependent prefactor $\mathcal N^{\trileftdec}$ or $\mathcal N^{\trirightdec}$ is implied, see Eqs.~(\ref{eq:triangle-left-dec-isospin}) and~(\ref{eq:triangle-right-dec-isospin}), respectively.
\section{Summary}\label{sec:summary-1}

In this paper, we have set the stage for the calculation of the $YN$ two-meson exchange potential and presented first results for the football and triangle diagrams. Our main results are summarized below.
\begin{itemize}
	\item The key new feature of this work is the inclusion of different baryon masses for both the octet and decuplet baryons. These SU(3)-breaking contributions were not included in the previous potentials~\cite{Petschauer2011,Petschauer:2013axa}. We use an averaged hyperon mass $m_{\Lambda,\Sigma}=m_Y$ and treat all other baryon mass differences as being of the order of the soft scale, $m_{B_i}-m_{B_j}\sim Q$. Formally, the baryon mass splittings enter the spectral functions without additional suppression, i.e., at the same chiral order as the ones in Refs.~\cite{Petschauer2011,Petschauer:2013axa}. As a consequence, anomalous contributions~\cite{Karplus:1958zz,Nambu:1958zze,Zwicky:2016lka,Zhiboedov} appear for the $\pi K$, $\eta K$, and $KK$ exchanges. They are related to the leading Landau singularity~\cite{Landau:1959fi} and occur in diagrams where an intermediate nucleon is adjacent to a heavier external hyperon. 
	
	\item Using this setup, we have considered the football- and triangle-type contributions to the $YN$ potential. The spectral function of the football diagram \football can be found in Eq.~(\ref{eq:football-spectral-function-C}), while the spectral functions for the left triangle diagram \trileft are given in Eqs.~(\ref{eq:triangle-left-spectral-function-C}) and~(\ref{eq:triangle-left-spectral-function-Ca}). Here, the former equation gives the result for the normal contribution, while the latter one corresponds to the anomalous part. Likewise, the results for the right triangle diagram \triright are in Eqs.~(\ref{eq:triangle-right-spectral-function-C}) and~(\ref{eq:triangle-right-spectral-function-Ca}).
	
	\item In addition to the obtained results, the techniques developed for these calculations are also noteworthy in their own right. First, we revisited the convenient isospin basis for the $YN$ potential, see Sec.~\ref{sec:potential-isospin-basis} and Refs.~\cite{Haidenbauer:2023qhf,Haidenbauer:2013oca,Polinder:2006zh,deSwart:1963pdg}. The resulting factorizability of the potential into an isospin-dependent and a kinematic part is essential for dealing with the plethora of diagrams in the SU(3) sector of chiral EFT. The second result is the generalization of the spectral function calculation with Cutkosky cutting rules to different external baryon masses on the same baryon line ($\delta m\neq0$), as needed for strangeness exchange diagrams ($YN\rightarrow NY$), where using a modified baryon reference frame is more convenient, see Sec.~\ref{sec:reference-frame}. Finally, the calculation of the anomalous contribution to the triangle diagram gives interesting physics insights, see Sec.~\ref{sec:triangles-kinematics-anomalous} and Appendix~\ref{sec:triangles-alternative-anomalous}. In line with the relation to the leading Landau singularity, the anomalous part of the spectral function is obtained by setting the two mesons and the intermediate nucleon on-shell with (generalized) Cutkosky cutting rules. For this, we also provide a technique that allows one to deal with the complex pole of the nucleon propagator via analytic continuation and the residue theorem in Sec.~\ref{sec:triangles-kinematics-anomalous}.
\end{itemize}

The analysis presented in this paper is the first step towards the development of a complete $YN$ two-meson exchange potential. In a subsequent publication~\cite{ourSecondPaper}, we will consider the remaining planar and crossed box diagrams using the formalism described here, and present numerical results for the complete $YN$ two-meson exchange potential in coordinate space.
\section*{Acknowledgments}

This work has been supported by the MKW NRW under the funding code NW21-024-A, by the European Research Council (ERC) under the European Union’s Horizon 2020 research and innovation programme (grant agreement No.~885150), and by BMBF through the ErUM-Data project DEMOS. 

During the preparation of this manuscript, the authors used Claude Opus 5.5 (Anthropic) to support proofreading and the checking of the internal consistency of formulas, derivations, and isospin factors. The authors reviewed, validated, and critically assessed all AI-assisted outputs and take full responsibility for the content of the manuscript.
\appendix
\renewcommand{\thesection}{\Alph{section}}
\makeatletter
\def\@seccntformat#1{Appendix \csname the#1\endcsname.\quad}
\makeatother

\section{Alternative calculation of the football diagram}\label{sec:football-alternative}

In this Appendix, we present an alternative calculation of the football diagram using straightforward Feynman rules in order to verify the spectral function results obtained with Cutkosky cutting rules in Sec.~\ref{sec:football-kinematics}. Given the simple structure of the football diagram, we are able to first calculate $\mathcal V(q^2)$ directly, see Sec.~\ref{sec:football-alternative-momentum-space}. In Sec.~\ref{sec:football-alternative-spectral-function}, we then extract the imaginary part and provide expressions for the spectral function.

\subsection{Calculation of momentum-space potential}\label{sec:football-alternative-momentum-space}

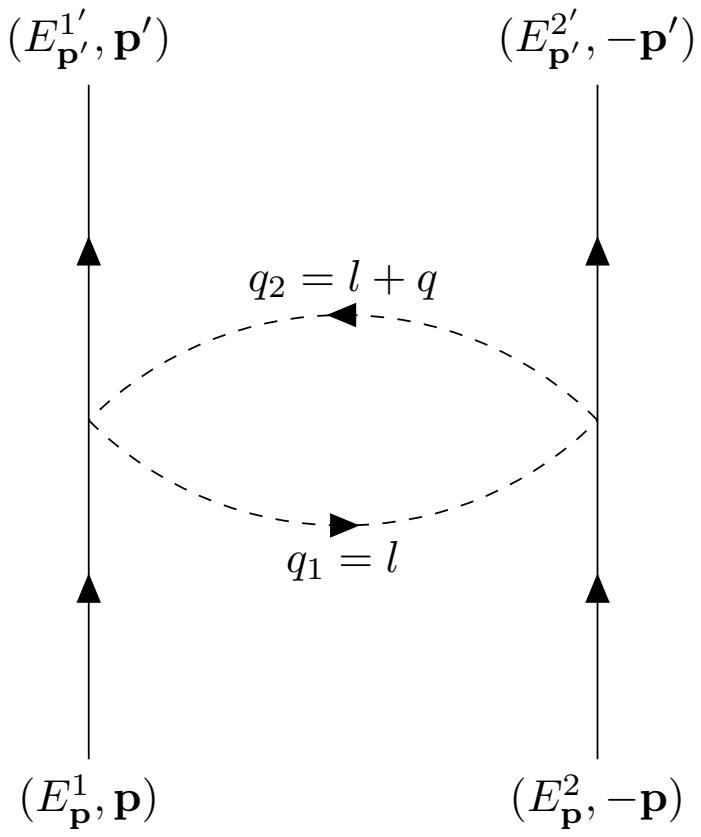
\begin{figure}
	\centering
	\resizebox{0.365\linewidth}{!}{\begin{tikzpicture}
		\begin{feynman}
			\def \l{3cm}
			\def\o{4.cm}
			\vertex at (0,-\l) (ld){$(E_\mathbf{p}^1,\mathbf{p})$};
			\vertex at (0,0) (lm);
			\vertex at (0,\l) (lu){$(E_{\mathbf{p}'}^{1'},\mathbf{p}')$} ;
			\vertex at (\o,-\l) (rd){$(E_{\mathbf{p}}^{2},-\mathbf{p})$} ;
			\vertex at (\o,0) (rm);
			\vertex at (\o,\l) (ru){$(E_{\mathbf{p}'}^{2'},-\mathbf{p}')$} ;
			\diagram* {
				(ld)--[fermion](lm),
				(lm)--[fermion](lu),
				(rd)--[fermion](rm),
				(rm)--[fermion](ru),
				(rm)--[in=45,out=135,charged scalar,edge label'={$q_2=l+q$}](lm) ,
				(lm)--[in=-135,out=-45, charged scalar, edge label'={$q_1=l$}](rm),
			};
		\end{feynman}
	\end{tikzpicture}}
	\caption{Two-meson exchange \football football diagram with momenta of the respective particles.}
	\label{fig:feynman-diagram-football}
\end{figure}

The kinematic structure of the football diagram is presented in Fig.~\ref{fig:feynman-diagram-football}. Using Feynman rules, the potential reads
\begin{align}
	\mathcal V^{\football}&= \frac 12 i\int\frac {d^4l}{(2\pi)^4}\bar u_1(\mathbf{p}')i(-\slashed{q}_1-\slashed q_2)u_1(\mathbf p)\frac i{q_1^2-M_1^2+i\epsilon}\frac i{q_2^2-M_2^2+i\epsilon}\nonumber\\
	&\hspace{2cm}\times\bar u_2(-\mathbf{p}')i(\slashed{q}_1+\slashed q_2)u_2(-\mathbf p)\,,
\end{align}
where the momenta of the exchanged mesons are $q_1=l$ and $q_2=l+q$, and their masses $M_1$ and $M_2$, respectively. The factor of 1/2 is a symmetry factor, which, for unequal meson types, is compensated by summing over both orderings of $p$ and $q$ in Eq.~(\ref{eq:M-football}).

We first investigate the terms depending on the gamma matrices. In the Dirac representation,
\begin{equation}
	u(\mathbf{p})=\sqrt{\frac{E_{\mathbf{p}}+m}{2m}}\begin{pmatrix}
		\chi^{(s)}\\ \frac{\boldsymbol{\sigma}\cdot\mathbf{p}}{m+E_\mathbf{p}} \chi^{(s)}
	\end{pmatrix}=\begin{pmatrix}
		\chi^{(s)}\\ \frac{\boldsymbol{\sigma}\cdot\mathbf{p}}{2m} \chi^{(s)}
	\end{pmatrix}+\mathcal O\left(\frac {p^2}{m^2}\right)=\begin{pmatrix}
		\chi^{(s)}\\0
	\end{pmatrix}+\mathcal O\left(\frac {p}{m}\right)\,.
\end{equation}
Therefore, at leading order,
\begin{align}
	\bar u(\mathbf{p}') \gamma_\mu u(\mathbf p)\approx \begin{pmatrix}
		\chi^{(s')\,\dagger}& 0
	\end{pmatrix} \gamma_0\gamma_\mu \begin{pmatrix}
		\chi^{(s)}\\0
	\end{pmatrix}=\delta_{\mu 0}\,\delta_{s's}\,.\label{eq:spin-structure-simple-one}
\end{align}
Consequently, the football diagram only contributes to the central potential,
\begin{equation}
	\mathcal V^{\football}_C=\frac i2 \int \frac{d^4l}{(2\pi)^4}\frac{-(2l_0+q_0)^2}{\left((l+q)^2-M_2^2+i\epsilon\right)\left(l^2-M_1^2+i\epsilon\right)}\,.
\end{equation}
Here, $q_0=-\delta m$ is the energy transfer between the two baryon legs. The definition of $q_0$ can be found in Eq.~(\ref{eq:def-q_0}). We now introduce a Feynman parameter to rewrite the integral as
\begin{align}
		\mathcal V^{\football}_C=&\frac i2 \int_0^1dx\int\frac{d^4l}{(2\pi)^4}\frac{-(2l_0+q_0)^2}{\left[l^2+x(2l\cdot q+q^2)-xM_2^2-(1-x)M_1^2+i\epsilon\right]^2}\nonumber\\
	&=\frac i2\int_0^1dx\int\frac{d^4l'}{(2\pi)^4}\frac{-(2l_0'+q_0(1-2x))^2}{\left[l'^2+x(1-x)q^2-xM_2^2-(1-x)M_1^2+i\epsilon\right]^2}\,.
\end{align}
In the last step, we have shifted $l\rightarrow l'=l+qx$ and renamed $l'\rightarrow l$. This allows us to express the potential as
\begin{align}
		\mathcal V^{\football}_C&=-\frac i2 \int_0^1dx\int\frac{d^4l}{(2\pi)^4}\frac{(2l_0+q_0(1-2x))^2}{\left[l_0^2-l_{01}^2 +i\epsilon\right]^2}\nonumber\\
	&=-\frac i2 \int_0^1dx\int\frac{d^4l}{(2\pi)^4}\frac{(2l_0+q_0(1-2x))^2}{(l_0-l_{01}+i\epsilon)^2(l_0+l_{01}-i\epsilon)^2}\,,
\end{align}
where
\begin{equation}
	l_{01}=\Big[\mathbf l^2+x(1-x)(\mathbf q^2-q_0^2)+xM_2^2+(1-x)M_1^2\Big]^{1/2}\,.
\end{equation}
The $dl_0$ integration is solved via the residue theorem, i.e., we compute
\begin{equation}
	\int_\gamma \frac{dl_0}{2\pi}\frac {H^{\football}(l_0)}{(l_0-l_{01}+i\epsilon)^2}\qquad\text{with} \qquad H^{\football}(l_0)=\frac {(2l_0+q_0(1-2x))^2}{(l_0+l_{01}-i\epsilon)^2}\,,
\end{equation}
where we close the contour $\gamma$ over the lower half plane. With 
\begin{equation}
	\underset{l_0=l_{01}}{\text{ Res }}\frac{H^{\football}(l_0)}{(l_0-l_{01})^2}=\left.\frac {dH^{\football}(l_0)}{dl_0}\right\vert_{l_0=l_{01}}=\frac 1{l_{01}}-\frac{q_0^2(1-2x)^2}{4l_{01}^3}\,,
\end{equation}
we get
\begin{align}
	\int \frac {dl_0}{2\pi}\frac{H^{\football}(l_0)}{(l_0-l_{01}+i\epsilon)^2}&=-	\int_\gamma\frac {dl_0}{2\pi}\frac{H^{\football}(l_0)}{(l_0-l_{01}+i\epsilon)^2}\nonumber\\
	&=-i \underset{l_0=l_{01}}{\text{ Res }}\frac{H^{\football}(l_0)}{(l_0-l_{01})^2}\nonumber\\
	&=-i\left(\frac 1{l_{01}}-\frac{q_0^2(1-2x)^2}{4l_{01}^3}\right)\,.
\end{align}

We solve the remaining $d^3l$ integration using dimensional regularization. For this, we factor out a common mass scale $\lambda$. The dimensionless quantities are then denoted by a tilde, e.g., $\mathbf q=\lambda\tilde{\mathbf q}$, except for the loop momentum, where $\mathbf l=\lambda k$. In $D-1$ dimensions, we then have
\begin{align}
		\mathcal V^{\football}_C&=- \frac{1}{2}\lambda^{2}\int_0^1dx\int\frac{d^{D-1}k}{(2\pi)^{D-1}}\left\{\left[ k^2+\tilde s\right]^{-1/2}-\frac {\tilde q_0^2(1-2x)^2}4\left[ k^2+\tilde s\right]^{-3/2}\right\}\,,\label{eq:integral-V-football-direct-calculation}\\
	\tilde s&=x(1-x)(\tilde{\mathbf q}^2-\tilde q_0^2)+x\tilde M_2^2+(1-x)\tilde M_1^2\,.
\end{align}
Using the master integral from, e.g., Ref.~\cite{Machleidt:2011zz}, we can easily solve these integrals. Specifically, we have
\begin{equation}
	d^{D-1}k=k^{D-2}dkd\Omega_{D-1}\,, \qquad \int d\Omega_{D-1}=\frac {2\pi^{(D-1)/2}}{\Gamma\left(\frac{D-1}2\right)}\,,\label{eq:master-integral-part-1}
\end{equation}
and
\begin{equation}
	\int_0^\infty dk \frac{k^{D-2+n_1}}{(k^2+\tilde s)^{n/2}}=\frac{\Gamma\left(\frac{D+n_1-1}2\right)\Gamma\left(\frac{n+1-D-n_1}2\right)}{2\Gamma\left(\frac n2\right)} \tilde s^{-\frac{n+1-D-n_1}2}\,. \label{eq:master-integral-part-2}
\end{equation}
For the first term in the integral of Eq.~(\ref{eq:integral-V-football-direct-calculation}), we therefore have $n=1$ and $n_1=0$, while for the second term $n=3$ and $n_1=0$. We now choose $D=4-\eta$ and take the limit $\eta\rightarrow 0$. Some results that we need here (and also for other diagrams) are
\begin{gather}
	\Gamma\left(\frac 12\right)=\sqrt \pi\,,\qquad\qquad\qquad\Gamma\left(\frac 32\right)=\frac{\sqrt \pi}2\,,\\
	\frac{2\pi^{(D-1)/2}}{(2\pi)^{D-1}}=\frac 2{(4\pi)^{(D-1)/2}}=\frac 2{(4\pi)^{3/2}}\left(1+\frac \eta 2 \ln(4\pi)+\mathcal O(\eta^2)\right)\,,\\
	\Gamma\left(\frac {2-D}2\right)=\Gamma\left(-1+\frac \eta 2\right)=-\frac 2\eta+\gamma-1+\mathcal O(\eta)\,,\\
	\Gamma\left(\frac {4-D}2\right)=\Gamma\left(\frac\eta 2\right)=\frac 2\eta-\gamma+\mathcal O(\eta)\,,\\
	\tilde s^{-\frac{2-D}2}=\tilde s^{1-\frac \eta2}=\tilde s\left(1-\frac \eta 2 \ln \tilde s\right)\,,\qquad\qquad
	\tilde s^{-\frac{4-D}2}=\tilde s^{-\frac \eta 2}=1-\frac \eta 2 \ln \tilde s\,.
\end{gather}

The potential then reads
\begin{align}
		\mathcal V^{\football}_C&= -\frac1{2}\lambda^{2}\int_0^1dx\frac 2{(4\pi)^{3/2}}\left(1+\frac \eta 2\ln(4\pi)\right) \Biggl\{ \frac{-\frac 2\eta +\gamma-1}{2\sqrt\pi}\tilde s\left(1-\frac \eta 2 \ln \tilde s\right)\nonumber\\
		&\hspace{3cm}-\frac{\tilde q_0^2(1-2x)^2}4\frac{\frac 2\eta-\gamma}{2\frac{\sqrt \pi}2}\left(1-\frac \eta 2\ln \tilde s\right)\Biggr\}\nonumber\\
	&=-\frac{1}{2}\lambda^{2}\frac 2{(4\pi)^{3/2}2\sqrt \pi}\int_0^1dx\Biggl\{ \left(-\frac 2\eta+\gamma-1-\ln(4\pi)\right)\tilde s +\tilde s\ln \tilde s\nonumber\\
	&\hspace{3cm}-\frac{\tilde q_0^2(1-2x)^2}2\left(\frac 2\eta-\gamma +\ln(4\pi)-\ln \tilde s \right) \Biggr\}\nonumber\\
	&=-\frac{\lambda^2}{16\pi^2}\int_0^1dx\Biggl\{ \left(-\frac 2\eta+\gamma-1-\ln(4\pi)\right)\tilde s +\tilde s\ln \tilde s\nonumber\\
	&\hspace{3cm}-\frac{\tilde q_0^2(1-2x)^2}2\left(\frac 2\eta-\gamma +\ln(4\pi)-\ln \tilde s \right) \Biggr\}\,.\label{eq:V-football-integral-x}
\end{align}
Then, after solving this integral,
\begin{align}
		\mathcal V^{\football}_C&=-\frac {1}{48\pi^2}\Bigg[ -2(M_1^2+M_2^2)+\frac{(M_1^2-M_2^2)^2}{2 q^2}+\frac 56 q^2\Bigg.\nonumber\\
		&\hspace{1.5cm}+\left(3(M_1^2+M_2^2)- q^2\right)\left(\frac R2+\ln\frac{\sqrt{M_1M_2}}\lambda\right)\nonumber\\
	&\hspace{1.5cm}-\frac{M_1^2-M_2^2}{2 q^4}\left((M_1^2-M_2^2)^2-3(M_1^2+M_2^2) q^2\right)\ln\frac{M_1}{M_2}+w^2(q^2)L(q) \Bigg]\nonumber\\
	&\quad-\frac {q_0^2}{48\pi^2}\Bigg[-\frac{2(M_1^2-M_2^2)^2}{ q^4}+\frac{2(M_1^2+M_2^2)}{q^2}-\frac 56+\ln\frac{\sqrt{M_1M_2}}\lambda+\frac {R}2\Bigg. \nonumber\\
	&\hspace{1.5cm}+\frac{M_1^2-M_2^2}{2 q^6}\left((M_1^2-M_2^2)^2+3w^2(q^2) q^2\right)\ln\frac{M_1}{M_2}\nonumber\\
	&\hspace{1.5cm}-\Bigg.\frac 1{q^4}\left(3(M_1^2-M_2^2)^2 +w^2(q^2) q^2\right)L(q)\Bigg]\,,\label{eq:result-V_football}
\end{align}
where we use
\begin{align}
	w(q^2)&=\frac{\sqrt{q^2-(M_1+M_2)^2}\,\sqrt{q^2-(M_1-M_2)^2}}{\sqrt{q^2}}\,,\\
	L(q)&=-\frac{w(q^2)}{2q}\ln\frac{M_1^2+M_2^2-q^2-q\,w(q^2)}{2M_1M_2}\,,\\	
	R&=-\frac 2\eta +\gamma-1-\ln(4\pi)\,.
\end{align}

Here, $q=\sqrt{q^2}$, and all square roots and the logarithm are evaluated on their principal branches with $q^2\rightarrow q^2+i\epsilon$. We have explicitly verified that this result is well-defined for all values of $\mathbf q$. By looking at Eq.~(\ref{eq:result-V_football}), one might get the impression that at $q^2=0$, the results diverge. This is, however, not the case: the poles at $q^2=0$ cancel between the rational terms, the terms proportional to $\ln(M_1/M_2)$, and the small-$q^2$ expansion of $L(q)$. For $q^2<0$, the expression is real.

For $q_0=0$, our results agree with those of Ref.~\cite{Haidenbauer:2013oca}. Our isospin factors are obtained by dividing theirs by a factor of $-4$. One can also compare the results with the known SU(2) $NN$ potential stemming from the football diagram. For $M_1=M_2=M_\pi$ and $q_0=0$, we recover the $g_A$-independent (football) part of the isovector central potential $W_C$ of Ref.~\cite{Kaiser:1997mw}, see also Ref.~\cite{Machleidt:2011zz}. Then, the prefactor of our isospin potential is
\begin{equation}
	-\frac{\mathcal N^{\football}}{48\pi^2}=-\frac{\mathcal I^{\football}}{768\pi^2f_0^4}=-\frac{-2\boldsymbol{\tau_1}\cdot \boldsymbol{\tau_2}}{768\pi^2f_0^4}=\frac{\boldsymbol{\tau_1}\cdot \boldsymbol{\tau_2}}{384\pi^2f_0^4}\,,
\end{equation}
which coincides with the one in Refs.~\cite{Kaiser:1997mw,Machleidt:2011zz}.

\subsection{Spectral function}\label{sec:football-alternative-spectral-function}

Clearly, we can obtain the imaginary part of the potential $\text{Im\,}\mathcal V$ by extracting it directly from $\mathcal V(q^2)$, as given in Eq.~(\ref{eq:result-V_football}). It is, however, more convenient to calculate $\text{Im\,}\mathcal V$ without having to obtain the final result of $\mathcal V(q^2)$ first. This is achieved by making the same calculation as in the previous section and simply modifying the step before the final integration over the Feynman parameter $x$, by taking the imaginary part at $q^2=\mu^2+i\epsilon$. Then
\begin{equation}
	s=s(\mu^2+i\epsilon)=-x(1-x)\mu^2+x M_2^2+(1-x)M_1^2-i\epsilon\,.
\end{equation}
Notice that the $i\epsilon$ prescription is consistent with always keeping the $+i\epsilon$ in the meson propagators. Starting from Eq.~(\ref{eq:V-football-integral-x}), we then obtain the imaginary part as
\begin{align}
	\text{Im}\left(\mathcal V^{\football}_C(\mu^2+i\epsilon)\right)&=-\frac{1}{16\pi^2}\int_0^1dx\text{ Im}\left(\ln\frac{s-i\epsilon}{\lambda^2}\right)\left\{s+\frac{q_0^2(1-2x)^2}2 \right\}\nonumber\\
	&=\frac{1}{16\pi}\int_0^1dx\theta(-s)\left\{s+\frac{q_0^2(1-2x)^2}2 \right\}\nonumber\\
	&=\frac{1}{16\pi}\int_{x_-}^{x_+}dx\left\{ s+\frac{q_0^2(1-2x)^2}2 \right\}\nonumber\\
	&=-\frac{1}{96\pi} \frac{\sqrt{(\mu^2-(M_1+M_2)^2)(\mu^2-(M_1-M_2)^2) }^3}{\mu^4} \nonumber\\
	&\quad+\frac{1}{96\pi}\frac{\sqrt{(\mu^2-(M_1+M_2)^2)(\mu^2-(M_1-M_2)^2) }}{\mu^6} q_0^2 \nonumber\\
	&\qquad\times \left(3\left(M_1^2-M_2^2\right)^2+(\mu^2-(M_1+M_2)^2)(\mu^2-(M_1-M_2)^2) \right)\nonumber\\
	&=\frac{1}{96\pi}\left\{ -\frac{w^3}\mu+\frac{q_0^2}{\mu^2}\frac{w}\mu\left(3\frac{(M_1^2-M_2^2)^2}{\mu^2}+w^2\right)\right\}\,.\label{eq:ImV_football}
\end{align}
Here, we used
\begin{equation}
	\text{Im}\left(\ln\frac{s-i\epsilon}{\lambda^2}\right)=-\pi\theta(-s)\,,\label{eq:Im-intermediate-result}
\end{equation}
which in turn limits the $dx$ integration from $x_-$ to $x_+$, with $x_\pm$ being the points where $s(\mu^2)=0$,
\begin{align}
	x_\pm&=\frac 12-\frac{M_2^2-M_1^2}{2\mu^2}\pm\frac{\sqrt{(\mu^2-(M_1+M_2)^2)(\mu^2-(M_1-M_2)^2)}}{2\mu^2}\nonumber\\
	&= \frac 12-\frac{M_2^2-M_1^2}{2\mu^2}\pm\frac{w}{2\mu}\, ,
\end{align}
with 
\begin{equation}
	w=\frac{\sqrt{(\mu^2-(M_1+M_2)^2)(\mu^2-(M_1-M_2)^2)}}{\mu}\,.
\end{equation}
In addition to the normal threshold $\mu_\text{thr.}^\text{norm.}=M_1+M_2$, we also encounter a pseudo-threshold at $\vert M_1-M_2\vert$, see, e.g., Ref.~\cite{Zwicky:2016lka} for further information on the different threshold types. The square roots in the imaginary part of the potential, see Eq.~(\ref{eq:ImV_football}), are real for
\begin{equation}
	\mu^2>(M_1+M_2)^2\qquad\text{or}\qquad \mu^2<(M_1-M_2)^2\,.\label{eq:normal-thresholds}
\end{equation}
While the first solution has $s(\mu^2)<0$ for $x\in [x_-,x_+]$, the second solution yields $s(\mu^2)>0$ for all $x\in[0,1]$. Thus, we discard the second solution in view of Eq.~(\ref{eq:Im-intermediate-result}).

Our final result also depends on $q_0$, which is a constant parameter in our calculations. It is either $q_0=0$ for direct diagrams (no strangeness transfer), or $q_0=m_N-m_Y$ for strangeness exchange diagrams. Thus, $q_0=-\delta m$. Using this, the spectral function reads
\begin{align}
	\rho^{\football}_C=\mathcal N^{\football}\text{\,Im}\left(\mathcal V^{\football}_C\right)
	&=\frac{\mathcal N^{\football}}{96\pi}\left\{ -\frac{w^3}\mu+\frac{\delta m^2}{\mu^2}\frac{w}\mu\left(3\frac{(M_1^2-M_2^2)^2}{\mu^2}+w^2\right)\right\}\,.
\end{align}
\section{Alternative calculation of the triangle diagrams}\label{sec:triangles-alternative}

In this Appendix, we present an alternative calculation of the triangle diagrams using straightforward Feynman rules in order to verify the spectral function results obtained with Cutkosky cutting rules in Secs.~\ref{sec:triangles-kinematics-normal} and~\ref{sec:triangles-kinematics-anomalous}. The calculation for the normal contribution is presented in Sec.~\ref{sec:triangles-alternative-normal}, while the anomalous contribution to the triangle diagrams can be found in Sec.~\ref{sec:triangles-alternative-anomalous}.

\subsection{Normal contribution}\label{sec:triangles-alternative-normal}

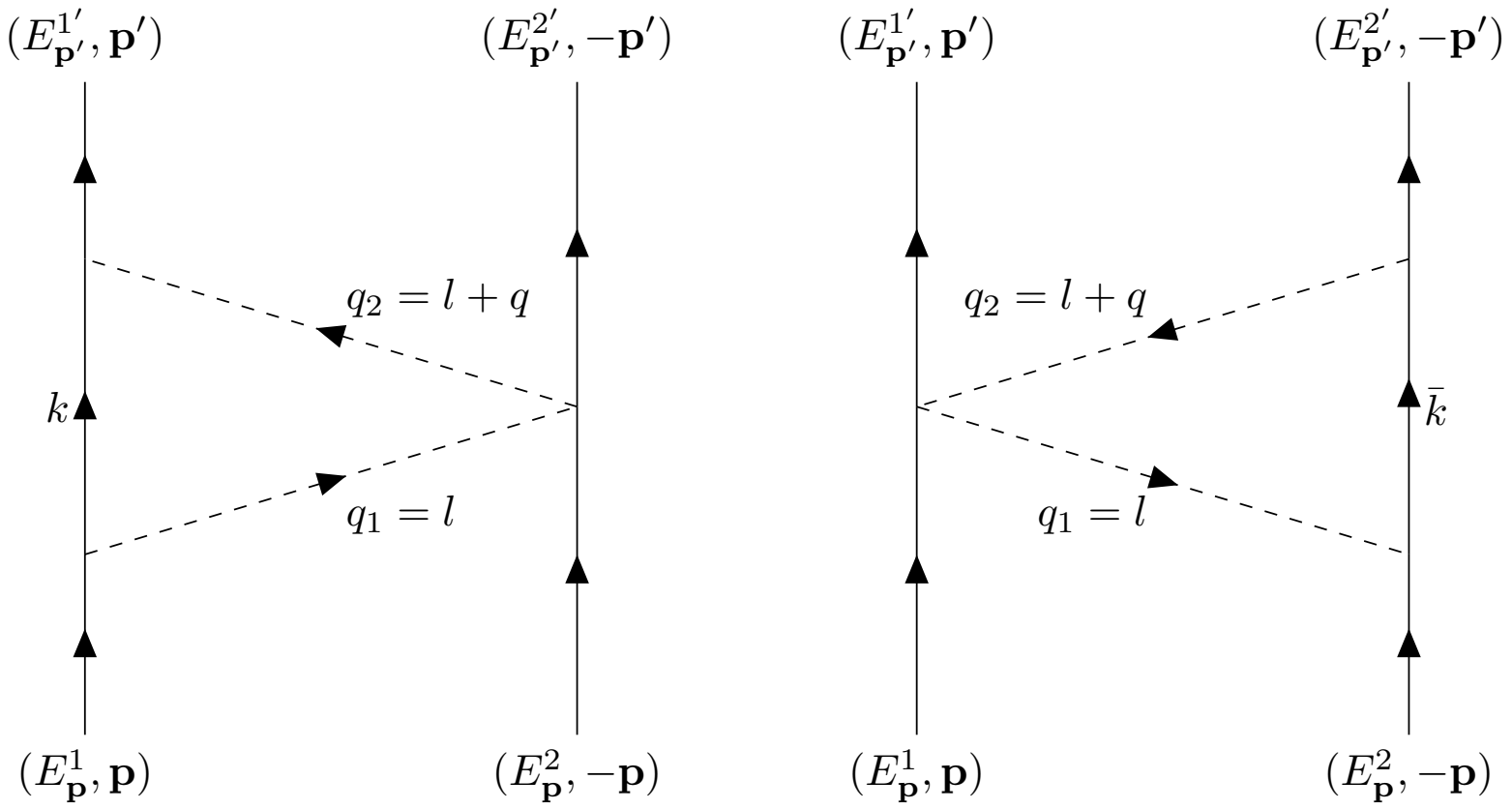
\begin{figure}
	\centering
	\resizebox{0.8\linewidth}{!}{\begin{tikzpicture}
		\begin{feynman}
			\def \l{3cm}
			\def\o{4.cm}
			\def\u{1.2cm}
			\vertex at (0,-\l) (ld){$(E_\mathbf{p}^1,\mathbf{p})$};
			\vertex at (0,0) (lm);
			\vertex at (0,\l) (lu){$(E_{\mathbf{p}'}^{1'},\mathbf{p}')$} ;
			\vertex at (\o,-\l) (rd){$(E_{\mathbf{p}}^{2},-\mathbf{p})$} ;
			\vertex at (\o,0) (rm);
			\vertex at (\o,\l) (ru){$(E_{\mathbf{p}'}^{2'},-\mathbf{p}')$} ;
			\vertex at (0,-\u) (ldm);
			\vertex at (0,\u) (lum);
			\vertex at (\o,\u) (rum);
			\vertex at (\o,-\u) (rdm);
			\diagram* {
				(ld)--[fermion](ldm),
				(ldm)--[fermion,edge label=$k$](lum),
				(lum)--[fermion](lu),
				(rd)--[fermion](rm),
				(rm)--[fermion](ru),
				(rm)--[charged scalar,edge label'={$q_2=l+q$}](lum),
				(ldm)--[charged scalar,edge label'={$q_1=l$}](rm),
			};
		\end{feynman}
	\end{tikzpicture}\hspace{1cm}
	\begin{tikzpicture}
		\begin{feynman}
			\def \l{3cm}
			\def\o{4.cm}
			\def\u{1.2cm}
			\vertex at (0,-\l) (ld){$(E_\mathbf{p}^1,\mathbf{p})$};
			\vertex at (0,0) (lm);
			\vertex at (0,\l) (lu){$(E_{\mathbf{p}'}^{1'},\mathbf{p}')$} ;
			\vertex at (\o,-\l) (rd){$(E_{\mathbf{p}}^{2},-\mathbf{p})$} ;
			\vertex at (\o,0) (rm);
			\vertex at (\o,\l) (ru){$(E_{\mathbf{p}'}^{2'},-\mathbf{p}')$} ;
			\vertex at (0,-\u) (ldm);
			\vertex at (0,\u) (lum);
			\vertex at (\o,\u) (rum);
			\vertex at (\o,-\u) (rdm);
			\diagram* {
				(rd)--[fermion](rdm),
				(rum)--[anti fermion,edge label=$\bar k$](rdm),
				(rum)--[fermion](ru),
				(ld)--[fermion](lm),
				(lm)--[fermion](lu),
				(rum)--[charged scalar,edge label'={$q_2=l+q$}](lm),
				(lm)--[charged scalar,edge label'={$q_1=l$}](rdm),
			};
		\end{feynman}
	\end{tikzpicture}}
	\caption{Two-meson exchange \trileft and \triright triangle diagrams with momenta of the respective particles.}
	\label{fig:feynman-diagram-triangles}
\end{figure}

The kinematic structure of the triangle diagrams is shown in Fig.~\ref{fig:feynman-diagram-triangles}. Using Feynman rules, we obtain
\begin{align}
	\mathcal V^{\trileft} &= i \int \frac{d^4l}{(2\pi)^4} \bar u_1(\mathbf{p}')(-\slashed q_2)\gamma_5 i\frac{\slashed k+m_{1I}}{k^2-m_{1I}^2+i\epsilon}\slashed q_1\gamma_5 u_1(\mathbf{p})\frac i{q_1^2-M_1^2+i\epsilon}\frac i{q_2^2-M_2^2+i\epsilon} \nonumber\\
	&\hspace{2cm}\times\bar u_2(-\mathbf{p}')i(\slashed q_1+\slashed q_2) u_2(-\mathbf{p})\,,\\
	\mathcal V^{\triright} &= i \int \frac{d^4l}{(2\pi)^4} \bar u_1(\mathbf{p}')i(-\slashed q_1-\slashed q_2) u_1(\mathbf{p})\frac i{q_1^2-M_1^2+i\epsilon} \frac i{q_2^2-M_2^2+i\epsilon}\nonumber\\
	&\hspace{2cm}\times \bar u_2(-\mathbf{p}')(-\slashed q_2)\gamma_5 i\frac{\slashed {\bar k}+m_{2I}}{\bar k^2-m_{2I}^2+i\epsilon}\slashed q_1\gamma_5 u_2(-\mathbf{p})\,,
\end{align}
where the momenta of the exchanged mesons are $q_1=l$ and $q_2=l+q$ (i.e., $l_1=q_1$ and $l_2=-q_2$ in the notation of Fig.~\ref{fig:triangle-diagram-kin}), while their masses are $M_1$ and $M_2$, respectively. The exchanged baryon momentum is $k$ for the \trileft diagram and $\bar k$ for the \triright diagram. The values for $k$ and $\bar k$ are computed from energy-momentum conservation at the respective vertices. 

As a first simplification, we consider the spin structure. We use that, at leading order (see Eq.~(\ref{eq:spin-structure-simple-one}))
\begin{equation}
	\bar u(\mathbf{p}')\gamma_\mu u(\mathbf{p})\approx \delta_{\mu 0}\delta_{s's}\,.
\end{equation}
Similarly, we have
\begin{align}
	\bar u(\mathbf{p}')\gamma^\mu\gamma_5 (\slashed k+m_{1I})\gamma^\nu\gamma_5 u(\mathbf{p})&\approx 2m \delta^\mu_i\delta^\nu_j\chi^{(s')\,\dagger} (\delta_{ij}+i\epsilon_{ijk}\sigma_k)\chi^{(s)}\nonumber\\
	&\rightarrow 2m\delta^\mu_i\delta^\nu_j\delta_{ij}\delta_{s's}\,.
\end{align}
We, therefore, only need to consider the zeroth component of $k$ (also for $\bar k$) and the spatial components of the Lorentz indices $\mu$ and $\nu$. After the integration, we obtain $\mathbf{l}\propto \mathbf{q}$. Therefore, we can neglect the second term with the $\epsilon$-tensor. As no expectation values of Pauli spin matrices appear, we only have a contribution to the central potential. We can now simplify the baryon propagator as
\begin{align}
	\frac{k_0+m_{1I}}{k^2-m_{1I}^2+i\epsilon}=\frac{k_0+m_{1I}}{k_0^2-m_{1I}^2-\mathbf{k}^2+i\epsilon}\approx\frac 1{k_0-m_{1I}+i\epsilon}\,,
\end{align}
where we have neglected the higher-order terms $\sim Q^2/m$ in the denominator. 

There are now two ways of calculating $k_0$ ($\bar k_0$),
\begin{align}
	k_0&=E_\mathbf{p}^1-l_0=m_1-l_0+\mathcal O\left(\frac {Q^2}{m}\right)\nonumber\\
	&=E_{\mathbf{p}'}^{1'}-l_0-q_0=m_1'-l_0-q_0 +\mathcal O\left(\frac {Q^2}m\right)\,,\\
	\bar k_0&=E_{-\mathbf{p}}^2+l_0=m_2+l_0+\mathcal O\left(\frac {Q^2}{m}\right)\nonumber\\
	&=E_{-\mathbf{p}'}^{2'}+l_0+q_0=m_2'+l_0+q_0+ \mathcal O\left(\frac {Q^2}m\right)\,.
\end{align}
Using $q_0=m_1'-m_1=m_2-m_2'$, both versions, of course, yield the same result. For the baryon propagators, we obtain
\begin{alignat}{3}
	&\frac 1{-l_0+\delta_1+i\epsilon}\,,\qquad&\text{with}&\qquad &\delta_1&=m_1-m_{1I}\,,\\
	&\frac 1{l_0+\delta_2+i\epsilon}\,,\qquad&\text{with}&\qquad &\delta_2&=m_2-m_{2I}\,.
\end{alignat}
Accordingly, we have
\begin{align}
	\frac {2l_0+q_0}{-l_0+\delta_1+i\epsilon}&=-2\left(1-\frac{\delta_1+\frac{q_0}2}{-l_0+\delta_1+i\epsilon}\right)\,,\\
	\frac {-2l_0-q_0}{l_0+\delta_2+i\epsilon}&=-2\left(1-\frac{\delta_2-\frac{q_0}2}{l_0+\delta_2+i\epsilon}\right)\,.
\end{align}

Therefore, we can write the potential as
\begin{align}
	\mathcal V^{\trileft}_C&= 2i\int\frac{d^4l}{(2\pi)^4}\left(1-\frac{\delta_1+\frac{q_0}2}{-l_0+\delta_1+i\epsilon}\right)\frac{\mathbf{l}^2+\mathbf{l}\cdot \mathbf{q}}{\left((l+q)^2-M_2^2+i\epsilon\right)\left(l^2-M_1^2+i\epsilon\right)}\,,\\
	\mathcal V^{\triright}_C&= 2i\int\frac{d^4l}{(2\pi)^4}\left(1-\frac{\delta_2-\frac{q_0}2}{l_0+\delta_2+i\epsilon}\right)\frac{\mathbf{l}^2+\mathbf{l}\cdot \mathbf{q}}{\left((l+q)^2-M_2^2+i\epsilon\right)\left(l^2-M_1^2+i\epsilon\right)}\,.
\end{align}

We now follow the same steps as for the calculation of the football diagram, i.e., we introduce a Feynman parameter and subsequently shift $l\rightarrow l'=l+qx$. Then
\begin{align}
	\mathcal V^{\trileft}_C&= 2i\int_0^1 dx\int\frac{d^4l}{(2\pi)^4}\left(1-\frac{\delta_1+\frac{q_0}2}{-l_0+l_{02}^{\trileft}+i\epsilon}\right)\frac{\mathbf{l}^2+\mathbf{l}\cdot \mathbf{q}(1-2x) +\mathbf{q}^2(x^2-x)}{\left[ l_0^2-l_{01}^2+i\epsilon \right]^2}\nonumber\\
	&= 2i\int_0^1 dx\int\frac{d^4l}{(2\pi)^4}\left(1-\frac{\delta_1+\frac{q_0}2}{-l_0+l_{02}^{\trileft}+i\epsilon}\right)\frac{\mathbf{l}^2 +\mathbf{q}^2(x^2-x)}{(l_0-l_{01}+i\epsilon)^2(l_0+l_{01}-i\epsilon)^2}\,,\\
	\mathcal V^{\triright}_C&=2i\int_0^1 dx\int\frac{d^4l}{(2\pi)^4}\left(1-\frac{\delta_2-\frac{q_0}2}{l_0+l_{02}^{\triright}+i\epsilon}\right)\frac{\mathbf{l}^2+\mathbf{l}\cdot \mathbf{q}(1-2x) +\mathbf{q}^2(x^2-x)}{\left[ l_0^2-l_{01}^2+i\epsilon \right]^2}\nonumber\\
	&= 2i\int_0^1 dx\int\frac{d^4l}{(2\pi)^4}\left(1-\frac{\delta_2-\frac{q_0}2}{l_0+l_{02}^{\triright}+i\epsilon}\right)\frac{\mathbf{l}^2 +\mathbf{q}^2(x^2-x)}{(l_0-l_{01}+i\epsilon)^2(l_0+l_{01}-i\epsilon)^2}\,,
\end{align}
where we have neglected terms $\propto \mathbf{l}\cdot\mathbf{q}$, as the integral of odd powers of $l_i$ vanishes for symmetry reasons. Here,
\begin{align}
	l_{01}&=\Big[\mathbf l^2+x(1-x)(\mathbf q^2-q_0^2)+xM_2^2+(1-x)M_1^2\Big]^{1/2}\,,\\
	l_{02}^{\trileft}&=q_0x+\delta_1\,,\\
	l_{02}^{\triright}&=-q_0x+\delta_2\,.\label{eq:l_02-triright}
\end{align}
We explicitly checked the fulfillment of $l_{01}>l_{02}$ for both \trileft and \triright with a \textit{Python} code. This is also expected on physical grounds. If $l_{01}=l_{02}$ were possible, the pole of the baryon propagator would pinch the integration contour together with a meson pole. This would correspond to an on-shell intermediate baryon--meson state, which is kinematically forbidden for the physical masses. Note that, structurally, we get the same results for the \trileft and \triright diagrams, of course up to different choices for the constants: for \trileft $\rightarrow$ \triright, we have to exchange $\delta_1\rightarrow \delta_2$ and $q_0\rightarrow-q_0$ (after substituting $l_0\rightarrow-l_0$). Consequently, we will only explicitly consider the \trileft triangle diagram, and the result for \triright can be easily obtained by the aforementioned replacements.

For practical reasons, we split the integral into two parts and calculate them separately\footnote{In order to keep our notation short, we only write $l_{02}$ instead of $l_{02}^{\trileft}$, keeping in mind the original definition.},
\begin{align}
	\mathcal V^{\trileft}_C&=\mathcal V^{\trileft}_0+\mathcal V^{\trileft}_\delta\,,\\
	\mathcal V^{\trileft}_0&= 2i\int_0^1 dx\int\frac{d^4l}{(2\pi)^4}\frac{\mathbf{l}^2 +\mathbf{q}^2(x^2-x)}{(l_0-l_{01}+i\epsilon)^2(l_0+l_{01}-i\epsilon)^2}\,,\\
	\mathcal V^{\trileft}_\delta&=- 2i\int_0^1 dx\int\frac{d^4l}{(2\pi)^4}\frac{\delta_1+\frac{q_0}2}{-l_0+l_{02}+i\epsilon}\frac{\mathbf{l}^2 +\mathbf{q}^2(x^2-x)}{(l_0-l_{01}+i\epsilon)^2(l_0+l_{01}-i\epsilon)^2}\,.\label{eq:starting-point-triangle-potential}
\end{align}

We now calculate the first part of the potential, $\mathcal V^{\trileft}_0$. We start by applying the residue theorem to perform the $dl_0$ integration. Closing the contour over the upper half plane encompassing the pole at $l_0=-l_{01}+i\epsilon$ gives
\begin{gather}
	i\int\frac{dl_0}{2\pi}\frac 1{(l_0-l_{01}+i\epsilon)^2(l_0+l_{01}-i\epsilon)^2}=-\left.\frac d{dl_0}\frac 1{(l_0-l_{01}+i\epsilon)^2}\right\vert_{l_0=-l_{01}+i\epsilon}\nonumber\\
	=-\frac 1{4(l_{01}-i\epsilon)^3}=-\frac 1{4(l_{01}^2-i\epsilon)^{3/2}}\,.
\end{gather}

Now, we can write the triangle diagram as
\begin{align}
	\mathcal V^{\trileft}_0&=-\frac 12\int_0^1dx\int \frac{d^3l}{(2\pi)^3}\frac {\mathbf{l}^2+\mathbf{q}^2(x^2-x)}{(l_{01}^2-i\epsilon)^{3/2}}\,.
\end{align}
Next, we solve the remaining $d^3l$ integration using dimensional regularization. We use the same steps and notation as in the calculation of the football diagram in Appendix~\ref{sec:football-alternative}. In $D-1$ dimensions, the result for the triangle diagram then reads
\begin{align}
	\mathcal V^{\trileft}_0&=-\frac{1}{2}\lambda^2\int_0^1dx\int\frac{d^{D-1}k}{(2\pi)^{D-1}} \frac{k^2+\tilde{\mathbf q}^2(x^2-x)}{\left[k^2+\tilde s-i\epsilon\right]^{3/2}}\,,
\end{align}
where 
\begin{equation}
	\tilde s=x(1-x)(\tilde{\mathbf q}^2-\tilde q_0^2)+x\tilde M_2^2+(1-x)\tilde M_1^2\,.
\end{equation}

We now use the results of Ref.~\cite{Machleidt:2011zz} for the $d^{D-1}k$ integration\footnote{While Ref.~\cite{Machleidt:2011zz} only considers the equal meson mass case, their results for the $d^{D-1}k$ integration also hold true for different meson masses.}. With $D=4-\eta,$ our potential reads
\begin{align}
	\mathcal V^{\trileft}_0&=-\frac{\lambda^2}{2}\int_0^1dx\frac{2\left(1+\frac\eta2\ln(4\pi)\right)}{(4\pi)^{3/2}2\frac{\sqrt\pi}2}\left\{\frac{3-\eta}2\left(-\frac 2\eta+\gamma-1\right)\tilde s\left(1-\frac\eta2\ln (\tilde s-i\epsilon)\right)\right.\nonumber\\
	&\hspace{2cm}\left.+(x^2-x)\tilde{\mathbf q}^2\left(\frac 2\eta-\gamma\right)\left(1-\frac\eta 2\ln (\tilde s-i\epsilon)\right) \right\}\nonumber\\
	&=-\frac{\lambda^2}{8\pi^2}\int_0^1dx\left\{\left( -\frac 32\frac 2\eta +\frac 32(\gamma-1)+1-\frac 32\ln(4\pi)\right)\tilde s +\frac 32 \tilde s\ln (\tilde s-i\epsilon)\right.\nonumber\\
	&\hspace{2cm}\left.+(x^2-x)\tilde{\mathbf q}^2\left(\frac 2\eta-\gamma+\ln(4\pi)-\ln (\tilde s-i\epsilon)+1-1\right)\right\}\nonumber\\
	&=-\frac{\lambda^2}{8\pi^2}\int_0^1dx\bigg\{\frac 32 R\tilde s+\tilde s +\frac 32 \tilde s\ln (\tilde s-i\epsilon)\nonumber\\
	&\hspace{2cm}-(x^2-x)(\tilde{\mathbf q}^2-\tilde q_0^2+\tilde q_0^2)\left(R+1+\ln (\tilde s-i\epsilon)\right)\bigg\}\,,\label{eq:triangle-V_0}
\end{align}
where we have used $R=-2/\eta+\gamma-1-\ln(4\pi)$. We have also added $0=-\tilde q_0^2+\tilde q_0^2$, which will be used to have a $q^2=q_0^2-\mathbf{q}^2$ dependence in our final result (and the additional term proportional to $q_0^2$). 

In order to compute the spectral function, we take the imaginary part of the potential in Eq.~(\ref{eq:triangle-V_0}) at $q^2=\mu^2+i\epsilon$ using
\begin{equation}
	\text{Im}\left(\ln\frac{s-i\epsilon}{\lambda^2}\right)=-\pi\theta(-s)\,.
\end{equation}
Then, we obtain
\begin{align}
	\text{Im}\left(\mathcal V_0^{\trileft}\right)&=-\frac{1}{8\pi}\int_0^1dx \theta(-s)\left\{-\frac 32s-(\mu^2-q_0^2)(x^2-x)\right\}\nonumber\\
	&=-\frac{1}{8\pi}\int_{x_-}^{x_+}dx \left\{-\frac 32s-(\mu^2-q_0^2)(x^2-x)\right\}\,.
\end{align}

Here, we used $\theta(-s)$ to limit the integration values for $x$,
\begin{align}
	s&=s(\mu^2)=\mu^2(x^2-x)+M_1^2+x(M_2^2-M_1^2)\,,\\
	x_\pm&=\frac 12-\frac{M_2^2-M_1^2}{2\mu^2}\pm\frac{\sqrt{(\mu^2-(M_1+M_2)^2)(\mu^2-(M_1-M_2)^2)}}{2\mu^2}\nonumber\\
	&= \frac 12-\frac{M_2^2-M_1^2}{2\mu^2}\pm\frac{w}{2\mu}\,.
\end{align}
After performing the remaining $dx$ integration, we obtain a simple result,
\begin{align}
	\text{Im}\left(\mathcal V_0^{\trileft}\right)&=	-\frac{w}{16\pi\mu}\left\{\left(\mu^2-(M_1^2+M_2^2)\right)\left(1-\frac{q_0^2}{\mu^2}\right)-\frac{w^2}6\left(1-4\frac{q_0^2}{\mu^2}\right) \right\}\,.
\end{align}

We now study the additional potential $\sim \delta_1+q_0/2$. Starting from Eq.~(\ref{eq:starting-point-triangle-potential}), we rewrite this term by introducing a second Feynman parameter $y$ and shifting $l_0$ and $y$,
\begin{align}
	\mathcal V^{\trileft}_\delta&= -2i \int_0^1 dx\int\frac{d^4l}{(2\pi)^4}\frac{\delta_1+\frac{q_0}2}{-l_0+l_{02}+i\epsilon}\frac{\mathbf{l}^2+\mathbf{l}\cdot \mathbf{q}(1-2x) +\mathbf{q}^2(x^2-x)}{\left[ l_0^2-l_{01}^2+i\epsilon \right]^2}\nonumber\\
	&= -2i \int_0^1dx\int\frac{d^4l}{(2\pi)^4}\frac{\Gamma{(3)}}{\Gamma{(2)}\Gamma{(1)}}2\int_0^\infty dy \frac{(\delta_1+\frac{q_0}2)(\mathbf l^2+\mathbf q^2(x^2-x))}{\left[l_0^2-l_{01}^2+i\epsilon-2yl_0+2yl_{02}\right]^3}\nonumber\\
	&=-8i \int_0^1dx \int_{-l_{02}}^\infty dy \int\frac{d^3l}{(2\pi)^3} \int\frac{dl_0}{2\pi}\frac{(\delta_1+\frac{q_0}2)(\mathbf l^2+\mathbf q^2(x^2-x))}{\left[l_0^2-y^2-l_{01}^2+l_{02}^2+i\epsilon\right]^3}\nonumber\\
	&=-8i \int_0^1dx \int_{-l_{02}}^\infty dy \int\frac{d^3l}{(2\pi)^3} \int\frac{dl_0}{2\pi}\frac{(\delta_1+\frac{q_0}2)(\mathbf l^2+\mathbf q^2(x^2-x))}{\left[l_0^2-\hat l_0^2+i\epsilon\right]^3}\,,\label{eq:Vtriangle-after-y-feynman-parameter-is-introduced}
\end{align}
where
\begin{align}
	l_{01}&=\Big[\mathbf l^2+x(1-x)(\mathbf q^2-q_0^2)+xM_2^2+(1-x)M_1^2\Big]^{1/2}\,,\\
	l_{02}&=q_0x+\delta_1\,,\\
	\delta_1&=m_1-m_{1I}\,,\\
	\hat l_0^2&=y^2+l_{01}^2-l_{02}^2\,.
\end{align}
Next, we perform the $dl_0$ integration with the help of the residue theorem. Closing the contour over the upper half plane encompassing a pole at $l_0=-\hat l_0+i\epsilon$ gives
\begin{gather}
	-i\int\frac{dl_0}{2\pi}\frac 1{(l_0+\hat l_0-i\epsilon)^3(l_0-\hat l_0+i\epsilon)^3}=\frac 12\frac {d^2}{dl_0^2}\left.\frac 1{(l_0-\hat l_0+i\epsilon)^3}\right\vert_{l_0=-\hat l_0+i\epsilon}\nonumber\\
	=-\frac 3{16\left(\hat l_0-i\epsilon\right)^5}=-\frac 3{16\left(\hat l_0^2-i\epsilon\right)^{5/2}}\,.
\end{gather}
Subsequently, we solve the remaining $d^3l$ integration by going to $D-1$ dimensions with $D=4-\eta$. Setting
\begin{equation}
	\lambda k=\vert \mathbf l\vert\,, \qquad\text{ and }\qquad s'=y^2+s-l_{02}^2>0\,,
\end{equation}
and denoting all dimensionless quantities with a tilde, we obtain\footnote{We also checked that first integrating over $dy$ and then expanding in $\eta$ yields the same results. Alternatively, we can also take the imaginary part \textit{before} performing the $dy$ integration. For this, we use $1/(x-i\epsilon)=P/x+i\pi\delta(x)$ and $\ln z=\ln\vert z\vert +i\text{Arg }z$. As expected, we obtain the same results.}
\begin{align}
	\mathcal V^{\trileft}_\delta&=-\frac{3}2\int_0^1dx\int_{-\tilde l_{02}}^\infty d\tilde y \left(\tilde\delta_1+\frac{\tilde q_0}2\right)\lambda^2\int\frac{d\Omega_{D-1}k^{D-2} dk}{(2\pi)^{D-1}}\frac{k^2+\tilde{\mathbf q}^2(x^2-x)}{(k^2+\tilde s'-i\epsilon)^{5/2}}\nonumber\\
	&=-\frac{1}{4\pi^2}\int_0^1dx\int_{-\tilde l_{02}}^\infty d\tilde y \left(\tilde \delta_1+\frac{\tilde q_0}2\right)\lambda^2\Biggl\{\frac 32\left( \frac 2\eta-\gamma+\ln(4\pi)\right)\nonumber\\
	&\hspace{2cm}-1-\frac 32\ln(\tilde y^2+\tilde s-\tilde l_{02}^2-i\epsilon)+\frac{\tilde{\mathbf q}^2(x^2-x)}{\tilde y^2+\tilde s-\tilde l_{02}^2-i\epsilon} \Biggr\}\nonumber\\
	&=-\frac{1}{4\pi^2}\int_0^1dx\left(\delta_1+\frac {q_0}2\right)\left\{ \left(\frac 32\left( \frac 2\eta-\gamma+\ln(4\pi)\right)-1\right)y\right.\nonumber\\
	&\hspace{2cm}-\frac{\mathbf q^2(x^2-x)}{\sqrt{l_{02}^2-s+i\epsilon}}\arctanh\left(\frac y{\sqrt{l_{02}^2-s+i\epsilon}}\right)\nonumber\\
	&\hspace{2cm}-\frac 32\Biggl(-2y+2\sqrt{l_{02}^2-s+i\epsilon}\,\,\arctanh\left(\frac y{\sqrt{l_{02}^2-s+i\epsilon}}\right)\nonumber\\
	&\hspace{2cm}+\left.y\ln\left(\frac{-l_{02}^2+s+y^2-i\epsilon}{\lambda^2}\right)\Biggr) \right\}_{y=-l_{02}}^{y=\infty}\,.
\end{align}

This result is divergent. For the spectral function, however, we only need its imaginary part at $q^2=\mu^2+i\epsilon$\footnote{Notice that this $+i\epsilon$ prescription is already automatically fixed by the one of the original Feynman propagators.}, which is connected via the dispersion relation to the potential itself. All linear (and divergent) terms are purely real; therefore, they do not contribute. For the logarithmic term, we use
\begin{align}
	\text{Im}\left(\ln \frac{s-i\epsilon}{\lambda^2}\right)&=-\pi\theta(-s)\,,\qquad\qquad\text{Im}\left( \ln\frac{-l_{02}^2+s+\infty-i\epsilon}{\lambda^2}\right)=0\,,
\end{align}
while for the $\arctanh$ terms we first notice that there is no contribution for $l_{02}^2-s<0$, as
\begin{equation}
	\text{Im}\left(i\arctanh(i\alpha)\right)=0\,, \quad\text{ for } \alpha\in \mathbb{R}\,.
\end{equation}
Using $l_{02}^2-s>0$ and the $+i\epsilon$ prescription gives
\begin{align}
	\text{Im}\left(\arctanh\left(\frac{\infty}{\sqrt{l_{02}^2-s+i\epsilon}}\right)\right)&=-\frac \pi 2\theta(l_{02}^2-s)\,,\\	\text{Im}\left(\arctanh\left(\frac{-l_{02}}{\sqrt{l_{02}^2-s+i\epsilon}}\right)\right)&=\frac \pi 2\left(\theta(l_{02})-\theta(-l_{02})\right)\theta(s)\theta(l_{02}^2-s)\,.
\end{align}

We obtain
\begin{align}
	\text{Im}\left(\mathcal V^{\trileft}_\delta\right)&=-\frac{1}{8\pi}\int_0^1dx\theta(-s)\left(\delta_1+\frac {q_0}2\right)\nonumber\\
	&\hspace{1.5cm}\times\Biggl[3l_{02}+\left(\theta(-l_{02})-\theta(l_{02})\right)\left(3\sqrt{l_{02}^2-s}-\frac{(\mu^2-q_0^2)(x^2-x)}{\sqrt{l_{02}^2-s}} \right) \Biggr] \nonumber\\
	&\qquad -\frac{1}{8\pi}\int_0^1dx 2\theta(l_{02})\theta(l_{02}^2-s)\left(\delta_1+\frac {q_0}2\right)\nonumber\\
	&\hspace{1.5cm}\times\left[3\sqrt{l_{02}^2-s}-\frac{(\mu^2-q_0^2)(x^2-x)}{\sqrt{l_{02}^2-s}} \right]\,,\label{eq:extra-Im-triangle-needed-for-analyis-anomalous-contribution}
\end{align}
with
\begin{equation}
	s=s(\mu^2)=\mu^2(x^2-x)+M_1^2+x(M_2^2-M_1^2)\,.
\end{equation}

Finally, the complete triangle potential reads
\begin{align}
	\text{Im}\left(\mathcal V^{\trileft}_C\right)&=-\frac{1}{8\pi}\int_0^1dx\theta(-s)\left\{ -\frac 32s-(\mu^2-q_0^2)(x^2-x)+\left(\delta_1+\frac {q_0}2\right)\right.\nonumber\\
	&\hspace{1.5cm}\times\left.\left[3l_{02}+\big(\theta(-l_{02})-\theta(l_{02})\big)\left(3\sqrt{l_{02}^2-s}-\frac{(\mu^2-q_0^2)(x^2-x)}{\sqrt{l_{02}^2-s}} \right) \right]\right\} \nonumber\\
	&\qquad -\frac{1}{8\pi}\int_0^1dx 2\theta(l_{02})\theta(l_{02}^2-s)\left(\delta_1+\frac {q_0}2\right)\nonumber\\
	&\hspace{1.5cm}\times\left[3\sqrt{l_{02}^2-s}-\frac{(\mu^2-q_0^2)(x^2-x)}{\sqrt{l_{02}^2-s}} \right]\,.\label{eq:ImV-triangle}
\end{align}
Here, we use $\theta(-s)$ to limit the integration values for $x$,
\begin{align}
	x_\pm&=\frac 12-\frac{M_2^2-M_1^2}{2\mu^2}\pm\frac{\sqrt{(\mu^2-(M_1+M_2)^2)(\mu^2-(M_1-M_2)^2)}}{2\mu^2}\nonumber\\
	&= \frac 12-\frac{M_2^2-M_1^2}{2\mu^2}\pm\frac{w}{2\mu}\,,
\end{align}
such that
\begin{equation}
	\int_0^1 dx\theta(-s)=\int_{x_-}^{x_+} dx\,.
\end{equation}
All terms proportional to $\theta(-s)$ form the normal contribution starting at the threshold $\mu_\text{thr.}^\text{norm.}=M_1+M_2$. We numerically checked that they are the same as our previous results in Sec.~\ref{sec:triangles-kinematics-normal}. Our final result also depends on $q_0$, which is either $q_0=0$ for direct diagrams (no strangeness transfer), or $q_0=m_N-m_Y$ for strangeness exchange diagrams. Thus, $q_0=-\delta m$.

We also reproduced our results with a slightly different, albeit more complicated and lengthy method, where we have not introduced the Feynman parameter $y$. For this, we rewrite the complete potential as 
\begin{align}
	\mathcal V^{\trileft}_C&=-\frac{1}2\int_0^1dx\int\frac{d^3l}{(2\pi)^3}\left\{\frac 1{l_{01}^3}\left(1-\frac{\delta_1+\frac{q_0}2}{l_{02}}\right)+\frac{\delta_1+\frac{q_0}2}{l_{01}l_{02}(l_{01}-l_{02})^2} \right\}(\mathbf l^2+\mathbf q^2(x^2-x))\,.
\end{align}
We then consider the cases $l_{02}>0$ and $l_{02}<0$ separately. For $l_{02}>0$, we recall $l_{01}>l_{02}$ (see the discussion after Eq.~(\ref{eq:l_02-triright})). Then, we expand the second term in a geometric series in $l_{02}/l_{01}$,
\begin{equation}
	\frac 1{(l_{01}-l_{02})^2}=\sum_{n=0}^\infty (n+1)\frac{l_{02}^n}{l_{01}^{n+2}}\,,
\end{equation}
and integrate term by term. Using standard methods, the resummed result reproduces the terms proportional to $\theta(l_{02})$ in Eq.~(\ref{eq:ImV-triangle}). For $l_{02}<0$, we instead use the integral representation
\begin{equation}
	\frac{1}{l_{01}l_{02}(l_{01}-l_{02})^2}=-\frac{1}{l_{02}}\frac 2\pi\int_0^\infty d\kappa\,\frac{\kappa^2-l_{02}^2}{(l_{01}^2+\kappa^2)(l_{02}^2+\kappa^2)^2}\,.
\end{equation}
Since $l_{01}^2+\kappa^2=\mathbf l^2+s+\kappa^2$, the $d^3l$ integration is then of the standard one-loop form, and the $d\kappa$ integration is performed at the end.

\subsection{Anomalous contribution}\label{sec:triangles-alternative-anomalous}

Next, we can identify the additional term in the last line of Eq.~(\ref{eq:ImV-triangle}) as the anomalous contribution of the triangle diagram. We obtain the threshold analogously to the normal one, namely using $\theta(l_{02}^2-s)$ to limit the $dx$ integration for the additional second term. Then
\begin{equation}
	\int_0^1dx\theta(l_{02}^2-s)\theta(l_{02})=\int_{\tilde x_-}^{\tilde x_+}dx\theta(l_{02})\,,\label{eq:anomalous-triangle-limits-dx-integration}
\end{equation}
with
\begin{align}
	\tilde x_{\pm}&=\frac 12-\frac{M_2^2-M_1^2-q_0^2-2\delta_1q_0}{2(\mu^2-q_0^2)}\nonumber\\
	&\hspace{2cm}\pm\frac{\sqrt{4(\delta_1^2-M_1^2)(\mu^2-q_0^2)+(M_1^2-M_2^2+2\delta_1q_0+\mu^2)^2}}{2(\mu^2-q_0^2)}\,.\label{eq:x-tilde-pm}
\end{align}
Just as for the normal physical and pseudo-thresholds, see Eq.~(\ref{eq:normal-thresholds}), we obtain the anomalous threshold by requiring that the square root in the formula above is real. This is the same condition as Eq.~(\ref{eq:endpoint-criterion}) for the Cutkosky-cutting-rule-based calculation of the anomalous contribution in Sec.~\ref{sec:triangles-kinematics-anomalous}. This condition is fulfilled for
\begin{align}
	\mu^2&>-2\delta_1^2+M_1^2+M_2^2-2\delta_1q_0+2\sqrt{(\delta_1^2-M_1^2)((\delta_1+q_0)^2-M_2^2)}\,,\\	\mu^2&<-2\delta_1^2+M_1^2+M_2^2-2\delta_1q_0-2\sqrt{(\delta_1^2-M_1^2)((\delta_1+q_0)^2-M_2^2)}\,.
\end{align}
Again, the first solution gives us the desired anomalous threshold, while the second solution represents only a pseudo-threshold. As expected, the two solutions coincide with the physical (and corresponding pseudo) threshold for $\delta_1=q_0=0$. Note, however, that in this case we would \textit{not} need to consider the anomalous contribution because the anomalous term has a prefactor of $\delta_1+q_0/2$. Again, we numerically verified that this result coincides with the one from Sec.~\ref{sec:triangles-kinematics-anomalous}. The results in this appendix depend on the constant energy transfer $q_0$, which is related to $\delta m$ used in Sec.~\ref{sec:triangles-kinematics-anomalous} via $q_0=-\delta m$. Recall that for direct diagrams (no strangeness transfer) $q_0=0$, while for strangeness exchange diagrams $q_0=m_N-m_Y$.

In Sec.~\ref{sec:dispersion-relations}, we already mentioned that a more detailed study of the anomalous threshold might be needed for certain choices of baryon and meson masses. Recall that the anomalous threshold for, e.g., the $KK$ exchange reads
\begin{equation}
	\mu_\text{thr.}^\text{anom.}=2\sqrt{M_K^2-(m_Y-m_N)^2}\,.
\end{equation}
This expression becomes complex for $\vert m_Y-m_N\vert>M_K$. In order to find the actual threshold, we must look at the limiting factor for the $dx$ integration, $\theta(l_{02}^2-s)$. For the $KK$ exchange, $l_{02}=m_Y-m_N$, and thus
\begin{equation}
	(m_Y-m_N)^2-M_K^2+\mu^2(x-x^2)\overset{!}{>}0\,.
\end{equation}
For $\vert m_Y-m_N\vert>M_K$, this inequality is always fulfilled, and the anomalous threshold formally becomes $\mu_\text{thr.}^\text{anom.}=0$. However, this case lies outside the assumptions of our derivation since an external baryon would then be unstable. Here, $m_Y>m_N+M_K$ violates the assumption $l_{01}>l_{02}$ (see the discussion after Eq.~(\ref{eq:l_02-triright})), since, e.g., at $x=0$ and $\mathbf l=0$, we have $l_{01}=M_K<l_{02}=m_Y-m_N$. Physically, this corresponds to the leading Landau singularity entering the physical region, see footnote~\ref{fn:coleman-norton} in Sec.~\ref{sec:dispersion-relations}. Similar considerations must be made for the anomalous $\pi K$ and $\eta K$ exchanges.

It is important to explore whether the case $m_Y-m_N>M_K$ is of any physical relevance. Recall that different baryon masses are obtained via the chiral expansion. Up to next-to-leading order, the Lagrangian relevant for the different octet baryon masses is~\cite{Holmberg:2018dtv,Petschauer2011}
\begin{equation}
	\mathcal L_{MB}^{(2)} =b_D \text{tr}\left(\bar B\left\{ \chi_+,B \right\}\right)+b_F \text{tr}\left(\bar B\left[ \chi_+,B \right]\right)+b_0 \text{tr} \left(\bar BB\right)\text{tr}\left(\chi_+\right)+\cdots\,,
\end{equation}
where the further terms indicated with $\cdots$ contain at least two meson fields and do not contribute to the baryon masses at tree level. The splitting of the baryon masses is induced by the building block $\chi_+$ with
\begin{equation}
	\chi_\pm=u^\dagger\chi u^\dagger\pm u\chi^\dagger u\,,
\end{equation}
and
\begin{equation}
	\chi=\begin{pmatrix}
		M_\pi^2&&\\
		&M_\pi^2&\\
		&&2M_K^2-M_\pi^2
	\end{pmatrix}\,.
\end{equation}
This leads to the baryon masses 
\begin{align}
	m_N&=m_{8}-2b_0(2M_K^2+M_\pi^2)-2b_D2M_K^2-2b_F(2M_\pi^2-2M_K^2)\,,\\
	m_\Xi&=m_{8}-2b_0(2M_K^2+M_\pi^2)-2b_D2M_K^2+2b_F(2M_\pi^2-2M_K^2)\,,\\
	m_\Sigma&=m_{8}-2b_0(2M_K^2+M_\pi^2)-2b_D2M_\pi^2\,,\\
	m_\Lambda&=m_{8}-2b_0(2M_K^2+M_\pi^2)-2b_D\frac 23(4M_K^2-M_\pi^2)\,.
\end{align}
The above equations fulfill the Gell-Mann--Okubo mass relation for the octet baryons,
\begin{equation}
	m_\Sigma+3m_\Lambda=2m_N+2m_\Xi\,.
\end{equation}
Since, in our power counting, the $\Lambda\Sigma$ mass difference is ultra-soft (see Sec.~\ref{sec:introduction}) and is therefore neglected in the loop diagrams, it is natural in this context to use the Gell-Mann--Okubo average,
\begin{equation}
	m_Y=\frac{m_\Sigma+3m_\Lambda}4=\frac{m_N+m_\Xi}2\,,
\end{equation}
for which we find
\begin{equation}
	m_Y-m_N=-4b_F(M_K^2-M_\pi^2)\,.\label{eq:YN-mass-difference-chiral-expansion}
\end{equation}
Any other average differs from it only by terms that are ultra-soft in our power counting, see Sec.~\ref{sec:introduction}, and does not change the conclusion below.

Returning to the question of whether the configuration $m_Y-m_N>M_K$ is of any physical relevance, we use Eq.~(\ref{eq:YN-mass-difference-chiral-expansion}) and assume the validity of the truncated chiral EFT results. Requiring $m_Y-m_N>M_K$ and assuming $M_K>M_\pi$ leads to a lower bound on the kaon mass, which also depends on the pion mass. Eventually, we find the lowest possible kaon mass at $M_\pi=0$, which leads to $M_K>\SI{1.19}{\GeV}$. Clearly, this meson mass choice is unphysical and far outside the applicability domain of chiral EFT. We will, consequently, ignore this mass configuration for all further discussions.

In order to better understand the anomalous contribution, we rewrite the results for the imaginary part of the potential in Eq.~(\ref{eq:extra-Im-triangle-needed-for-analyis-anomalous-contribution}) as
\begin{align}
	\text{Im}\left(\mathcal V^{\trileft}_\delta\right)&=-\frac{1}{8\pi}\int_0^1dx\theta(-s)\text{sgn}(-l_{02})\left(\delta_1+\frac {q_0}2\right)\nonumber\\
	&\hspace{2cm}\times\Biggl[-3\sqrt{l_{02}^2}+3\sqrt{l_{02}^2-s}-\frac{(\mu^2-q_0^2)(x^2-x)}{\sqrt{l_{02}^2-s}} \Biggr] \nonumber\\
	&\qquad -\frac{1}{8\pi}\int_0^1dx 2\theta(l_{02})\theta(l_{02}^2-s)\left(\delta_1+\frac {q_0}2\right)\nonumber\\
	&\hspace{2cm}\times\left[3\sqrt{l_{02}^2-s}-\frac{(\mu^2-q_0^2)(x^2-x)}{\sqrt{l_{02}^2-s}} \right]\,.\label{eq:Im-triangle-rewritten}
\end{align}

The first term only depends on the sign of $l_{02}$ and its absolute value (squared). Exactly this behavior is reproduced when we rewrite the baryon propagator as\footnote{Here, we used that we can substitute $l_0\rightarrow-l_0$ without changing the results. We also used $1/(x-i\epsilon)=1/(x+i\epsilon)+2\pi i\delta(x)$.}
\begin{align}
	\frac 1{-l_0+l_{02}+i\epsilon}=\frac{\text{sgn}(-l_{02})}{l_0-\sqrt{l_{02}^2}+i\epsilon}-2\pi i \theta(l_{02})\delta(l_0-l_{02})\,.\label{eq:baryon-propagator-to-delta-function}
\end{align}

After inserting this into the first line of Eq.~(\ref{eq:Vtriangle-after-y-feynman-parameter-is-introduced}), the first term proportional to $\text{sgn}(-l_{02})$ reproduces the corresponding term in Eq.~(\ref{eq:Im-triangle-rewritten}). The additional term proportional to the delta function gives 
\begin{equation}
	\mathcal V_{\delta,\,a}^{\trileft}=-2\int_0^1dx\theta(l_{02})\left(\delta_1+\frac {q_0}2\right)\int\frac{d^3l}{(2\pi)^3} \frac{\mathbf l^2+\mathbf q^2(x^2-x)}{\left[\mathbf l^2+s-l_{02}^2-i\epsilon \right]^{4/2}}\,,
\end{equation}
which, after using the standard formulae, results in the original additional term.

\begin{figure}
	\centering
	\begin{subfigure}{0.32\linewidth}
		\centering
	\scalebox{0.65}{
		\begin{tikzpicture}[scale=1]
			\useasboundingbox (0,0.5) rectangle (3,6.5);
			\begin{feynman}
				\vertex at (0,.75) (l1){$Y$};
				\vertex at (0,2) (l2) ;
				\vertex at (0,3) (l3) ;
				\vertex at (0,3.5) (l35) ;
				\vertex at (0,4) (l4);
				\vertex at (0,5) (l5) ;
				\vertex at (0,6.25) (l6){$Y$} ;
				\vertex at (3,.75) (r1){$N$};
				\vertex at (3,2) (r2) ;
				\vertex at (3,3) (r3) ;
				\vertex at (3,3.5) (r35) ;
				\vertex at (3,4) (r4);
				\vertex at (3,5) (r5) ;
				\vertex at (3,6.25) (r6){$N$} ;
				\vertex at (-0.5,2.4) (ol24);
				\vertex at (-0.5,2.5) (ol25);
				\vertex at (-0.5,2.6) (ol26);
				\vertex at (-0.5,2.75) (ol275);
				\vertex at (-0.5,3.5) (ol35);
				\vertex at (-0.5,4.25) (ol425);
				\vertex at (-0.5,4.4) (ol44);
				\vertex at (-0.5,4.5) (ol45);
				\vertex at (-0.5,4.6) (ol46); 
				\vertex at (3.5,2.4) (or24);
				\vertex at (3.5,2.5) (or25);
				\vertex at (3.5,2.6) (or26);
				\vertex at (3.5,2.75) (or275);
				\vertex at (3.5,3.5) (or35);
				\vertex at (3.5,4.25) (or425);
				\vertex at (3.5,4.4) (or44);
				\vertex at (3.5,4.5) (or45);
				\vertex at (3.5,4.6) (or46); 
				\diagram* {
					(l1)--[edge label=$N$](l6),
					(r1)--(r6),
					(l2)--[dashed,edge label'={$K$}](r35),
					(l5)--[dashed,edge label=$K$](r35),
				};
			\end{feynman}
	\end{tikzpicture}}
\caption{}
\end{subfigure}
\begin{subfigure}{0.32\linewidth}
	\centering
	\scalebox{0.65}{
		\begin{tikzpicture}[scale=1]
			\useasboundingbox (0,0.5) rectangle (3,6.5);
			\begin{feynman}
				\vertex at (0,.75) (l1){$Y$};
				\vertex at (0,2) (l2) ;
				\vertex at (0,3) (l3) ;
				\vertex at (0,3.5) (l35) ;
				\vertex at (0,4) (l4);
				\vertex at (0,5) (l5) ;
				\vertex at (0,6.25) (l6){$N$} ;
				\vertex at (3,.75) (r1){$N$};
				\vertex at (3,2) (r2) ;
				\vertex at (3,3) (r3) ;
				\vertex at (3,3.5) (r35) ;
				\vertex at (3,4) (r4);
				\vertex at (3,5) (r5) ;
				\vertex at (3,6.25) (r6){$Y$} ;
				\vertex at (-0.5,2.4) (ol24);
				\vertex at (-0.5,2.5) (ol25);
				\vertex at (-0.5,2.6) (ol26);
				\vertex at (-0.5,2.75) (ol275);
				\vertex at (-0.5,3.5) (ol35);
				\vertex at (-0.5,4.25) (ol425);
				\vertex at (-0.5,4.4) (ol44);
				\vertex at (-0.5,4.5) (ol45);
				\vertex at (-0.5,4.6) (ol46); 
				\vertex at (3.5,2.4) (or24);
				\vertex at (3.5,2.5) (or25);
				\vertex at (3.5,2.6) (or26);
				\vertex at (3.5,2.75) (or275);
				\vertex at (3.5,3.5) (or35);
				\vertex at (3.5,4.25) (or425);
				\vertex at (3.5,4.4) (or44);
				\vertex at (3.5,4.5) (or45);
				\vertex at (3.5,4.6) (or46); 
				\diagram* {
					(l1)--[edge label=$N$](l6),
					(r1)--(r6),
					(l2)--[dashed,edge label'={$K$}](r35),
					(l5)--[dashed,edge label={$\pi,\eta$}](r35),
				};
			\end{feynman}
			\end{tikzpicture}}
		\caption{}
	\end{subfigure}
	\begin{subfigure}{0.32\linewidth}
		\centering
		\scalebox{0.65}{
			\begin{tikzpicture}[scale=1]
				\useasboundingbox (0,0.5) rectangle (3,6.5);
			\begin{feynman}
				\vertex at (0,.75) (l1){$Y$};
				\vertex at (0,2) (l2) ;
				\vertex at (0,3) (l3) ;
				\vertex at (0,3.5) (l35) ;
				\vertex at (0,4) (l4);
				\vertex at (0,5) (l5) ;
				\vertex at (0,6.25) (l6){$N$} ;
				\vertex at (3,.75) (r1){$N$};
				\vertex at (3,2) (r2) ;
				\vertex at (3,3) (r3) ;
				\vertex at (3,3.5) (r35) ;
				\vertex at (3,4) (r4);
				\vertex at (3,5) (r5) ;
				\vertex at (3,6.25) (r6){$Y$} ;
				\vertex at (-0.5,2.4) (ol24);
				\vertex at (-0.5,2.5) (ol25);
				\vertex at (-0.5,2.6) (ol26);
				\vertex at (-0.5,2.75) (ol275);
				\vertex at (-0.5,3.5) (ol35);
				\vertex at (-0.5,4.25) (ol425);
				\vertex at (-0.5,4.4) (ol44);
				\vertex at (-0.5,4.5) (ol45);
				\vertex at (-0.5,4.6) (ol46); 
				\vertex at (3.5,2.4) (or24);
				\vertex at (3.5,2.5) (or25);
				\vertex at (3.5,2.6) (or26);
				\vertex at (3.5,2.75) (or275);
				\vertex at (3.5,3.5) (or35);
				\vertex at (3.5,4.25) (or425);
				\vertex at (3.5,4.4) (or44);
				\vertex at (3.5,4.5) (or45);
				\vertex at (3.5,4.6) (or46); 
				\diagram* {
					(r1)--[edge label'=$N$](r6),
					(l1)--(l6),
					(r2)--[dashed,edge label={$\pi,\eta$}](l35),
					(r5)--[dashed,edge label'={$K$}](l35),
				};
			\end{feynman}
	\end{tikzpicture}}
\caption{}
\end{subfigure}
	\caption{Triangle diagrams that have an additional anomalous contribution. The diagrams in (b) and (c) are related by time reversal and give identical contributions.}
	\label{fig:anomalous-triangles-diagrams}
\end{figure}
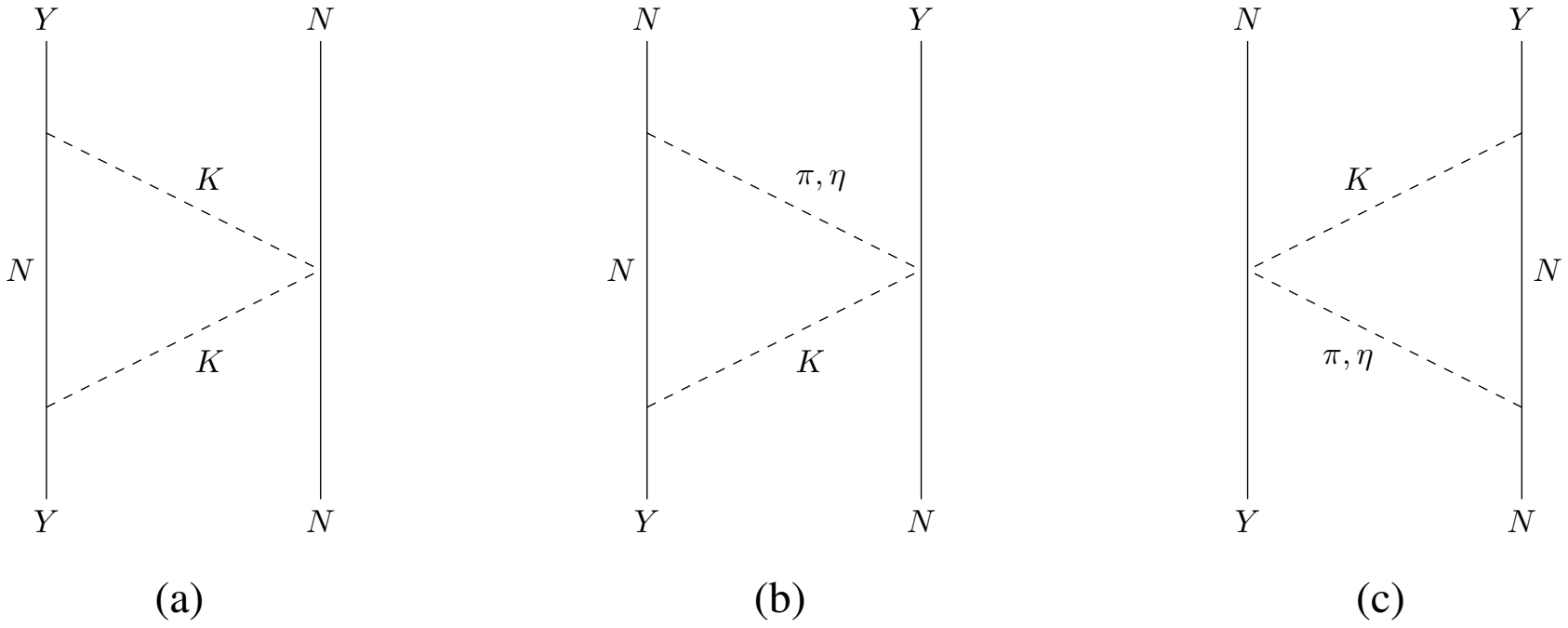

It is important to clarify when the condition $l_{02}>0$ is actually fulfilled. We find that $l_{02}$ does not change sign for $x\in[0,1]$\footnote{If we included the $\Lambda\Sigma$ mass difference, complications would arise for a subset of diagrams where $\theta(l_{02}) $ would then depend on the Feynman parameter $x$.}. The only three diagrams/processes with $l_{02}>0$ are depicted in Fig.~\ref{fig:anomalous-triangles-diagrams}.

We readily notice that anomalous contributions only appear if the intermediate baryon is lighter than one of the external baryons at the corresponding baryon leg. With this in mind, we replace $\theta(l_{02})\rightarrow \theta_a$ with
\begin{equation}
	\theta_a=\begin{cases}
		0\,,\quad\text{for diagrams without anomalous contributions}\,,\\
		1\,,\quad\text{for diagrams with anomalous contributions}\,.
	\end{cases}
\end{equation}
After reversing the introduction of the Feynman parameter $x$ and the corresponding integration shift, we can now write the baryon propagator as
\begin{equation}
	\frac 1{-l_0+\delta_1+i\epsilon}=\frac 1{-l_0+\delta_1+i(1-2\theta_a)\epsilon}+\theta_a(-2\pi i)\delta(-l_0+\delta_1)\,,
\end{equation}
or, in terms of the heavy-baryon propagator in the rest frame $v^\mu=(1,\mathbf 0)$,
\begin{equation}
	\frac 1{\delta_1-v\cdot l_1+i\epsilon}=\frac 1{\delta_1-v\cdot l_1+i(1-2\theta_a)\epsilon}+\theta_a(-2\pi i)\delta(\delta_1-v\cdot l_1)\,.
\end{equation}
The appearance of the delta function of the baryon propagator suggests that this term corresponds to the anomalous contribution. If we now use this formula and apply Cutkosky cutting rules to the mesons, we effectively reproduce the calculation of the anomalous contribution in Sec.~\ref{sec:triangles-kinematics-anomalous}. Notice, however, that in this case we encounter a complex-valued loop momentum, and the delta function of the baryon propagator must be generalized to the residue at the complex pole, see Eq.~(\ref{eq:cutkosky-cut-generalized}).

\bibliographystyle{iopart-num-doi}
\section*{References}
\bibliography{refs.bib}

\end{document}